\documentclass[12pt]{article}
\usepackage{jheppub}
\usepackage{graphicx,color}
\usepackage[dvipsnames]{xcolor}
\usepackage{braket}
\usepackage{soul}
\usepackage{amssymb,amsmath}
\usepackage{mathtools}
\usepackage{bbm}
\usepackage{array}
\usepackage{dsfont}
\usepackage{simpler-wick}
\usepackage{verbatim}
\usepackage{anyfontsize}
\usepackage{simpler-wick}
\usepackage{dsfont}
\usepackage{tikz}
\usepackage{subcaption}
\usepackage{sidecap}
\usepackage{ytableau}
\sidecaptionvpos{figure}{t}
\usepackage[english]{babel}
\usepackage{enumitem}  
\usepackage[export]{adjustbox}
\usepackage{bbold}
\allowdisplaybreaks
\usepackage[]{hyperref}
\hypersetup{
    colorlinks = true,
    allcolors = {ForestGreen}
}
\allowdisplaybreaks

\hypersetup{pdftitle={Measurements in a closed universe}}

\DeclareMathOperator{\Tr}{Tr}

\def\d{\mathrm{d}}

\def\del{\partial}

\def\eqref#1{(\ref{#1})}

\def\ket#1{|#1\rangle}
\def\bra#1{\langle #1 |}
\def\be{\begin{equation}}
\def\ee{\end{equation}}
\def\Tr{\text{Tr}}

\numberwithin{equation}{section}
\let\mc=\mathcal
\let\mb=\mathbb

\newcommand{\inv}{\frac{1}}
\newcommand{\half}{\frac{1}{2}}

\newcommand{\eps}{\varepsilon}

\newcommand{\de}{\delta}

\renewcommand{\th}{\theta}
\newcommand{\g}{\gamma}
\newcommand{\De}{\Delta}

\renewcommand{\a}{\alpha}

\renewcommand{\b}{\beta}
\renewcommand{\t}{\tau}

\newcommand{\s}{\sigma}
\newcommand{\Si}{\Sigma}

\title{Measurements in a closed universe}
\author{Daniel L. Jafferis,}
\author{Liza Rozenberg,}
\author{Debmalya Sarkar}

\affiliation{Department of Physics and Leinweber Institute for Theoretical Physics at\\ Harvard University, Cambridge, MA 02138, USA}
\emailAdd{jafferis@g.harvard.edu}
\emailAdd{erozenberg@g.harvard.edu}
\emailAdd{dsarkar@g.harvard.edu}

\date{\today}

\begin{document}

\abstract{In this work, we argue that the basic outputs of the closed universe gravitational path integral are conditioned expectation values. We focus on the closed universe solutions of two dimensional Jackiw Teitelboim gravity with negative cosmological constant and discuss appropriate observables and their computation from the GPI. We show that our approach resolves several puzzles encountered when discussing observables in closed universes: normalization, abelianization, and backreaction. We work out the Hilbert space translation for conditioned operators by mapping them to matrix model insertions. We explain how the resulting  expectation values have the interpretation of a quantum mechanical Hilbert space only approximately.
}

\maketitle

\section{Introduction}

In this work we take the closed universe, no-boundary gravitational path integral (GPI) \cite{Hartle:1983ai} as the guiding principle, and take some steps toward finding the rules for observables in quantum gravity that it implies. We argue that only conditioned probabilities are well defined in the GPI, which generalizes and refines various prior proposals related to observers \cite{Abdalla:2025gzn, Harlow:2025pvj, Harlow:2026hky, Zhao:2026mpl, Almheiri:2019hni,Penington:2019kki,Marolf:2020xie,McNamara:2020uza,Usatyuk:2024mzs, Usatyuk:2024isz, Marolf:2020xie}. We then translate the resulting  prescription into a Hilbert space language, using the relation of JT gravity with matter to matrix integrals \cite{Saad:2019lba,Jafferis:2022wez}. The resulting expressions have the form $\langle P| O | P \rangle/ \langle P | P \rangle$, but propositional observables\footnote{These are yes/no questions, which we take to have value 1 and 0.} do not map to projectors.

There is by now considerable evidence that bulk observables in quantum gravity are not simply complicated linear operators on a Hilbert space. Behind a horizon they appear to be state dependent \cite{Papadodimas:2012aq,Papadodimas:2013jku,Harlow:2014yoa,Papadodimas:2015xma,Marolf:2015dia}. An entangled state of two CFTs is a linear combination of product states, each with a disconnected bulk dual, and yet it can describe a connected interior \cite{Marolf:2012xe}. Moreover, the bulk to boundary map is linear on a code subspace, but no single code subspace can cover all of the states that should be semi-classical, and including them forces the map to be non-isometric \cite{Almheiri:2014lwa,Akers:2022qdl}.

These puzzles are sharpest in a closed universe. There the semi-classical Hilbert space is large, but the same arguments that explained the Page curve imply that non-perturbatively it is one-dimensional: every inner product factorizes through the no-boundary (Hartle-Hawking) state, $\langle \phi | \psi \rangle = \langle \phi | \text{HH} \rangle \langle \text{HH} | \psi \rangle$ \cite{Marolf:2020xie, Usatyuk:2024mzs, Usatyuk:2024isz, Harlow:2025pvj, Abdalla:2025gzn}.

We therefore turn to the closed GPI as the basic principle. By this we mean computing the expectation value of an insertion, not the wavefunction of the universe, which is a semi-classical object. Our focus will be on observables and the rules they obey; any Hilbert space that appears will be an output. \footnote{It would be interesting to understand the analogous string field theory path integral with a closed target space, to see how the results of this paper work in a UV complete theory.}

In universes like AdS, with a time-like boundary where the coordinates are frozen, a complete description can be given in terms of an ordinary quantum system at the boundary \cite{Maldacena:1997re,Gubser:1998bc,Witten:1998qj}. In closed universes there is no absolute anchor for time. This seems to conflict with the central role that time plays in quantum mechanics, at least via the ordering of operations, and it is a potential problem in any theory with gauged temporal diffeomorphisms, in which the ordering of events can fluctuate. In canonical quantization there is still a conventional operator algebra of observables defined on complete spatial slices, for example in York gauge \cite{York:1972sj,Witten:2022xxp}, and in perturbation theory the causal structure is not modified. However, the problem persists for the localizable observables that we are most interested in physically \cite{Page:1983uc,Marolf:1994wh,Rovelli:2001bz,Dittrich:2005kc,Giddings:2005id,Gary:2006mw,Tambornino:2011vg}, and it returns even for full slice observables once one sums over spacetime topology \cite{Coleman:1988cy,Giddings:1988cx}.

It might seem strange that the path integral could lead to different rules than ordinary quantum mechanics, given that the path integral can be derived from the Hilbert space formulation. However, in the GPI there is no ordering of operations for observables that are integrated over time, since an $i\epsilon$ prescription would not be diffeomorphism invariant. The situation is even more dramatic when summing over spacetime topology, where there may be no globally defined foliation by the spatial slices that a Hilbert space interpretation requires.

We consider two kinds of observables inserted into the GPI: full-slice observables, and localized observables of the form
\begin{align}
    \int d^d x \sqrt{-g(x)}\, \delta\big(f(\phi(x)) - f_*\big)\, O(x) \,.
    \label{eq:localizable}
\end{align}
The latter look like they should naturally be interpreted as conditioned measurements, even though they are not of the form $POP$ for any gauge invariant $O$. A way to make this precise is to consider what it would mean to write the square of the output in one's notebook.\footnote{That simple operation, closely associated in quantum mechanics to the eigenvalues of operators being the outputs of measuring them, is the origin of the Jordan product $A \odot B = (A+B)^2-A^2 -B^2$} That this would correspond to squaring $O$, not the entire integral, is the characteristic of a conditioned measurement. 

Un-conditioned observables in the GPI suffer from three problems. For an individual observable there is a \textit{normalization problem}: the expectation value of a probability need not be smaller than 1. For multiple observables there is an \textit{abelianization problem}, which is equivalent to the one-dimensionality of the non-perturbative Hilbert space. Geometrically, it corresponds to the sum over all orderings in the path integral. Moreover, the product of observables is usually dominated by configurations in which each one sits in its own universe. Finally, there is a \textit{backreaction problem} for localized conditions of the form ``the dilaton takes the value $\phi_*$'': such an insertion violates the constraints there.

All three issues are resolved by considering only conditioned sequential measurements. The localized observable \eqref{eq:localizable} becomes a conditioned measurement once we divide by the path integral with the pointer alone, that is, by the volume of spacetime in which the pointer clicks. Schematically, and ignoring for the moment the backreaction of the pointer,
\begin{align}
    \langle O \rangle_{f_*} = \frac{\int Dg\, D\phi\, D\Psi\; e^{-S} \int d^d x \sqrt{-g}\; \delta\big(f(\phi(x)) - f_*\big)\, O(x)}{\int Dg\, D\phi\, D\Psi\; e^{-S} \int d^d x \sqrt{-g}\; \delta\big(f(\phi(x)) - f_*\big)} \,.
    \label{eq:conditioned}
\end{align}
This resolves the normalization problem. The numerator and the denominator are no-boundary path integrals with the same conditioning, so they are dominated by the same saddle and share its action and one-loop determinant. The conditioned expectation value of the identity is then 1 by construction, and that of a window function is of order one rather than of order $e^{2S_0}$. Any overall phase of the gravitational path integral cancels in the ratio \cite{Maldacena:2024spf, Ivo:2025yek, Chen:2025jqm}, and so does the sum over all of the places where the pointer is satisfied, which is closely related to the measure problem in eternal inflation.

A particularly interesting class of such conditioned measurements involves keeping track of various events and the proper times between them, which is equivalent to introducing an idealized worldline, similar to an observer. The observer in this framework is better interpreted as a record, which is born at the first conditioning. We explain how a clock can optionally be included \cite{Page:1983uc,Chandrasekaran:2022cip}, and it is straightforward to extend the formalism to mortal or immortal observers that are present prior to the first measurement; all of these versions fit into the same framework. 

For example, ``what is $O$ a proper time $T$ after the pointer clicked, on the same worldline?'' is computed by
\begin{align}
    \langle {\cal O} \rangle_{f_*,T} = \frac{\int Dg\, D\phi\, D\Psi\; e^{-S} \int_{x,x',y} \delta_{f_*}(x)\; K_T(x,y)\; {\cal O}(y)\; K_T(x',y)^*\; \delta_{f_*}(x')}{\int Dg\, D\phi\, D\Psi\; e^{-S} \int_{x,x'} \delta_{f_*}(x)\; K_0(x,x')\; \delta_{f_*}(x')} \,,
    \label{eq:conditioned_record}
\end{align}
where $\int_x = \int d^d x \sqrt{-g}$, $\delta_{f_*}(x) = \delta\big(f(\phi(x)) - f_*\big)$, and $K_T(x,y) = \int dm\, e^{-imT}\, G_m(x,y)$ is the propagator of a record of mass $m$, integrated over the mass so as to fix the proper time along its worldline to $T$. The pointer appears twice because the measurement sits on a Schwinger-Keldysh fold: the record runs from the pointer to the measurement and back. In the denominator the two halves of the fold cancel.

This resolves the abelianization problem. In a sequence of conditionings and measurements, the events are explicitly connected by the worldline of the record. A geometry in which they sit in separate universes would have to cut the record, so those contributions are absent, and the proper times along the record fix the order of the events. The algebra of conditioned measurements is then no longer abelian, much as in the observer rules of \cite{Abdalla:2025gzn, Harlow:2025pvj}.

Finally, the record is not optional. In JT gravity, local stress-energy is conserved at the production of a record, since the conditioning couples to other fields. For example, if one conditions on the value of the dilaton, we show that in the back-reacted solution the record worldline is born at a Lorentzian conical defect at the point of measurement.

Therefore GPI is a machine that produces conditional probabilities. What axioms do they obey? We would like the analog of the Hilbert space formulation of quantum mechanics. 

In canonical quantization, observer-conditioned measurements can be interpreted
 conventionally by passing to an extended Hilbert space that includes a factor for an
observer \cite{Chandrasekaran:2022cip,Witten:2023xze,Harlow:2025pvj,Abdalla:2025gzn}. The sum over topology in the GPI obstructs this however, and we will find that they do not exactly obey the usual
rules of quantum mechanics.

To address this we turn to the toy model of JT gravity, including minimally coupled matter. These theories admit big bang cosmologies (with a big crunch in the AdS case). We will mostly focus on the case of closed universes with negative cosmological constant, since not all of the chord rules are known for de Sitter, as we explain in section \ref{closed_universe_physics}. The leading no-boundary topology is the sphere.\footnote{There is a subtlety in JT gravity, resolved in general $W(\phi)$ dilaton gravity or in higher dimensions, that there is a zero mode of the dilaton solution on the sphere. This will not be a problem for the observables we focus on.} We give examples of full-slice and localized conditioned observables in this context.

A more precise understanding is obtained by expressing the conditioned GPI observables in terms of the matrix model for JT gravity with matter. We find the exact dictionary that translates insertions in the GPI into insertions in the matrix model: localized measurements become formally single-trace insertions, while full slice observables are multi-trace. This relies on the non-trivial fact that the chord rules derived from situations with asymptotic boundaries also compute the correct answers for the GPI on compact spaces of given topology. We make some further checks of this, in addition to those performed in \cite{Jafferis:2022wez}. In some sense it follows from JT gravity being equivalent to $SL(2,\mathbb{R})^+$ BF theory up to the mapping class group, which only affects regions with handles, where it is taken care of by the matrix integral as in \cite{Saad:2019lba}. We then pass to a single instantiation of the disorder, as a model for a UV complete theory \cite{Blommaert:2019wfy,Saad:2021rcu}.

The resulting expressions are of the form $\langle P | O | P \rangle / \langle P | P \rangle$, in which the start state is not a choice; it depends on the conditioning, and on the theory via the no-boundary GPI. Successive measurements with idealized records give expressions like
\begin{align}
    \frac{\langle P |\, U_1^\dag P_2 U_2^\dag \, O\, U_2 P_2 U_1\, | P \rangle}{\langle P |\, U_1^\dag P_2 P_2 U_1\, | P \rangle} \,.
\end{align}
These act on a Hilbert space that is a double copy of the $e^{S_0}$ dimensional Hilbert space of the matrices, tensor a factor carrying the labels of the record (for example $L^2(\mathbb{R}^+)$ if it is a perfect clock with a continuous spectrum of positive mass) \cite{Chandrasekaran:2022cip,Witten:2023xze,Harlow:2025pvj,Abdalla:2025gzn}. 

We can consider this as a map ${\cal F}$ from physical conditioned observables (i.e. insertions into the GPI) into matrix operators. The map depends on the conditioning, since that affects the Hilbert space. It is linear, but it does not preserve the Jordan product, the operation of writing the square of an answer in one's notebook. So propositional observables do not map under ${\cal F}$ to projectors. This seems to be a realization of intrinsic uncertainty. We find that the corrections to $P^2 = P$ are of order $e^{-S_0}$, associated to bra/ket wormholes \cite{Chen:2020tes, Anous:2020lka,Fumagalli:2024msi}.

The basic physical operations associated to the algebraic structure of quantum mechanics are the Lie bracket, defined in terms of successive actions, and the Jordan product, defined in terms of the square of a measured quantity. Here the latter does not map to the square of the Hilbert space translation of the associated operators. Nevertheless, probabilities sum to 1 exactly, as expected.

Each ingredient of a conditioned measurement has its own translation, fixed given the properties of the record: a pointer, a measurement, and the propagation of the record for a given proper time each map to a definite matrix expression, independently of what else is inserted along the record. A conditioned measurement is then translated by concatenating these pieces. What does depend on the conditioning is the space on which the pieces act and the state in which they are evaluated. The factor of the Hilbert space that carries the labels of the record is determined by the kind of record that the protocol calls for, and the initial state $|P\rangle$ is determined by the first conditioning. In this sense ${\cal F}$ is a family of maps, one for each protocol, all built from a single dictionary.

The map is linear, because the GPI is linear in the insertion, and it takes the trivial measurement to the identity. The normalization of a conditional probability is the same expression with the identity inserted. So for a complete set of mutually exclusive outcomes $\Pi_a$ of a measurement, with $\sum_a \Pi_a = 1$, the probabilities add to 1 exactly,
\begin{align}
    \sum_a p_a = \frac{\langle P |\, \sum_a {\cal F}(\Pi_a)\, | P \rangle}{\langle P |\, {\cal F}(1)\, | P \rangle} = 1 \,.
\end{align}
What fails is not the normalization but the product: ${\cal F}(\Pi_a)\, {\cal F}(\Pi_b) \neq \delta_{ab}\, {\cal F}(\Pi_a)$.

Our results generalize and refine several recent proposals for including an observer in a closed universe. In those proposals an eternal observer is an additional ingredient: an observer worldline is included in the gravitational path integral as part of its rules \cite{Abdalla:2025gzn}, or the observer is a matter system that is entangled with a reference \cite{Harlow:2025pvj}. Here the record is included when forced by the constraints and is born at the first conditioning. The framework we introduce is more general, and allows discussion of arbitrary conditioned measurements. 

However, the earlier proposals can be described within the same framework. If the record is replaced by an immortal observer that is present before the first measurement, there is no initial pointer, and the expectation value in the state $|P\rangle$ becomes a trace over the same Hilbert space. This is essentially the proposal of \cite{Abdalla:2025gzn} translated into the matrix model, where the observer is a Gaussian matrix that is integrated over even in a single instantiation. One can also map the GPI of \cite{Harlow:2025pvj} to matrix model insertions, but there is an extra sum over labels, which is most natural if there is a physical reference Hilbert space. In the spirit of \cite{Harlow:2025pvj}, one could instead consider imperfect or potentially faulty records. This is just a localized conditioning in the GPI that is likely, but not certain, to have come from a prior measurement, and it would result in a formalism distinct from theirs. Expectation values in the no-boundary state defined by the same kind of ratio also appear in \cite{Zhao:2026mpl}, in a topological model of de Sitter space.

The idea that the predictions of quantum cosmology are conditional probabilities is an old one \cite{DeWitt:1967yk,Hartle:1983ai,Witten:2001kn,Strominger:2001pn}. Page and Wootters \cite{Page:1983uc} obtain time evolution from probabilities conditioned on the reading of a clock, in a stationary state of the universe. Gell-Mann and Hartle \cite{Gell-Mann:1989dby} formulate the quantum mechanics of a closed system in terms of probabilities for decoherent sets of histories, given an initial condition such as the no-boundary state \cite{Hartle:1983ai}, and Hartle's generalized quantum mechanics dispenses with states on spatial slices altogether \cite{Hartle:1992as}. Our record with a clock is close in spirit to the first, and our emphasis on observables rather than states to the second. In their standard form, however, these frameworks start from a Hilbert space, in which conditions and alternatives are projectors and histories are their products \cite{Wei:2025guh}. Here we start from the GPI, and the Hilbert space structure is an output. We find that it only approximately represents the conditioned observable algebra: propositional observables do not translate into exact projectors.

\paragraph{Overview of the paper}
The plan of this paper is the following: In section \ref{closed_universe_physics} we describe big-bang and big-crunch type closed universe solutions in AdS and dS JT gravity, for the pure gravity theory as well as including a minimally coupled matter field. We describe the canonical quantization of this theory, and contrast it with the non-perturbative quantization which includes summing over topologies, and results in a one dimensional Hilbert space. We also describe how a conical angle is a natural origin for a particle worldline in a generic classical solution of this theory, an observation that becomes important in later sections.

In section \ref{observables} we discuss the two kinds of observables we use in the paper: the full-slice observables, and the projected localized observables. For the full slice observables, we show they form an abelian algebra, and result in a trivial Hilbert space or a statistical average thereof if we allow for ensemble averaging of the theory.
Next we turn to the more interesting localized observables. We explain the challenges of defining gauge invariant localized observables, and how to overcome them. We then discuss three main issues gauge invariant observables in the path integral: 1. the problem of normalization, which suggests considering only conditioned expectation values as meaningful measurements, 2. the problem of abelian algebra of these observables, and 3. the problem of large backreaction, which is the most apparent when we try to condition on the dilaton in JT gravity.

In section \ref{subsec_localized_obs}, we introduce the main ingredients of our proposal. We resolve the three issues outlined in the previous section by suggesting a formalism for computing single and sequential conditioned expectation values using the gravitational path integral, and explain the ingredients in detail using the matrix model description of JT gravity. In section \ref{sec:example}, we demonstrate a simple example to compute a conditioned expectation value of such a localized observable, and show that the resulting answer in the semi-classical limit agrees with a gravity calculation in the same limit. In section \ref{nonlocal_observables}, we explain how to compute sequential conditioned expectation values for full-slice observables.

In section \ref{hilbert_space_picture}, we explain how the matrix model expressions for fixed matrix instantiation obtained in the previous sections can be interpreted as computing expectation values of observables in an effective Hilbert space. The interpretations are slightly different for the full-slice and the localized observables; we discuss both cases. We explain how this framework differs from the usual quantum mechanics rules for conditioned observables. 

In section \ref{prior_work} we compare our formalism and the resulting effective Hilbert space with the different notions of `observer Hilbert space' discussed in the literature. We discuss some open directions in section \ref{discussion}.

\section{Physics in closed universes} \label{closed_universe_physics}
In this section we lay the groundwork for the analysis in this paper by introducing the basic information about physics in closed universes, both with negative and positive cosmological constants. We review cosmological spacetime solutions (crunching universes), and how they differ from those with asymptotic boundaries. We describe geometries with conical defects and how those give rise to observer worldlines. We further explain how the ensemble descriptions differ from single instantiations of the theories. 

\subsection{Crunching closed universes in AdS JT gravity} \label{closedRecap}

In a closed universe with the topology $S^1 \times \mb{R}$, the (Lorentzian) JT gravity (with negative cosmological constant) action (without the boundary term) is given by \cite{Jackiw:1984je,Teitelboim:1983ux,Almheiri:2014cka,Maldacena:2016upp,Engelsoy:2016xyb,Jensen:2016pah}
\be \label{JTaction}
S_{JT}[g, \phi] = \inv{16\pi G_N} \int d^2x \sqrt{-g}\phi(R+2) + S_{top}
\ee 
where $S_{top} = -S_0\chi(M)$ is related to the Euler characteristic of the manifold. Its equations of motion are given by
\be 
R+2 = 0 \,, \quad \text{and } \ (-\nabla_\mu \nabla_\nu + g_{\mu\nu}\nabla^2 - g_{\mu\nu})\phi=0
\ee 
which have the following solution \cite{Usatyuk:2024isz, Usatyuk:2024mzs}: 
\be \label{bb_bc}
ds^2 = -dt^2 + b^2 \cos^2(t)d\s^2, \quad \phi(t) = \phi_* \sin(t)
\ee 
where $\s$ is a periodic coordinate such that $\s \sim \s + 1$, and $t \in (-\pi/2, \pi/2)$. This describes a closed universe that is born at $t= -\pi/2$, reaches maximal spatial length equal to $b$ at $t= 0$, and ends in a big crunch at $t= \pi/2$. Spacelike singularities like this are a common feature of higher dimensional closed universes \cite{Hawking:1970zqf}.

The metric in \eqref{bb_bc} is essentially the Lorentzian continuation of the Euclidean double trumpet metric commonly appearing in the discussion of AdS JT gravity, e.g. \cite{Saad:2019lba}. But under the Lorentzian continuation $t \to i\t$, the dilaton in \eqref{bb_bc} becomes imaginary, so it is not a real Euclidean solution to the full AdS JT gravity. This is consistent with the fact that Euclidean JT gravity doesn't have an on-shell solution for the double trumpet topology (with $\phi$ growing to positive infinity at both boundaries). Relatedly, while the metric in \eqref{bb_bc} has $t \to -t$ symmetry, the whole solution doesn't.

A similar example in the case of $\mathrm{AdS}_3$ gravity is obtained by performing a Lorentzian continuation of the Maldacena-Maoz wormholes \cite{Maldacena:2004rf, Cooper:2018cmb, Antonini:2022blk,Sahu:2023fbx,Antonini:2024mci,Engelhardt:2025vsp,Antonini:2025ioh} of the topology $\Si_{g,n}\times \mathrm{I}$. The result is a closed universe with $\Si_{g,n}$ spatial section, and big-bang and big-crunch singularities in the past and future. Unlike the discussion above, in this case both the Euclidean and Lorentzian solutions are real, or equivalently the Lorentzian solution has $t\to -t$ symmetry. One could also consider compact real hyperbolic three manifolds as no-boundary contributions to similar Lorentzian cosmologies, which is directly analogous to our two dimensional setup. 

The canonical quantization of the theory in this background can be carried out in the same way as \cite{Harlow:2018tqv}. Due to the lack of asymptotic boundaries (prior to analytic continuation), the quantization is very simple. The phase space is just two dimensional, spanned by the canonically conjugate variables $b$ and $\phi_*$, i.e. the spatial length of the maximal slice and the derivative of the dilaton value on that slice. Upon canonical quantization, the Hilbert space of states is spanned by states $\ket{b}$, with $\langle b \ket{b'} = \inv{b}\de(b-b')$ being the natural inner product. We will also frequently use the states in $\ket{E}$ basis, with 
\be \label{basis_change}
\langle b \ket{E} = \inv{\sqrt{E}}\cos(2\pi b \sqrt{E}) \ ; \quad \langle E_1 \ket{E_2} = -\inv{4\pi^2}\frac{E_1 + E_2}{\sqrt{E_1E_2}(E_1 - E_2)^2} \equiv K(E_1, E_2).
\ee 
Here $E$ denotes the invariant quantity $E \sim \phi^2 - (\nabla\phi)^2$ in a classical solution. Note that the label $E$ is not really an energy from the gravitational perspective, but it is related to the Euclidean continued cylinder picture, where $E$ is the eigenvalue of the random Hamiltonian at the boundary. As a result, the inner product above is just the universal spectral correlation function of the random Hamiltonian \cite{Brzin1993,Eynard:2007kz}. 

A state $\ket{\psi}$ can be written in the energy basis as 
    \be 
    \ket{\psi} = \int dE \, \psi(E) \, \ket{E}
    \ee 
The relation between the canonically quantized Hilbert space and the matrix model formulation of JT gravity that we will review further in a later section is as follows: the inner product between the states $\ket{\psi}, \ket{\phi}$ is given by 
\be 
    \begin{split}\label{inner_cq}
        \langle \phi \ket{\psi}_{CQ} &= \int dE dE' \phi^*(E')\psi(E)\langle E'\ket{E} \\
        &= \int dE dE' \phi^*(E')\psi(E)K(E',E)\\
        &= \langle \Tr \, \psi(H) \, \Tr \, \phi^* (H)\rangle^{SSS}_{conn, g=0} .
    \end{split}
\ee 
Essentially the inner product above is obtained by doing the (leading order) gravitational path integral on the Euclidean cylinder with boundary conditions representing $\psi$ and $\phi$.  

\subsection{Crunching closed universes in dS JT}
We can carry out a similar analysis for dS JT configurations with topology $S^1 \times \mathbb{R}$.  These solutions were also studied in \cite{Held:2024rmg, Alonso-Monsalve:2024oii}. The canonical quantization (CQ) follows in a similar way to AdS, as discussed in \cite{Cotler:2019nbi, Held:2024rmg, Maldacena:2019cbz, Cotler:2026jdz, Alonso-Monsalve:2024oii,Nanda:2023wne,Iliesiu:2020zld,Cotler:2024xzz}. The action for dS JT is 
\be \label{dSJTaction}
S_{JT}[g, \phi] = \inv{16\pi G_N} \int d^2x \sqrt{-g}\phi(R-2)
\ee 
Its equations of motion are given by
\be 
R-2 = 0 \,, \quad \text{and } \ (-\nabla_\mu \nabla_\nu + g_{\mu\nu}\nabla^2 + g_{\mu\nu})\phi=0 \, .
\ee 
Recall that for this setting, the constant of motion we call the energy is given by
\begin{align}
    E = \nabla_\mu \nabla^\nu \phi + \phi^2
\end{align}

We want a Lorentzian solution with the desired topology that is the analog of the big bang/big crunch cosmology in AdS. The space of solutions is more complicated in the dS case. There are three distinct classes of solutions because there are three conjugacy classes of the isometry group $\mathrm{SO}(2,1)$ of global dS${}_2$, so the three classes of cylinder topology solutions are obtained by taking the quotient by representatives of the three conjugacy classes (elliptic, hyperbolic and parabolic).

\paragraph{Elliptic class.} The metric is given by
\begin{align}
    ds^2 = -dt^2 + b^2 \cosh^2t \, d\sigma^2 \, , & \quad  \phi(t) = \phi_* \sinh t \\
    \sigma \sim \sigma +1 &
\end{align}
The spatial slice has minimum (non-zero) size at $t=0$ and grows towards $t\to \pm \infty$. The dilaton goes to $\pm \infty$ as $t\to \pm \infty$. The energy is given by
\begin{align}
    E=-\phi_*^2
\end{align}
and is negative if $\phi_*$ is real.

\paragraph{Hyperbolic class.} The metric takes the form
\begin{align}
    ds^2 = -dt^2 + b^2 \sinh^2t \, d\sigma^2 \, , & \quad  \phi(t) = \phi_* \cosh t \\
    \sigma \sim \sigma +1 &
\end{align}
The size of the spatial slice vanishes at $t=0$, resulting in a quotient singularity (the same type we encountered in AdS JT at the two ends of the spacetime). The energy is positive if $\phi_*$ is real:
\begin{align}
    E = \phi_*^2 \, .
\end{align}
The size of the spatial slice grows as $t \to \pm \infty$, and the dilaton goes to $\pm \infty$. From the $t<0$ side, the approach to $t=0$ looks like a ``big crunch", while from the $t>0$ side it looks like a ``big bang". Due to the quotient singularity at $t=0$, we should not consider the two halves $t>0$ and $t<0$ to be part of the same spacetime, and only one of them should be selected as a solution for fixed $b, \phi_*$. This is why this closed universe cosmological solution in de Sitter JT should be interpreted as only having $\mathcal{I^+}$ and no $\mathcal{I^-}$ (or vice versa). 

\paragraph{Parabolic class.} The final class is given by ``flat slicing'':
\begin{align}
    ds^2 = -dt^2 + b^2 e^{2t} d\sigma^2 \, , & \quad \phi(t) = \phi_* e^{t} \\
    \sigma \sim \sigma +1 &
\end{align}
The dilaton has the behavior $\phi \to 0$ as $t\to-\infty$ and $\phi \to \infty$ as $t\to \infty$. The spatial slice has minimum size $0$ at $t \to -\infty$ and grows exponentially as $t\to\infty$. The energy vanishes for this case, which in fact relates $\phi_*$ and $b$, hence giving a one-dimensional section of the phase space instead of two-dimensional in the case of the other two classes. This means that the parabolic class is measure zero in the phase space.

Which of the three classes we select for the closed universe measurements depends on the information we start with. The idea in both the AdS and dS case is that we fix the value of the dilaton at two time points, which tells us the energy $E$ of the relevant solution. We assume throughout that the fixed values for the dilaton are real. Based on the sign of $E$ we compute, we can then identify which of the three classes of geometries we should be looking at. In general situations, no specific solution is selected exactly, rather there is a leading classical saddle which is selected by the observable and the no-boundary path integral.

\subsection{Including matter} \label{JT_matter_CQ}
We can also consider closed universe quantization of  JT gravity with minimally coupled matter field $\Psi$ of mass $m$. We will be using the approach from \cite{Lin:2023trc} so we review it here in our formulation. The action has an additional term compared to $S_{JT}$ in \eqref{JTaction}:
\begin{align}
    S[g,\phi,\Psi] &= S_{JT}[g,\phi] + S_{m}[g,\Psi] \\
    S_m[g,\Psi] &= \frac12 \int_{\mathcal{M}} \sqrt{-g} \left( g^{ab} \partial_a \Psi \partial_b \Psi + m^2 \Psi^2 \right) \label{matterAction}.
\end{align}
The generalisation of the semiclassical Hilbert space is simple. Now in addition to the states with no matter insertion characterised by the length $b$, we can have states with any number of marked points, each characterising a matter insertion. So, the entire Hilbert space is a Fock space of states with zero, one, two and so on matter insertions. For a state with $n>0$ marked points, we need $n$ different parameters $b_i$ to specify the state, characterizing the different length segments between the marked points. We can equivalently use $n$ energies $E_i$. So the most general state can be written as  
\be 
\ket{\Psi} = \int dE\Psi_{(0)}(E)\ket{E} + \sum_{n=1}^{\infty} \int dE_i \Psi_{(n)}(E_1, \dots, E_n)\ket{E_1, \dots, E_n},
\ee 
where the term outside the sum represents the states with no matter insertion, which are also described by one `energy'. 

Although the state space is simple, computing the inner product of two states is quite complicated. The basic ingredient in the computation is the `chord diagram' rules of \cite{Berkooz:2018jqr,Lin:2023trc}, but there can be many nontrivial crossings of chords in our case. First of all, the particle number, ie. the number of insertions, is a conserved quantity in the canonically quantized theory, so the bra and ket must have the same number of insertions for nonzero overlap. First consider contributions without any chord crossing. Then energy labels in the bra and the ket should be the same, up to cyclic shifts. This contribution looks like 
\be 
\begin{split}
    \langle E_1, \dots , E_n &\ket{E_1', \dots , E_m'} \supset \vcenter{\hbox{\includegraphics[scale=0.25]{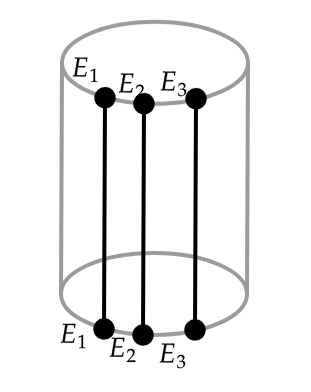}}} \\
    &= \de_{mn}\times \Big(\prod_{i=1}^n \de(E_i -E_i')g_{\De_m}(E_i, E_{i+1}) +\text{cyclic shifts} \Big)
\end{split}
\ee 
where $g_{\De_m}(E_1, E_2)$ is the matter propagator \cite{Jafferis:2022wez}, given by 
\begin{align}\label{eq:matter_prop}
    g_{\Delta_m}(E_i, E_{j}) = \frac{\Gamma(\Delta_m \pm i \sqrt{E_i} \pm i \sqrt{E_{j}})}{\Gamma(2\Delta_m)} \ ; \qquad \De_m = \half + \sqrt{\inv{4}+m^2}.
\end{align}

If particle lines cross,  the energies in the bra need not be all equal to the energies in the ket. Pictorially, the contributions look like 
\be 
\begin{split}
\langle E_1, E_2, E_3 \ket{E_1', E_2', E_3'} &\supset \vcenter{\hbox{\includegraphics[scale=0.25]{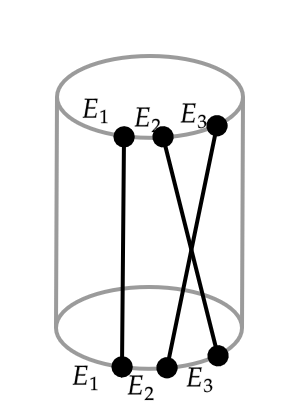}}} \\
&=  \prod_{i=1,2} \de(E_i-E_i')\times g_{\De_m}(E_1, E_{2})\times \left\{
\begin{matrix}
\Delta_m & \sqrt{E_1} & \sqrt{E_3} \\
\Delta_m & \sqrt{E_3'} & \sqrt{E_2}
\end{matrix}
\right\}.
\end{split}
\ee 
where we need to include a factor of $SL(2, \mb{R})$ $6j$ symbols for each crossing of the chords \cite{groenevelt2005,Kitaev:2018wpr,Blommaert:2018oro,Iliesiu:2019xuh}, also see \cite{Mertens:2017mtv, Jafferis:2022wez} for more details. This includes the complete effect of perturbative JT gravity interactions with the massive particles, equivalent to the summation of all gravity exchange diagrams. So far we discussed contributions to the inner product for each permutation of the particles. But that's not the full answer, as there can be nontrivial braiding of the matter lines as well, for example 
\be 
\langle E_1, E_2, E_3 \ket{E_1', E_2', E_3'} \supset \vcenter{\hbox{\includegraphics[scale=0.25]{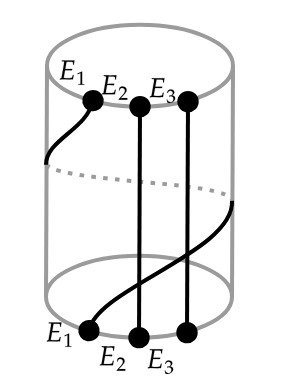}}}.
\ee 
Thus the inner product of states is quite complicated  even for the simple model of JT gravity with minimally coupled matter. This reflects the fact that even the free scalar coupled to gravity is an interacting theory. But we emphasize that it is known how to compute the inner product. 

We might also consider matter of $K$ different species. Then states with marked points will also have a label $j = 1, \dots , K$ to each marked point, and the inner product will also include a Kronecker delta imposing the matching of those labels. 

\paragraph{A note on dS}
Although most of the matter analysis is similar for dS, we must point out an important caveat. In AdS${}_2$ with a massive scalar field, the solutions to the Klein-Gordon equations have allowed operator weights $\Delta_{\pm} = \half \pm \sqrt{\inv{4}+m^2}$, which we can see are real regardless of the size of $m^2$. In the dS case, however, the weights are given by $\Delta_{\pm} = \half \pm \sqrt{\inv{4}-m^2}$, which have two regimes \cite{Sun:2021thf,Penedones:2023uqc}: 
\begin{itemize}
    \item[1.] $m^2 >\inv{4} \quad \Rightarrow \quad \Delta_\pm \in 1 \pm i \, \mathbb{R}_{> 0}$ 
    \item[2.] $0 \leq m^2 \leq \inv{4} \quad \Rightarrow \quad \Delta_\pm \in \mathbb{R}$.
\end{itemize}
In the case of regime 2, the behavior of the Klein-Gordon solution is similar to the AdS case. However, in the case of regime 1, the two solutions $\Delta_\pm$ are complex conjugates of each other. This means that since the weights of operators we insert in dS are now allowed to be complex, we can no longer assume that the dual operator is Hermitian. We will comment on how this affects the matrix model translation later.

\subsection{Non-perturbative quantization and one-dimensionality} \label{subsec_1D}
In \cite{Saad:2019lba,Stanford:2019vob,Eynard:2007fi,Mirzakhani:2006fta}, it has been shown that the non-perturbative quantization (NPQ) of JT gravity is given by a matrix integral. As a result of including the sum over topologies in the gravitational computation, the continuous label $E$ becomes discrete (albeit random), 
with level spacing set by the small number $e^{-S_0}$.  As a result, the inner product of the states is modified to 
    \be 
    \begin{split} \label{inner_npq}
        \langle \phi\ket{\psi}_{NPQ} &= \langle \Tr \, \phi^{*}(H) \, \Tr \, \psi(H) \rangle^{SSS}\\
        &= \langle \Tr \, \phi^{*}(H) \rangle^{SSS} \, \langle \Tr \,\psi(H) \rangle^{SSS}+\sum_{g=0}^\infty e^{-2g \, S_0} \langle \Tr \, \phi^{*}(H) \, \Tr \, \psi(H) \rangle^{SSS}_g
    \end{split}
    \ee 
i.e. we have to do the full matrix integral, not just compute the leading connected component as in \eqref{inner_cq}. 
Note that as a result of the sum over topologies, the non-perturbative inner product is very different from the canonically quantized answer \cite{Harlow:2026hky, Zhao:2026mpl,Harlow:2025pvj}. For large $S_0$ (i.e. order $\sim \inv{G_N}$), the first two leading terms in the inner product are the disk $\times$ disk contribution  
    \be \label{lead}
    \langle \phi\ket{\psi}^{NPQ}_{0} = e^{2S_0}\langle \Tr \, \phi^{*}(H) \rangle^{SSS}_{g=0} \langle \Tr\, \psi(H) \, \rangle^{SSS}_{g=0} \quad \sim \vcenter{\hbox{\includegraphics[scale=0.3]{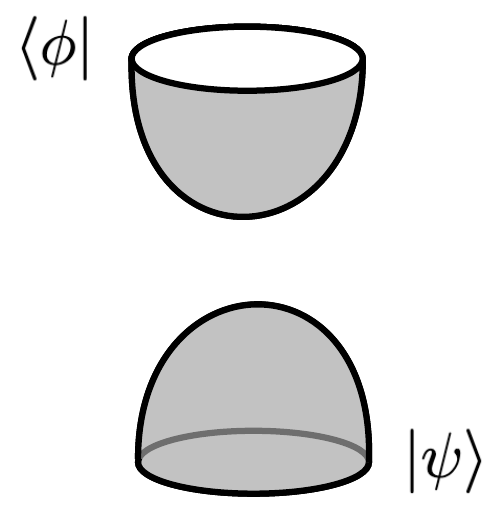}}}
    \ee 
    and the ``annulus" $+$ ``punctured torus $\times$ disk" contribution:
    \be 
    \begin{split} \label{sub}
        \scalebox{0.8}{$\displaystyle \langle \phi\ket{\psi}^{NPQ}_{1} $} &= \scalebox{0.8}{$\displaystyle \langle \Tr \, \psi(H) \, \Tr \, \phi^*(H) \rangle^{SSS}_{g=0}
        + \langle \Tr \, \phi^{*}(H) \rangle^{SSS}_{g=1} \langle \Tr \, \psi(H) \rangle^{SSS}_{g=0} + \langle \Tr \, \phi^{*}(H) \rangle^{SSS}_{g=0} \langle \Tr \, \psi(H)  \rangle^{SSS}_{g=1} $} \\
        &\sim \qquad \vcenter{\hbox{\includegraphics[scale=0.3]{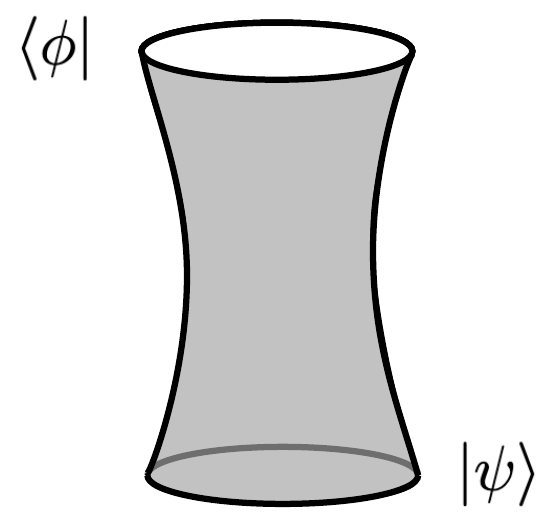}}} \qquad + \vcenter{\hbox{\includegraphics[scale=0.3]{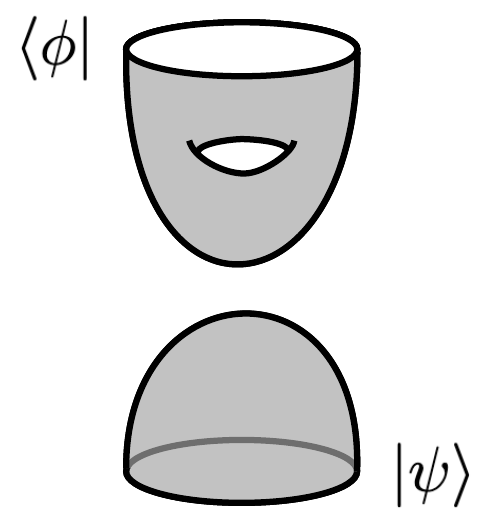}}} \qquad + \vcenter{\hbox{\includegraphics[scale=0.3]{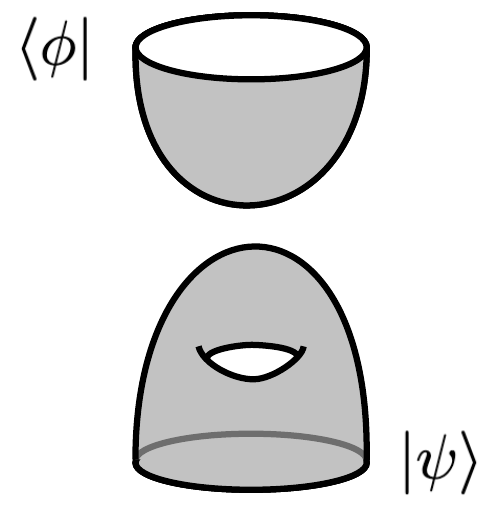}}}
    \end{split}
    \ee 
So we see that at leading order, the disconnected \eqref{lead} piece dominates the inner product.  At subleading order \eqref{sub}, the inner product is different from the canonical quantized answer. 
     
Moreover, we can make an even more surprising claim that the Hilbert space of states with the inner product \eqref{inner_npq} is one dimensional, with classical correlation due to the disorder averaging. These claims have been established in \cite{Usatyuk:2024isz,Harlow:2025pvj,Abdalla:2025gzn,Usatyuk:2024mzs,Marolf:2020xie,McNamara:2020uza,Engelhardt:2025vsp,Antonini:2025ioh,Kudler-Flam:2025cki,Liu:2025cml} from the perspective of observer algebras, which we will discuss in later sections\footnote{Note that the one dimensionality of the Hilbert space of closed universes in JT gravity can be avoided by imposing a different inner product rule between the states, similar to \cite{Penington:2023dql}, but we are not sure what principle would select such a prescription compared to the path integral logic of summing over all contributions.}. 

For the case of JT gravity with matter, the non-perturbative answers can be again obtained by a somewhat more involved matrix integral \cite{Jafferis:2022wez,Jafferis:2022uhu,Kolchmeyer:2023gwa}. The difference with the semiclassical answer is the clearest for the case of states with even number of matter insertions, where the disk $\times$ disk type diagrams contribute again. And in general, the full path integral answer differs significantly from the semiclassical answer. 

\subsection{Single instantiation theory}
The sum over topologies in JT gravity is dual to an ensemble of double-scaled random matrices $H$ living on the asymptotic boundary \cite{Saad:2019lba}. Connected geometries such as the double trumpet give non-factorizing quantities like $\langle Z(\beta_1) Z(\beta_2)\rangle \neq \langle Z_1(\beta_1) \rangle \langle Z_2(\beta_2) \rangle$, while in a conventional quantum system with a fixed Hamiltonian, the product factorizes exactly. The presence of disorder averaging and the resulting non-factorization properties \cite{Witten:1999xp,Saad:2018bqo,Blommaert:2021fob,Marolf:2020xie,Maldacena:2004rf,Harlow:2018tqv} make JT gravity a bad example for discussing realistic/top-down examples of holography. As a toy model of top-down holographic theories, we will talk about a \textit{single instantiation} of the JT matrix ensemble \cite{Saad:2021rcu,Mukhametzhanov:2021nea,Peng:2022pfa,Blommaert:2019wfy,Garcia-Garcia:2021squ}, i.e. fixing the eigenvalues $\{E_i\}$ of the random matrix $H$. The resulting theory doesn't have non-factorization problems for the obvious reason: there is no disorder averaging anymore. While the theory is very simple (it is fully determined by an (infinite) set of real numbers $E_i$), we will see it still carries the properties of closed universe quantum gravity, although often in a somewhat trivial way. 

Firstly, the RHS \eqref{inner_npq} becomes a product of two numbers, hence the resulting Hilbert space is one dimensional 
    \be 
    \ket{\psi} \to \Tr(\psi(H))\ket{1} \equiv \sum_{i}\psi(E_i)\ket{1}.
    \ee 
Another suggestive way to write it is the following:
    \be 
    \langle \phi \ket{\psi} = {\langle \phi \ket{HH}\langle HH \ket{\psi}} \ , \quad \text{where} \ \langle HH \ket{\psi} = \sum_i \psi(E_i) \equiv \Tr(\psi(H)) \, ,
    \ee 
where $H,E_i$ represent the fixed instantiation matrix and its eigenvalues respectively. So we can say there is only one state $\ket{HH}$ (Hartle-Hawking), and whatever inner product we want to find computes only the inner product with the Hartle-Hawking state inserted in the middle.

\subsection{Conical defects and worldlines}\label{conical_particle}
In the later sections of this paper, we will give a prescription for computing conditioned observables which involves a massive particle originating at a spacetime point and following a geodesic. This way of introducing a particle might at first seem wrong, as it might break the Gauss law constraint or diffeomorphism invariance. On the other hand, we will also see that if one naively tried to measure or project on the dilaton value, we get a large backreaction. We will resolve these two problems by demanding that the measurement of the dilaton (or a projection onto a particular value of the dilaton) at some spacetime point is always accompanied by a matter worldline originating from that point. It's important to note that this particle does not have an explicit coupling to the dilaton in the action -- rather, it is an abstract observer whose existence is necessitated by the discussion in this section. 

To show that the existence of an abstract observer arising from a point is consistent with the origin point having a conical singularity \cite{Maxfield:2020ale,Mertens:2019tcm,Eberhardt:2023rzz} (which is associated to the insertion of a function of the dilaton at that point, see \cite{Witten_2020}), we give a local classical description of the geometry here. Particularly, we will show that a conical angle source is precisely what's needed to satisfy the Gauss law across the particle worldline. 

Let's take a locally Euclidean solution 
\be \label{bb_bc_2}
ds^2 = dt^2 + \cosh^2(t)d\th^2, \quad \phi(t) = \phi_* \sinh(t)
\ee 
We can pick the point $t=0, \, \th=0$ as the origin of the particle. To create a conical angle there, we should find two geodesics starting at that point and extending in $t>0$, and identify the points on these two lines that have the same dilaton value. Denoting the affine parameter as $\t$, we can write the geodesic as 
\be \label{geodesics}
\sinh t(\t) = \sqrt{1 - \frac{J^2}{4}}\sinh\t \ ; \ \th(\t) = \pm\operatorname{arctanh}(\frac{J}{2}\tanh\t)
\ee
where $J$ for now is a parameter related to the conical angle. $\t=0$ corresponds to the origin, and the angular difference between the two geodesics is given by 
\be 
\a'= \arccos \Big(u_{(+J)}\cdot u_{(-J)}\Big) = 2\arcsin (\frac{J}{2})
\ee 
where $u_{(\pm J)}$ is the unit tangent vector.
So if we identify the points with same $\t$ on the two geodesics \eqref{geodesics}, it will lead to a Euclidean conical singularity with defect angle 
\be \label{conical_angle}
\a = 2\pi - \a'= 2\pi - 2\arcsin (\frac{J}{2})
\ee 

We want to interpret the identified line, sitting at $\th=0$ in figure  to be the geodesic of a massive particle: 
\begin{align}
    \vcenter{\hbox{\includegraphics[scale=0.35]{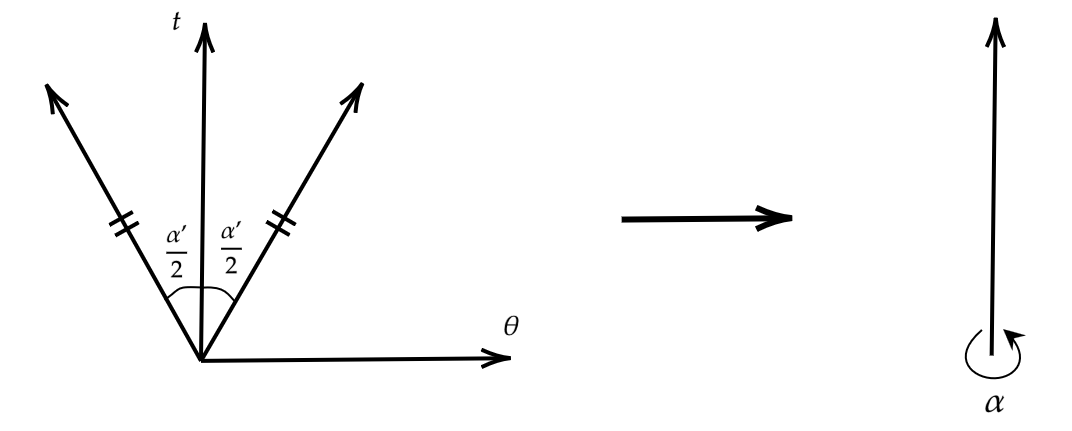}}} \
\end{align}
However, a massive worldline must have a constant jump in the normal derivative of the dilaton across it, which is proportional to the mass -- this is implied by the Gauss law constraint in two dimensions \cite{Usatyuk:2024mzs,Almheiri:2014cka,Maldacena:2016upp}. So, we have:
\be \label{m_dicont}
[\del_n \phi]^+_- = -m \ \ \text{(In units where $8\pi G_N=1$)}.
\ee 
Let's see whether the geometric way of creating a conical singularity satisfies this jump discontinuity. Along a geodesic of \eqref{geodesics}, the normal derivative can be computed as 
\be 
\del_n\phi = n^\mu \del_\mu \phi = n^t \del_t\phi =  \mp \frac{J\phi_*}{2} \, ,
\ee 
which is constant. So, we have the jump discontinuity across the identified geodesic given by
\be \label{alpha_discont}
[-\del_n \phi]\vert^+_- = J\phi_* = 2\phi_* \sin(\a'/2).
\ee 
For the interpretation of the particle being born at the conical angle's creation, \eqref{m_dicont} and \eqref{alpha_discont} have to match. So we conclude that a conical singularity with conical angle $\a$ in the background solution \eqref{bb_bc_2} creates a massive particle with mass given by 
\begin{align}
m = 2\phi_*\sin(\frac{2\pi-\a}{2}).
\end{align}

Note that for our applications later, we will have complex solutions to JT gravity with conical defects (with imaginary conical angles) that gives rise to massive particles with Lorentzian worldlines. The above establishes the existence of such solutions in the neighborhoods of the conical angle.

\section{Observables}\label{observables}

What does the non-perturbative quantization and the resulting one-dimensionality of the Hilbert space imply for physical observables in a closed universe? This is the primary question we would like to explore in this section, focusing on the closed universe JT and JT + matter theories. We will explain that for pure JT gravity, the choice of gauge invariant observables is very restricted, whereas the JT gravity + matter scenario allows for richer choices. We will show that we cannot treat such observables using the usual Born rule. Instead, they are treated as conditioned measurements with the associated normalization. However, they do not look like $\langle POP \rangle $ for some gauge invariant projector $P$ and operator $O$. We will also find that the naive algebra of these operators is abelian, and when acting on the Marolf-Maxfield Hilbert space \cite{Marolf:2020xie} it gives (a statistical average over) a one-dimensional Hilbert space.

We will show how to fix these issues and describe how to make consistent measurements in closed universes in sections \ref{subsec_localized_obs} and \ref{nonlocal_observables}.

\subsection{Full-slice observables} \label{full_slice}
There is a simple kind of observable that we can discuss in pure JT gravity. As explained in \cite{Usatyuk:2024mzs, Harlow:2018tqv}, the canonically quantized Hilbert space of this theory is spanned by states 
$\{\ket{b}\ , b\in \mb{R}^+, \bra{b_1}b_2\rangle = \inv{b_1}\de(b_1 - b_2)\}$, where $b$ represents the length of the maximal spatial slice of the closed universe. On this space we can define the following operator: 
\be \label{lc_obs_1}
O_f = \int b_1 db_1 b_2 db_2 \, f(b_1, b_2)\ket{b_1}\bra{b_2}.
\ee 
These can be thought of as changing the length of the bottleneck slice of the geometry, which is highly nonlocal. For this reason we sometimes call these types of observables ``full-slice" observables. 
A simple example is the projector onto a length interval $I = [b_1, b_2]$,
\be 
\mathbf{P}_I = \int_I db\, b \ket{b}\bra{b} \ \ \implies \ \ \mathbf{P}_I^2 = \mathbf{P}_I.
\ee 

Having defined it in the length basis $\{\ket{b}\}$, we can use the integral transform \eqref{basis_change} to express $O_f$ in $\{\ket{E}\}$ basis:
\be \label{lc_obs_2}
\begin{split}
O_f &= \int dE_1 dE_2 \Big(\int dE_1'dE_2'K^{-1}(E_1, E_1')K^{-1}(E_2, E_2') \\
& \qquad \qquad \qquad \qquad \times \int b_1 db_1 b_2 db_2 f(b_1, b_2)\langle E_1'\ket{b_1}\bra{b_2} E_2'\rangle \Big)\ket{E_1}\bra{E_2} \\
&\equiv \int dE_1 dE_2 \tilde{f}(E_1, E_2)\ket{E_1}\bra{E_2},
\end{split}
\ee 
where we have used the insertion of the identity $\mathbbm{1} = \int dE dE' K^{-1}(E,E')\ket{E}\bra{E'}$

Note that at this stage the energy basis is a continuous spectrum. Once we go to the theory which fixes a single instantiation of the matrix ensemble, then the labels $E$ become discrete. We might naively define the operator $O_f$ in this new theory to have the same expression as in the continuous case, now treating the $E$ labels as a discrete basis (hence replacing integrals with sums and so on):
\be
O_f := \sum_{E_1, E_2} \tilde{f}(E_1, E_2)\ket{E_1}\bra{E_2} \, .
\ee 
There is an important subtlety in the expressions outlined here which can teach us a lesson about abelianization of observer algebras. 
If we naively assume orthogonality in the $\ket{E}$ basis, then these observables do not form an abelian algebra, even though the latter is expected from a theory with a 1D Hilbert space. 

\subsection{Abelian algebra of full-slice observables} \label{onedimH}
 We will now take the full-slice observables described above and show that they form an abelian algebra. Importantly, we don't want to assume at the outset that the observables are acting on states in some Hilbert space. Rather, we demonstrate that it is an abelian algebra, and then show that acting it on states from a Hilbert space such as that of the baby universe QM of Marolf-Maxfield \cite{Marolf:2020xie}, we obtain (a statistical average over) a one-dimensional Hilbert space. 

We can use the following schematic representation for a full-slice observable, where we understand implicitly that we are taking an expectation value of such objects:
\begin{align}
\vcenter{\hbox{\includegraphics[scale=0.5]{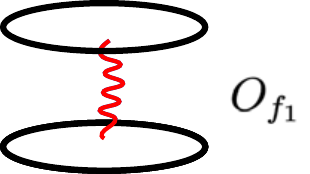}}}
\end{align}
So, all we have access to at this point are these observables, their algebra, and their expectation values computed by the GPI.  

Indeed, since in the GPI, there is no preferred ordering of insertions for these full-slice observables, their algebra is abelian. A schematic way to represent this is to write
\begin{align}
    \vcenter{\hbox{\includegraphics[scale=0.5]{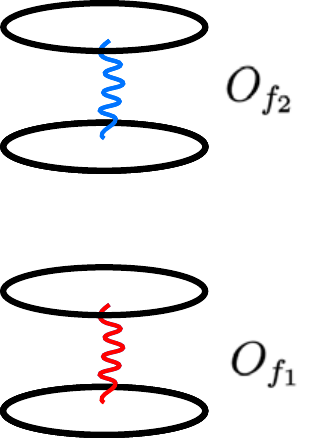}}}   \quad = \qquad \vcenter{\hbox{\includegraphics[scale=0.5]{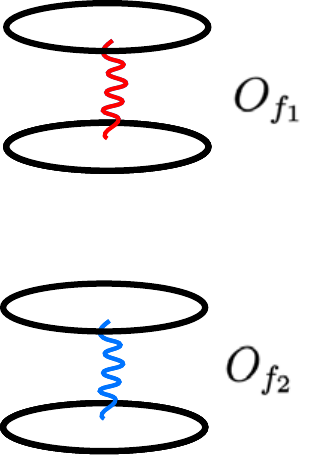}}} 
\end{align}
for two observables $O_{f_1}$ and $O_{f_2}$. 

Now, let's recall the construction from Marolf-Maxfield \cite{Marolf:2020xie}. There, operators $Z[J]$ create asymptotic boundaries with sources $J$. They mutually commute, and the path integral with $n$ boundaries defines the expectation value
\begin{align}
    \langle Z[J_1]\cdots Z[J_n]\rangle \, .
\end{align}
Here, the expectation value means taking the path integral over all bulk configurations, including all topologies, subject to the stated boundary conditions.
Quotienting by null states yields
the baby-universe Hilbert space, on which the $Z[J]$ are simultaneously
diagonalized by $\alpha$-states, such that 
\begin{align}
    Z[J]|\alpha\rangle &= Z_\alpha[J]|\alpha\rangle \, , \\
  \langle Z[J_1]\cdots Z[J_n]\rangle
  &= \sum_\alpha p_\alpha\, Z_\alpha[J_1]\cdots Z_\alpha[J_n],
  \qquad p_\alpha = |\langle\alpha|\mathrm{HH}\rangle|^2 \, .
\end{align}
Here, $|\mathrm{HH} \rangle$ is the state with no boundary, and the Hilbert space is made up of alpha states $|\alpha \rangle$, $\langle \alpha | \alpha' \rangle = \delta_{\alpha \alpha'}$. Indeed, our $O_f$ are like the $Z[J]$ of this discussion, so acting on the $|\alpha \rangle$ with $O_f$ does not change the $\alpha$. Hence, even though we started with a large baby-universe Hilbert space, it is actually just a statistical average over a one-dimensional Hilbert space \cite{Marolf:2020xie}.
If we fixed the $\alpha$ parameter, then we would have a one-dimensional Hilbert space since every observable is simply a number.

\subsection{Localized observables}

We now turn to more realistic observables, e.g. things measured by an apparatus in our universe, which should be localized in space. In pure JT gravity, the only localized observable one can talk about is the value of the dilaton at some given space-time point. However, this is not gauge-invariant as we need to pick a specific point for this procedure. The only way to make it gauge-invariant is to integrate it over the whole spacetime, but the resulting observable would not be localized anymore. This is a general problem in gravitational theories \cite{Torre:1993fq,Isham:1992ms,Donnelly:2015hta,Goeller:2022rsx}, talking about localized observables in the context of gravity in closed universes is difficult.\footnote{Note that this issue doesn't arise in gravity with a non-gravitational boundary (e.g. AdS space) since in that case there are well-defined localized boundary operators that we can talk about. So this issue is an artifact of closed universes.} 

For JT gravity with matter fields, the problem can be partially resolved. We can try to define local observables in terms of the matter field $\Psi$ relative to, for instance, the dilaton $\phi$. We can do this by asking questions like, ``what is the expectation value of the function $f(\Psi)$ of the matter field at a point where the dilaton value is $\phi_*$''? This is a valid localized observable because it is manifestly gauge invariant, and it picks out the points where the dilaton takes a specific value, so it is localized. The same construction can be used to define gauge invariant localized observables in higher dimensional gravity as well (as has been discussed in the literature, see \cite{Rovelli:2001bz, Giddings:2005id, Gary:2006mw}), where we fix values of certain fields and measure other fields at that point. 

Next, we need to determine what object needs to be inserted in the path integral in order to pose this question. We can try to measure this kind of observable by inserting the following object in the path integral: 
\be \label{local_obs_1}
\int d^2 \s\sqrt{-g} \, \de(\phi(\s) - \phi_*)f(\Psi(\s)).
\ee 
The dilaton delta function can also be thought of as fixing the temporal gauge \cite{Maldacena:2019cbz,Blommaert:2019hjr,Nanda:2023wne,Iliesiu:2020zld}. Depending on what observable is being measured, the function $f$ can change accordingly. A similar construction was discussed in \cite{Zhao:2026mpl} where it was called a patch observable. 

Strictly speaking, this form doesn't satisfy locality in the sense of only taking values at a specific point in spacetime. Although it is true that due to the delta function, the integral doesn't receive contributions from the whole spacetime, it can still get contribution from extended areas of the spacetime. For example, in the Big Bang/Big Crunch geometry of AdS JT gravity, where the dilaton is only a function of the time coordinate and is independent of the spatial coordinate, this kind of delta function gets contributions from an entire spatial slice. Even if the delta function picks up contributions from a locus of points, we should interpret the path integral in the following way: we should take the integral over $\s$ in \eqref{local_obs_1} and consider it to be part of the GPI measure. That is, the measure becomes 
\be \label{mod_GPI_measure}
\int Dg D\phi d\s \sqrt{-g(\s)},
\ee 
so it becomes a measure over 2d manifolds with a marked point, the $\sqrt{-g}d\s$ becomes the (diff invariant) path integral over this extra `modulus'. The path integral of \eqref{local_obs_1} can be interpreted as follows: First we pick a point $\s$ along with field profiles for $g, \phi, \Psi$, then we check for the condition $\de(\phi(\s)-\phi_*)$, if it's not satisfied it doesn't contribute to the GPI. If it is satisfied, then we compute $f(\Psi(\s))$ at that point, and integrate over the rest of the manifold profile, i.e. the metric $g$, the dilaton $\phi$ and the matter $\Psi$. Although this is just a rephrasing of the same calculation, this interpretation makes the observable manifestly localized. And the locus of points that satisfied the dilaton condition can now be thought of as different contributions to the new path integral including the extra modulus.

\paragraph{Normalization: } With the localized observable in \eqref{local_obs_1}, we can talk about its expectation value by inserting it in a gravitational path integral. But we should be careful about defining the correct normalization of the path integral expression. We can define observables that act as projectors on the matter field value, by choosing $f(\Psi(\s))$ to be a ``window'' function (meaning one which is non-zero in some finite window). If this observable is a good analogue of a realistic localized measurement, e.g. by a localized apparatus, then the sum over the projectors should be equal to one. It's important to note that if we were to simply compute the GPI insertion, we would have the same normalization problem as the full-slice case. Moreover, it is natural to interpret the observable as a conditioned measurement, by asking what values it could take, which is equivalent to the question of what operation corresponds to writing a function of the output.

This motivates us to suggest that the normalized expectation value should be computed by the following expression:
\begin{align} \label{cond_intro}
    \langle f(\Psi) \rangle^{grav}_{\phi = \phi_*} \sim \frac{\int Dg D\phi D\Psi e^{-S[g, \phi, \Psi]}\Big(\int d^2 \sigma \sqrt{-g}\, \de(\phi(\s) - \phi_*)f(\Psi(\s))\Big)}{\int Dg D\phi D\Psi e^{-S[g, \phi, \Psi]}\Big(\int d^2 \sigma \sqrt{-g}\, \de(\phi(\s) - \phi_*)\Big)}
\end{align}
We emphasize that from the point of view of the modified path integral over spacetime with a marked point \eqref{mod_GPI_measure}, this is the natural normalization. To make things clear, the delta function projector makes the observable `localized', the integral $\int \d^2\s$ makes it gauge invariant, and the proper normalization in \eqref{cond_intro} makes this a `conditioned' expectation value.  Importantly the physical quantity involves a path integral over $g$ (and other fields) both in the numerator and the denominator\footnote{Intuitively, this corresponds to averaging over the manifolds where the condition specified by the projector is met, normalized by all possible manifolds. In contrast, only doing the $g$ integral once for the ratio is like knowing the manifold with the condition met, normalizing by its volume, and then averaging over choices of manifolds. The latter choice is not what we are looking for, since this does not result in its interpretation as a conditioned measurement.}. While the first two properties are demanded by us, the conditioned statement came out as a consistency condition for the observable to have physical interpretation. 

An important point to keep in mind for this discussion is the following. In path integrals, only the inserted observables are ``real'', in the sense of fixed and Lorentzian. The rest is integrated over, and is simply the mathematical calculation of the off-shell quantum amplitude. This is true even if we use saddle point evaluation as a calculational tool. Therefore, any additional rule that constrains that integrated part of the spacetime either violates the logic of the path integral or changes the definition of the theory, in a non-local way (unless it can be written as a single integral over spacetime like the action).

This motivates us to claim that \textbf{all gauge invariant localized observables in closed universe quantum gravity are actually conditioned expectation values}, and their computation differs from the usual quantum mechanics rule for expectation values used to compute the expectation value of a field operator in QFT, for example. The reader should contrast this with non gravitational QFTs. For QFTs in nondynamical spacetime, there is a one-to-one correspondence between localized observables and localized field operators, given by the path integral and the usual Born rule for the expectation value. But as we have established, that is no longer true when spacetime is dynamical, especially in the case of a closed universe. 

The key point is that \eqref{cond_intro} cannot be written as a product $\langle POP\rangle $ for gauge invariant projector $P$ and operator $O$.  This is because there is no gauge invariant local field $O$ that represents $f(\Psi)$: either it's localized at a point and not diffeomorphism invariant, or it needs to be integrated over spacetime, and hence not local. 

\subsection{Algebra of localized observables}\label{local_abelian}
With the working definition of a localized observable, we should next study the algebra of such observables. The first question that needs to be addressed is, how do we define a product of two such observables? One naive way would be to just include the product inside a path integral, and normalize appropriately as follows:
\be
\begin{split} \label{local_prod}
    & \scalebox{0.85}{$\displaystyle \langle f(\Psi)_{\phi_1} g(\Psi)_{\phi_2} \rangle^{grav} $} \\
    &\sim \scalebox{0.85}{$\displaystyle
      \frac{\int Dg D\phi D\Psi\, e^{-S[g, \phi, \Psi]}\Big(\int d^2 \sigma \sqrt{-g}\, \de(\phi(\s) - \phi_1)f(\Psi)\Big)\Big(\int d^2 \sigma' \sqrt{-g}\, \de(\phi(\s') - \phi_2)g(\Psi)\Big)}
           {\int Dg D\phi D\Psi\, e^{-S[g, \phi, \Psi]}\Big(\int d^2 \sigma \sqrt{-g}\, \de(\phi(\s) - \phi_1)\Big)\Big(\int d^2 \sigma' \sqrt{-g}\, \de(\phi(\s') - \phi_2)\Big)}
    $}
\end{split}
\ee
While this seems like a fine definition of a ``product" of observables, there are two main problems which makes the answer of \eqref{local_prod} incompatible with the desired interpretation. The first problem is that to make the operator well-defined, we need to replace the delta function by a smooth window function. Then in the pair of integrals, there will be the region where $\sigma$ and $\sigma'$ are on top of each other. This will lead to a UV-divergent singularity for any values of $\phi_1$ and $\phi_2$ (or at least for a finite range, if one considers window functions that are identically zero outside some domain). This is fine in a QFT, as we use the `$i\eps$ prescription' next to shift the operators to small Euclidean time, and compute the commutator of operators. But in a gravitational theory, such an $i\eps$ prescription breaks diffeomorphism invariance, hence it's not allowed. In short, the expression \eqref{local_prod} doesn't provide a prescription for choosing an ordering. Second, we could say that the way to ensure a specific time ordering is through the parameters $\phi_1$ and $\phi_2$, since $\phi$ can act as a global time in a given solution. This is true at the level of saddle point analysis, i.e. semiclassical physics, but once we do the full path integral, we are summing over all possible profiles for $\phi$, and $\phi$ fails to define a time ordering in \eqref{local_prod}. Moreover, this is still a symmetrized product of operators. Unlike in the case of a commutator in quantum mechanics, there is no way to put an operator at a later $t$ value before or after the one at an earlier $t$ value. (Sometimes we phrase things in terms of equal time commutators, which here corresponds exactly to the case of equal $\phi_i$.

Indeed, since there is no relation imposed between $\phi_1$ and $\phi_2$, the leading contribution to the path integral will come from a factored product, where $f$ and $g$ are measured in separate universes, as we will shortly see. In other words, something like \eqref{local_prod} will end up computing a symmetrised product of $\langle f\cdot g\rangle $ and $\langle g\cdot f\rangle $, and we will obtain an abelian algebra, just like the case of `full slice' observables. 

\paragraph{From the matrix model:} There is a simple way to concretely see the abelian algebra, and more specifically the factored product nature of \eqref{local_prod} using the matrix model language for the JT gravity +matter GPI, which we explain below.  

To translate the integrated observable \eqref{local_obs_1} into the matrix model, first let's forget about the matter field and ask what an integrated function of the dilaton translates to in the matrix model. In \cite{Witten_2020} it was shown that under some restrictions, the function translates to a single trace operator of the Hamiltonian $H$ \cite{Maxfield:2020ale,Turiaci:2020fjj,Eberhardt:2023rzz}, see Appendix \ref{appA} for a short derivation. Schematically, we obtain (we won't need the exact expressions for the following argument) 
\be 
\int d^2\s \sqrt{-g}\de^{\eps}(\phi - \phi_*) \leftrightarrow \Tr F_{\phi_*}(H)
\ee 
where the exact expression of $F_{\phi_*}(H)$ is given in Appendix \ref{appA}. We should note that a delta function in the dilaton might not satisfy the criteria for which this relation of \cite{Witten_2020} holds, but we can circumvent this by regularizing the delta function such that the regularized version satisfies it, hence the subscript $\eps$ on the delta function. The details of the regularization will not be important for us.

Now we can look at the case of including matter insertions. Let's simplify the discussion by considering a simple function of the matter field of the form
\be 
f(\Psi) = \Psi^m.
\ee 
Following similar logic, this observable can also be translated into a single trace operator in the matrix integral of JT gravity + matter \cite{Jafferis:2022wez}, see Appendix \ref{appB} for a derivation. The final result is
\be
\begin{split} \label{local_obs_MM}
\int d^2\s \sqrt{g}\de(\phi-\phi_*)\Psi^m &\leftrightarrow\Tr \,  F_{\phi_*,m}(H, M_\Psi) \\
&\equiv \scalebox{0.85}{$\displaystyle \prod_i\int dE_i \, \rho(E_i) f_{\phi_*}(E_1, \dots, E_m) M_{\Psi,12} M_{\Psi, 23} \dots M_{\Psi, m1} $},
\end{split} 
\ee
where $M_\Psi$ is the matrix corresponding to the matter field $\Psi(\s)$. Therefore the product of observables in \eqref{local_prod} can be rewritten as 
\be \label{local_prod_MM}
\langle \Psi^m_{\phi_1} \Psi^n_{\phi_2} \rangle^{grav} \sim \frac{\int dH dM_\Psi e^{-S_{JT+m}[H, M_\Psi]} \Tr(F_{\phi_1, m}(H,M_\Psi)) \Tr(F_{\phi_2, n}(H, M_{\Psi}))}{\int dH dM_\Psi e^{-S_{JT+m}[H, M_\Psi]}\Tr(F_{\phi_1}(H))\Tr(F_{\phi_2}(H))}.
\ee 
If we focus on the numerator of \eqref{local_prod_MM}, we again see the same issue we faced before: the leading contribution comes from a disconnected diagram (for $n, m$ even): 
\begin{align}  
\langle \Tr F_{\phi_1, m}(H,M_\Psi) \Tr F_{\phi_2, n}(H, M_{\Psi}) \rangle \sim \, & \langle \Tr F_{\phi_1, m}(H,M_\Psi) \rangle_{g=0}  \langle \Tr F_{\phi_2, n}(H, M_{\Psi}) \rangle_{g=0} \\
&\qquad \qquad+ \text{ subleading terms}. \nonumber
\end{align} 
In the disorder averaged theory, there are subleading contributions from higher topology, but even with those contributions, it's not clear how \eqref{local_prod_MM} has an interpretation of consecutive measurements. And in the single instantiation theory, the disconnected piece is the full answer, so we end up with an abelian algebra of observables again. 

\subsection{Large backreaction} \label{issueswithdelta}
There is another problem with the observable \eqref{local_obs_1} with a projection on the dilaton. The equation of motion for the dilaton is very rigid, so measuring it in a small region determines the global solution. This can result in large backreaction that changes the effective location of the measurement. This may seem to be a more specific or practical issue, but should be understood as a special case of the principle that diffeomorphism invariant theories really only make sense on-shell. 

To understand the issue in detail, consider the usual black hole solution, where knowing the boundary value of the dilaton (or equivalently its value at the horizon) determines the full dilaton profile on the disk. Set $f(\Psi(\s))=1$ in \eqref{local_obs_1} and insert it in the two sided black hole geometry, i.e. the Euclidean disk and compute its semiclassical expectation. To keep it more general, let's also replace $\de(\phi-\phi_*)$ with a general function $f(\phi)$ which is peaked around $\phi_*$. So we are looking at 
\be 
\int d^2\s\sqrt{-g}f(\phi)
\ee 
where $f(\phi)$  is peaked around some value $\phi=\phi_*$. Note that in our discussion about conditioned expectation values, this will appear in the denominator, e.g. see \eqref{cond_intro}.

We know the value of the dilaton at the horizon is related to the boundary energy $E$ via $\phi_H=\sqrt{E}$ (in appropriate units) . 
 
\begin{align}\label{f_localize}
    \vcenter{\hbox{\includegraphics[scale=0.35]{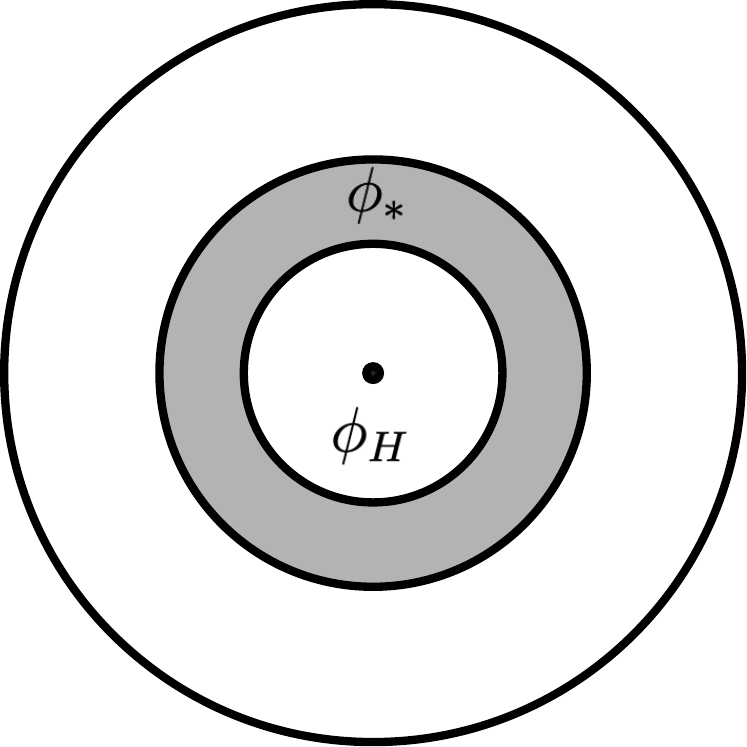}}}
\end{align}
The (non-normalized) expectation value of such an object should be given by
\begin{align}
    \int D\phi Dg e^{-S[g, \phi]} \int d^2\s \sqrt{-g}f(\phi(\s)).
\end{align}
Without the insertion, the on-shell action is given by $e^{-S} \sim e^{S_0}e^{2\pi \phi_H - \beta \phi_H^2}$. 

Assuming there is no large backreaction from the $f(\phi)$ insertion, the contribution from the insertion should only be coming from a localized region $A_*$ where the function $f$ is peaked, i.e. $\phi\sim \phi_*$ (see fig. \eqref{f_localize}): 
\begin{align}\label{eq:expected}
    \int D\phi e^{-S} f(\phi) \vert_{classical} \sim e^{S_0}e^{2\pi \phi_H - \beta \phi_H^2} f(\phi_*) \times A_*.
\end{align}
This is our desired result, we want the projector $f$ to pick out points where the dilaton condition is (approximately) satisfied. And when this is used as a normalization in a conditioned expectation value, \eqref{eq:expected} will correctly normalize by the volume of solutions. 

On the other hand, computing the insertion from a MM perspective, which would be given by $\langle\Tr(e^{-\beta H}) \Tr(\tilde{f}(H)) \rangle_c$ (where $\tilde{f}(H)$ is the matrix model translation of the function $f(\phi)$, following Appendix \ref{appA}), we are supposed to get an exact answer. We can use the expression for $\delta \rho$ from \cite{Witten_2020} to compute:
\begin{align}
 \int D\phi e^{-S} f(\phi) \vert_{MM} &= \int dE e^{-\beta E} \delta \rho_0(E) \sim \int dE e^{-\beta E} \frac{e^{2\pi \sqrt{E}} f(\sqrt{E})}{8\pi \sqrt{E}} \\
 & \sim e^{S_0} e^{2\pi \phi_H-\beta \phi^2_H}f(\phi_H),
\end{align}
which does not match the expected answer unless we fine-tune $f$ to be peaked around $\phi_H$, which is impossible to do in a saddle independent way. We can't really interpret such a setup as a measurement or a valid normalization. This tells us that inserting the object \eqref{local_obs_1} in the gravitational path integral doesn't have the intended probe measurement interpretation. 

We emphasize that this is not a failure of the MM translation. Rather, it is an issue in the naive prescription for measuring the expectation value we talked about above. This is because the on-shell solution has a conical angle at the insertion of $f$ which forces that point to be at the extremum of the dilaton. This happens because otherwise it can't satisfy the Gauss constraint, in other words, it breaks local stress-energy conservation (in absence of extra interaction terms). On the other hand, we saw in section \ref{conical_particle} that an insertion of $\int d^2\s \sqrt{-g}e^{-\a \phi}$, i.e. an insertion of a conical defect, is a natural origin of a particle worldline of definite mass, and this configuration respects the JT gravity version of the local stress energy tensor conservation (which is related to the jump discontinuity of the dilaton along the particle worldline being equal to the mass of particle). 

This motivates us to propose the following: to interpret the localized dilaton object discussed above as a measurement, it should be accompanied by a particle worldline (of variable mass) originating from the same point. We will explore this more in the next section.

\paragraph{Summary:} In summary, we saw that while the localized observables of the form \eqref{local_obs_1} seem like a valid choice of localized bulk observables in JT gravity coupled to matter, it has several problems, when computed using the gravitational path integral. 
\begin{enumerate}
    \item We saw that \eqref{local_obs_1} doesn't match the expected answers, and the normalization prescription is unclear. This leads to the conclusion that only conditioned expectation value (like \eqref{cond_intro}) make sense. 
    \item We realized that even with the correct normalization, we don't have a way to do sequential measurements  consistently. The naive product \eqref{local_prod} or \eqref{local_prod_MM} is dominated by factorized answers, which is a reflection of the triviality of the underlying Hilbert space. 
    \item Lastly, we noticed in section \ref{issueswithdelta} that projected observables involving the dilaton backreact significantly when inserted in the GPI, and hence give very different answers from their physical expectations. While this was very clearly seen for the dilaton, we believe projecting on other fields (e.g. another matter field coupled to gravity) will also lead to similar inconsistency, although they might be more subtle.  
\end{enumerate}

In the next section, we will show that one way to solve the large backreaction problem is to allow a `record' worldline to originate whenever we do a projection on the dilaton, along the lines of the discussion in section \ref{conical_particle}. Along with solving the backreaction issue, it will also solve the other two problems mentioned above, namely it will have the correct normalization that is compatible with the physical measurement, and it will let us define a sequential product of operators that won't result in an abelian algebra.




\section{Conditioned and sequential localized observables}\label{subsec_localized_obs}

In the previous section, we demonstrated the problems of interpreting the observable $\int d^2\s \sqrt{-g}\de^{\eps}(\phi - \phi_*)$ (or a more general $\int \d^2\s \sqrt{-g}f_{\phi_*}(\phi)$ with $f_{\phi_*}$ peaked around $\phi_*$) as a meaningful local measurement of the dilaton. The arguments in the previous sections motivate us to propose the following: to interpret the localized dilaton object discussed above as a measurement, it should be accompanied by a particle worldline (of variable mass) originating from the same point. Therefore in our formalism, it is useful for \textbf{a local projection or measurement to be accompanied by a record}.

In principle, we could take this to be a physical interaction in the theory,  associated to an appropriate record field-dilaton interaction term in the action, similar to what was done in for example \cite{Harlow:2025pvj}. Then the conditioned observable will just be conditioning on the existence of the record field, and one needs to include the desired contributions where it was produced by the coupling with the dilaton and by other mechanisms (like pair production). The question of whether the first gives the larger contribution is a theory- and record-dependent question, but we do know that is a criteria we want from a useful record. We address this question more in the discussion. 

For this analysis, we will treat the record as an abstract object, entering the computations only in the way we describe in this section and not directly through the action. We will see below how this construction (along with a few more steps) gives us a way to define observables which satisfy the following conditions:
\begin{enumerate}
    \item agree with the physical expectation, i.e. have appropriate normalization, 
    \item give a well defined prescription of sequential measurements that is not trivial, 
    \item have clear meaning in terms of classical solutions. 
\end{enumerate}
Hence, it solves all of the problems mentioned earlier. The observable will necessarily be a conditioned expectation value, following the discussion near \eqref{cond_intro}. 

Before going into the details of the prescription, let us understand what kinds of question it will give answers to. An example for JT gravity with matter would be: \\\textbf{Conditioning on the fact that the dilaton value is measured to be $\phi_*$ at a point (and creating a record $\Omega$ due to the conditioning), what is the expectation value of a function of the matter field $f(\Psi)$ after proper time $T$ along the record worldline?}\footnote{This is similar in spirit to the `detector observables' of \cite{Marolf:2009wp}.}

We explain below how to compute the answer to such a question in increasing order of precision, at the level of classical geometry, using the Euclidean GPI, and using the matrix model description of JT gravity.

\subsection{Gravitational Path integral}
The next question is, how to compute this composite observable using the no boundary gravitational path integral formalism? Since the question has explicit Lorentzian time in it, we expect the path integral to have contribution from complex manifolds, and the contour of integration will be of Schwinger-Keldysh type \cite{Schwinger:1960qe,Herzog:2002pc,Skenderis:2008dg,Kontsevich:2021dmb,Witten:2021nzp,Colin-Ellerin:2020mva,Marolf:2022ybi}, similar to \cite{Skenderis:2008dh, Glorioso:2018mmw}. Moreover, at the start and end of the Lorentzian section, we insert the operator $P_{\phi_*}$ that projects the dilaton value to $\phi_*$, and the contour for the Euclidean time $\tau$ coordinate will look like the following:
\be \label{fig:contour_general}
\vcenter{\hbox{\includegraphics[scale=0.3]{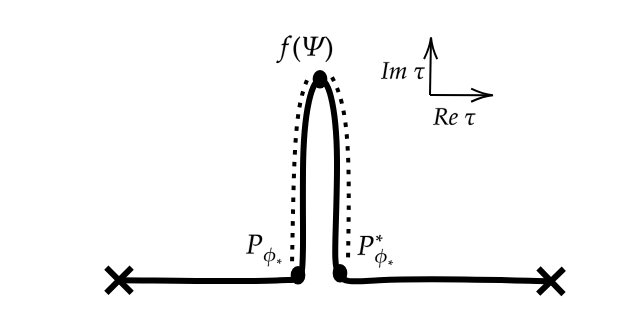}}},
\ee 
with the complex conjugated operator $P^*_{\phi_*}$ inserted at the end of the Lorentzian excursion. The Lorentzian section will include the record worldline (denoted by the dotted line), with its own action. Generally a particle worldline has fixed mass, but since in the question we are treating it as a clock \cite{Page:1983uc,Wei:2025guh,Chandrasekaran:2022cip,Witten:2023qsv}, and fixing its `length' instead, we should add the appropriate action. In other words, we can have the usual particle worldline action, but additionally integrate over its mass, and impose projectors on the proper time inside the path integral. We can equivalently treat the record worldline as nondynamical, but rather as a domain wall or as boundary conditions on the other fields. For instance, we could fix the jump discontinuity of $\del_n \phi$ or fix the Lorentzian length (which would be more similar to having a clock). For the latter, this means we need to integrate over the mass of the record, which is the approach we take for this paper. For the ends of the worldline, we should insert (but not exponentiate) appropriate interaction terms $P_{\phi_*}[\phi, \Omega]$ between the record and the dilaton, which results in the  conical defects in the classical saddle. Lastly, at the top of the record worldline, we insert a specific kind of record-matter interaction $O_f[\Omega, \Psi]$, that measures the function $f(\Psi)$ at that point. The form of the interactions for a simple case will be derived in the next section. Given these boundary conditions, we should path integrate over the metric, dilaton and the matter field. The whole path integral will schematically look like 
\begin{align} 
N = \int_{SK} d\De_{\Omega} D[g,\phi, \Psi] & \exp\Big[-S[g, \Psi] - S_{clock}[\Omega] \Big] \nonumber \\
& \times \Big(P_{\phi_*}[\phi, \Omega] e^{-i\De_\Omega T}O[\Omega, \Psi] e^{i\De_\Omega T}P^*_{\phi_*}[\phi, \Omega]\Big).
\end{align} 

This is just the numerator, the denominator of the normalized conditioned expectation value will involve another no boundary GPI which is very similar to the above. It will involve the insertion of $P_{\phi_*}$ and its complex conjugate at the same points, but it won't have the operator insertion at the tip of the Lorentzian excursion. Equivalently the two parts of the Lorentzian contour will cancel out, but the contour connecting the $P_{\phi_*}$ and $P^*_{\phi_*}$ will contain a record worldline. 

Let us schematically explain how this formalism solves the three issues described in the earlier section. We are supposed to match the answer of this GPI calculation with the classical answer in the case when the GPI is dominated by one saddle. In a generic theory, this requires nothing further: saddles are isolated, and the
argument below applies to each of them. However, pure (AdS) JT gravity on the sphere is special in this respect. The metric is fixed to $R=2$, but the dilaton eom $\nabla_\mu\nabla_\nu\phi + g_{\mu\nu}\phi = 0$ is solved by any $\ell=1$ harmonic:
\begin{align}
    \phi = \phi_h \cos \theta \, , \qquad \text{up to } \mathrm{SO}(3) \, \text{rotation}.
\end{align}
Since the action is linear in $\phi$, it takes the same value on this entire family.  The saddles are therefore not isolated: there is a zero mode, and without further input the path integral is an integral over the moduli $\phi_h$ and $\mathrm{SO}(3)$ rotation (minus 1 mode removed due to worldline being fixed and not integrated over), rather than an expansion around one classical solution. Conditioning on enough observations removes this degeneracy. For example, projecting on the dilaton value at multiple points (this is the example we will investigate in more detail in section \ref{sec:example}) fixes the moduli and selects a single member of the family. Since the conditioning fixes the saddle, the numerator and the denominator will have the same saddle and on-shell action\footnote{To be precise, when this statement is true, we can interpret the insertion as a probe measurement, and vice versa.}, furthermore the one-loop determinant around this saddle will also be the same. Hence the large on-shell action and $O(1)$ one-loop determinant will cancel out in the saddle point approximation, and we can expect the inserted operator evaluated in this saddle to be equal to the classical answer. Schematically, 
\be 
\begin{split}
    &\langle f(\Psi) \rangle_{P_{\phi_*}} \sim \frac{\int D[g, \Psi]e^{-S+[\dots]}\Big[P_{\phi_*}e^{-i\De T}\Big(\int d^2\s f(\Psi)\Big)e^{+i\De T}P^*_{\phi_*}\Big]}{\int D[g, \Psi]e^{-S+[\dots]}\Big[P_{\phi_*}P^*_{\phi_*}\Big]} \\
    &\xrightarrow{\text{saddle point}} \frac{e^{-S_{saddle}}\times (\text{one-loop det.})\times f(\Psi)\vert_{saddle}}{e^{-S_{saddle}}\times (\text{one-loop det.})} = f(\Psi)\vert_{saddle}.
\end{split}
\ee 
We will show in section \ref{sec:example} through an example that this is indeed the case. 

Secondly, the way to generalize to sequential measurements is easy, once the record is created, we can measure field values at different points along its worldline. For example, measuring $f(\Psi)$ after time $T_1$ and $g(\Psi)$ after $T_2$ ($T_2>T_1$) of projecting on the dilaton value can be evaluated via the GPI, the schematic contour and insertions of the numerator and denominator look like the left and right hand side of
\be \label{contour_seq}
\vcenter{\hbox{\includegraphics[scale=0.3]{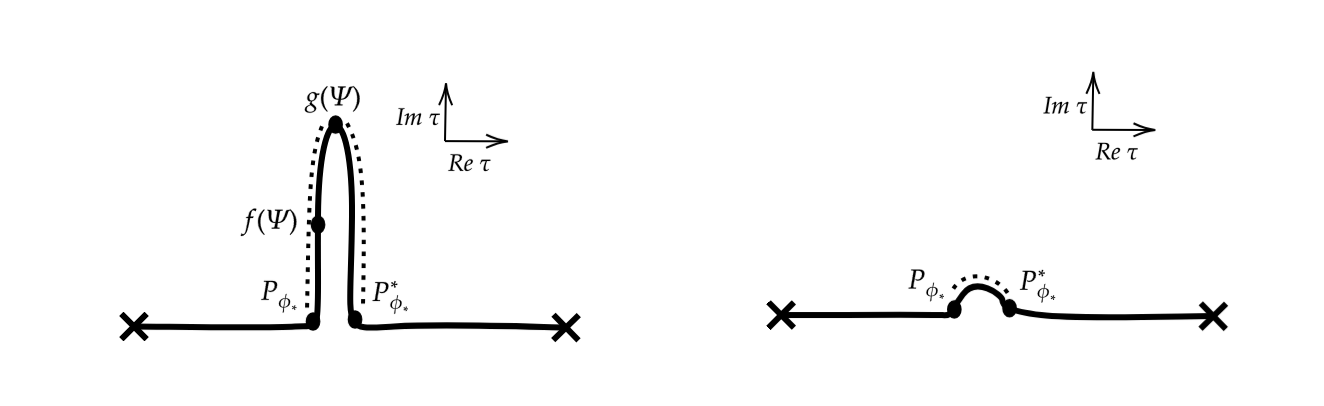}}}
\ee 
Clearly this object depends on the relative time ordering of the two measurements, so we don't end up with a trivial algebra of observables. 

Conditioning with more observations is also easy to implement. Once the record is created from the first conditioning, we can apply additional projectors on field values along its worldline, that will be implemented in the path integral by inserting more operators along the record worldline in the Lorentzian section, in which case the schematic looks like 
\be \label{contour_mult_cond}
\vcenter{\hbox{\includegraphics[scale=0.3]{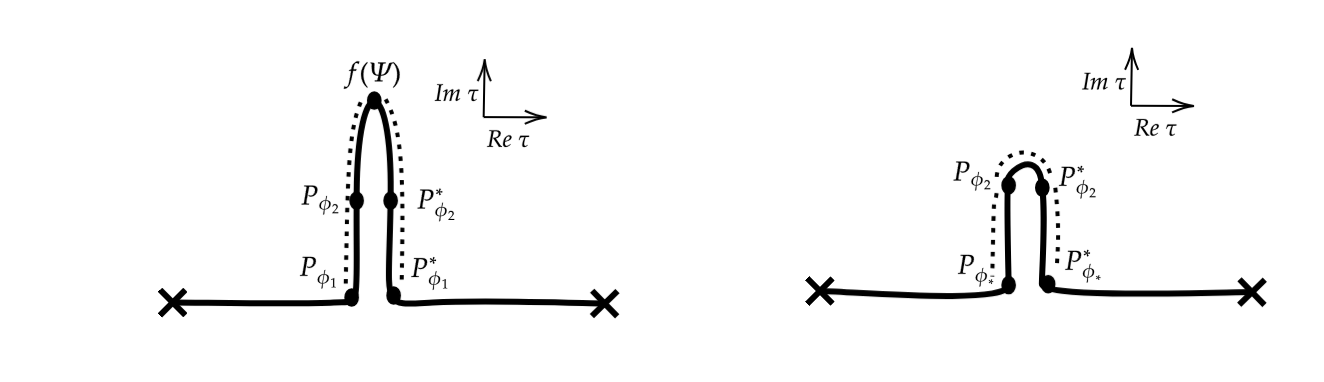}}}
\ee

Lastly, we have seen that in presence of a record line, local functions of the dilaton don't create large backreaction, or to be precise the backreaction effect is the same in the numerator and the denominator, so the operator insertion in the numerator corresponding to the measurement is not expected to change the saddle abruptly, unlike in section \ref{issueswithdelta}. Indeed, this is guaranteed by the local stress energy of the recors being conserved by the dilaton measurement, avoiding an anomalous backreaction. This is an idealized model of physical measurement, and we hope to explore more complicated setups in future work.

\subsection{Matrix model description} \label{matrix_description} Although we explained what the computation will look like at the level of a semiclassical saddle and a gravitational path integral, the individual steps are more transparent if we describe it in the matrix model formulation of the path integral. We take this approach here. We will use these tools to interpret the matrix model expression as operators and projectors acting on an extended Hilbert space, which we discuss later in section \ref{hilbert_space_picture}.

Let us highlight here that in the parts of the paper that follow, we will be using the JT + matter matrix model objects which were derived for geometries with asymptotic boundaries \cite{Saad:2019lba, Jafferis:2022wez}. However, our geometries are all compact, so one of the checks of this work is verifying that the prescriptions  work for compact spaces too. An initial hint of this being correct is the locality of the amplitudes under cutting and gluing. They are assembled from pieces glued along geodesics, so one might expect that the rules fixed on surfaces with asymptotic boundaries determine the closed-surface answers.
Indeed, this reflects the fact that JT gravity can be formulated as a BF theory based on $\mathrm{SL}^+(2,\mathbb{R})$ \cite{Blommaert:2018oro,Blommaert:2018iqz,Iliesiu:2019xuh,Iliesiu:2019lfc,Fan:2021bwt}. In this sense JT gravity resembles a topological quantum field theory, although it is not one in the strict sense.

The first ingredient is the projector operator on the dilaton value. Let's work with the delta function projector here, and keep in mind that we can use other distributions of the dilaton as well. We need to find the translation of the following operator into the matrix model language: 
\be \label{eq:dilaton_proj}
P_{\phi_*} = \int d^2\s \de^{\eps}(\phi(\s) - \phi_*)
\ee 
(where $\eps$ denotes some regularisation whose details won't be important). The answer to this can be easily obtained from \cite{Witten_2020} if we relax some of their conditions. We discuss its derivation in some detail in Appendix \ref{appA}. We find that \eqref{eq:dilaton_proj} can be replaced by a single trace operator 
\be \label{eq:dilaton_proj_MM_1}
P_{\phi_*} \equiv \int d^2\s \sqrt{-g} \, \de^{\eps}(\phi - \phi_*) \Longleftrightarrow \Tr \, F_{\phi_*}(H).
\ee 
But this is not the full expression. As we discussed above, to be interpreted as a projector or as preconditioning, this insertion has to give rise to a record, which we model as a scalar particle minimally coupled to gravity for simplicity. Following the idea of \cite{Jafferis:2022wez}, the whole thing is then represented as 
\be \label{eq:dilaton_proj_MM_2}
P_{\phi_*}\vert_{record} \Longleftrightarrow \Tr \,\mathbf{P}_{\phi_*, 1}(H, M^\Omega) = \sum_i \mathbf{P}^{\Omega}_{\phi_*}(E_i)M^{\Omega}_{ii}, 
\ee 
where $M^\Omega$ is the matrix corresponding to the record $\Omega$. Note that the function $\mathbf{P}_{\phi_*,1}$ in \eqref{eq:dilaton_proj_MM_2} is not the same as the function in \eqref{eq:dilaton_proj_MM_1}. The details of the derivation are given in Appendix \ref{appB}, but we summarise it here. We insert the object in the black hole (i.e. the Euclidean disk) geometry, and compare the matrix model and the semiclassical answer. The disk should have another record insertion in the boundary. On the matrix model side, the answer can be obtained easily, it is simply a disk one point function. 
The semiclassical calculation is more involved and can be done as follows. First we can expand the delta function as an integral of imaginary exponentials. The exponentials can be thought of as (complex) conical defects in the bulk, with a matter line (i.e. the record) coming out that follows a geodesic and joins the boundary matter insertion. We can compute the on-shell action of this solution and match it with the leading order matrix model result, and obtain $f_{\phi_*}(E)$. We reproduce the result here (see \eqref{appB_pphi*} for more details)
\be \label{eq:dilaton_proj_MM_3}
\begin{split}
    \mathbf{P}^{\Omega}_{\phi_*}(E) = \inv{g_{\De_\Omega}(E,E)} \int d\a e^{i\a \phi_*} \int d\ell e^{-\De_\Omega \ell} \hat{g}(E, \a, \ell, \ell),
\end{split}
\ee 
where $g_{\De_\Omega}(E_i, E_j)$ is the matter propagator in JT gravity \eqref{eq:matter_prop} \cite{Mertens:2017mtv, Jafferis:2022wez} and $\hat{g}$ is the on-shell action (related to the hyperbolic area) of a quadrilateral \cite{Jafferis:2022wez}
\begin{align}
     \hat{g}(E,b,\ell_1, \ell_2) = \exp{\left( - (e^{-\ell_1}+e^{-\ell_2}) \coth \frac{b}{2} \right)} \, 2  K_{2i \sqrt{E}} \left(2 \frac{e^{-\frac{\ell_1+\ell_2}{2}}}{\sinh \frac{b}{2}} \right). 
\end{align}
Note that we have analytically continued $b \to i(2\pi-\a)$ which is a standard relation between geodesic boundaries and conical defects in JT gravity \cite{Maxfield:2020ale,tan2004gen,do2006weil,Mertens:2019tcm}, and furthermore changed $\a\to i\a$ since we have an imaginary conical angle (see Appendix \ref{appB} for more discussion on this).  

The next ingredient is the time evolution of the record, which just contributes 
\be \label{eq:record_evolution}
\exp(-i\De_\Omega T)
\ee 
in the matrix integral\footnote{To be precise, each record line will also include its propagator $g_{\De_\Omega}(E_i, E_j)$, it will become clear when we combine the ingredients together.}.

The last ingredient is the observable $f(\Psi(\s)) = \Psi(\s)^n$. So the appropriate insertion is 
\be \label{eq:obs_1}
\int d^2\s \sqrt{-g} \Psi(\s)^n\vert_{record}.
\ee 
The notation $\vert_{record}$ in the expression is meant to represent that the record is present -- the physical picture that we expect from the semiclassical analysis is that the record $\Omega$ interacts with the matter field $\Psi$ locally at this point, and continues out again. Following the pattern in \cite{Jafferis:2022wez} we expect this to be a single trace insertion, with $n$ $M_\Psi$ matrices, and one $M_\Omega$, $M_{\Omega'}$ matrix each. Since the record can have a different mass after the interaction (since it's acting like a clock), we denote the outgoing record line as $M_{\Omega'}$. In summary 
\be \label{eq:obs_2}
\begin{split}
\int d^2\s \sqrt{-g} \Psi(\s)^n\vert_{record} &\Longleftrightarrow \Tr \, \mathbf{F}^{\Omega, \Omega'}_{n}(H, M_\Psi, M^\Omega, M^{\Omega'}) \\
        &\equiv \sum_{i=1}^{n+2} \mathbf{f}_n^{(i)}(E_1, \dots , E_{n+2})M^\Omega_{12}M^\Psi_{23}\dots M^{\Omega'}_{i \, i+1} \dots M^\Psi_{n+2\, 1}\\
        &=  M^{\Omega}_{ij} M^{\Omega'}_{kl}\, \tilde{\mathbf{F}}^{\Omega, \Omega'}_{n}(H, M_\Psi)_{ji, lk}.
\end{split}
\ee 
The function $\mathbf{f}_n^{(i)}$ of $(n+2)$ energies can be computed following  similar logic as above, by inserting it in the disk geometry and comparing with semiclassical answers. The exact expressions get very complicated even for small $n$, we have included the derivation and the final integral expression in Appendix \ref{appB}. We can represent the insertion pictorially as 
\be \label{eq:MpsiMomega}
M^{\Omega}_{ij} M^{\Omega'}_{kl}\, \tilde{\mathbf{F}}^{\Omega, \Omega'}_{n}(H, M_\Psi)_{ji, lk} \sim \vcenter{\hbox{\includegraphics[scale=0.3]{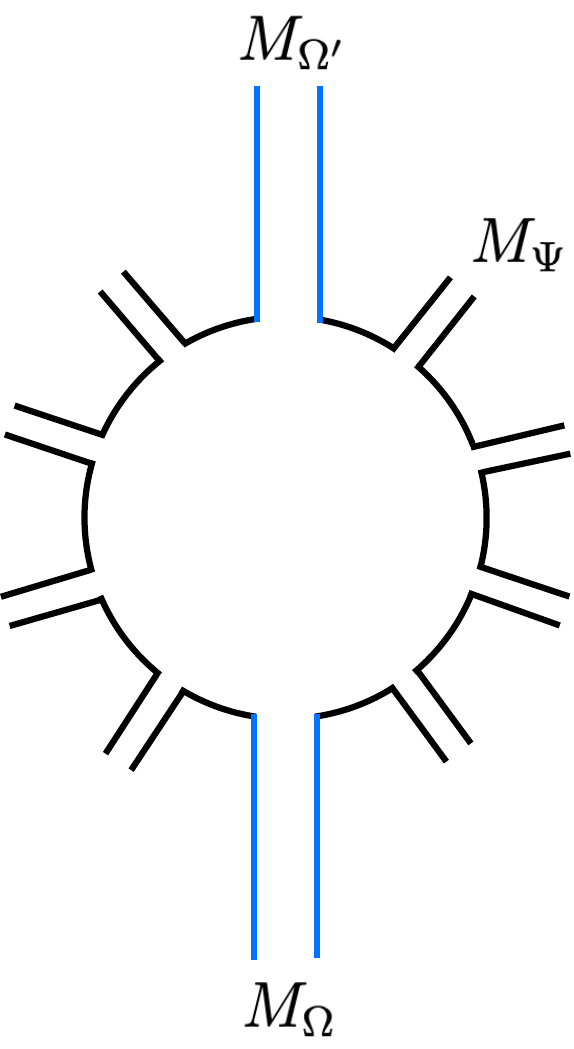}}} \, + \vcenter{\hbox{\includegraphics[scale=0.3]{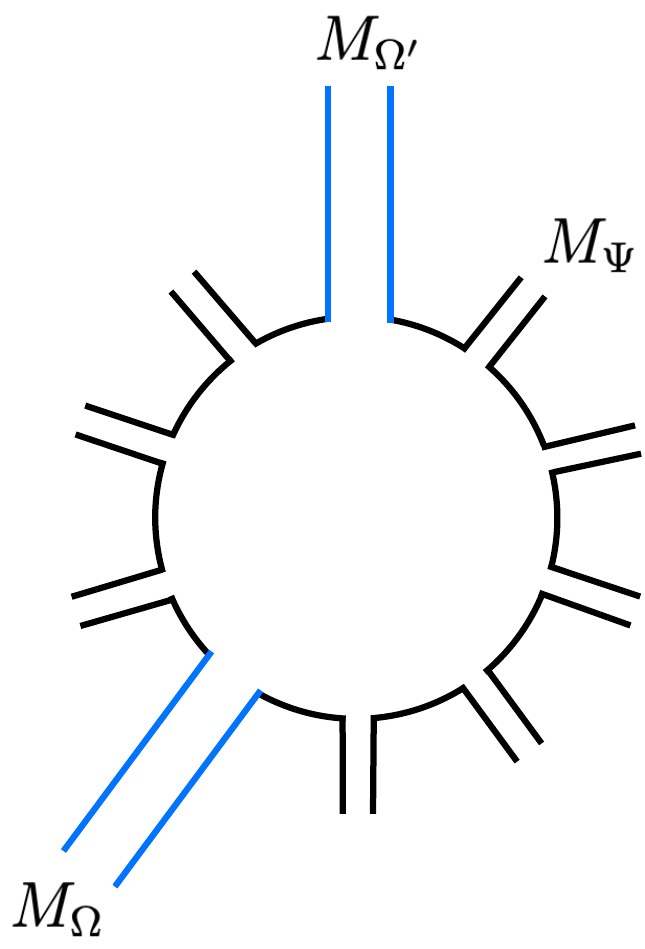}}} \, + \, \cdots
\ee

\subsubsection*{Putting it all together}
Combining all the components, the localized observable corresponds to the following factors, concatenated from right to left in the analytic expression: 
\begin{enumerate}
    \item Dilaton projection corresponds to the insertion of \eqref{eq:dilaton_proj_MM_2}, 
    \item Time evolution of the record corresponds to inserting \eqref{eq:record_evolution},
    \item If we want to do additional conditioning on the dilaton along the record worldline, we can insert a similar object $P^{\Omega_1\Omega_2}_{\phi_2}$ like \eqref{eq:obs_2}, which is explained in \eqref{appB_pphi2},
    \item Measurement of $\Psi^n$ corresponds to inserting the single trace \eqref{eq:obs_2}, 
    \item The evolution of the record down the Lorentzian contour will give a factor of $\exp(+i\De_{\Omega'}T)$,
    \item The Schwinger Keldysh procedure instructs that at the end of the record worldline, there should be the complex conjugated dilaton projection \eqref{eq:dilaton_proj_MM_2}, with record of new mass, i.e. the matrix $M^{\Omega'}$. 
\end{enumerate}
We list the various ingredients and their roles for clarity in table \ref{tab:record_ingredients}. 
\begin{table}[htbp]
    \centering
    \renewcommand{\arraystretch}{1.3}
    \begin{tabular}{@{}p{0.40\linewidth} p{0.15\linewidth}
    p{0.25\linewidth}@{}}
        \hline
        \textbf{Operation} & \textbf{Record legs} & \textbf{MM insertion}  \\
        \hline
        Initial dilaton conditioning        & One & $\mathbf{P}^\Omega_{\phi_*}$, \eqref{eq:dilaton_proj_MM_3}  \\ 
        Subsequent conditioning     & Two & $\mathbf{P}^{\Omega_1\Omega_2}_{\phi_*}$, \eqref{appB_pphi2}  \\
        Final observable insertion  & Two & $\mathbf{F}^{\Omega_1\Omega_2}_{n}$, \eqref{eq:obs_2}  \\
        Record propagation                 & Connects vertices & $g_{\De_\Omega}\times e^{-i\De_\Omega T}$, \eqref{eq:record_evolution} \\
        \hline
    \end{tabular}
    \caption{Ingredients of the record prescription.}
    \label{tab:record_ingredients}
\end{table}

In addition to this, we need to connect the respective record worldlines, which means Wick contracting the record matrices $M^{\Omega}, M^{\Omega'}$. Note that as previously mentioned, there is a model-dependent choice of how the record interacts with gravity, the dilaton and the matter field $\Psi$. The answer to this would depend on the physical system, but for simplicity of the construction, here we choose a very simple model for the record, which is a minimally coupled matter field (with variable mass, based on earlier discussion) that doesn't interact with the dilaton (except at the endpoints of its worldline). Moreover, in the matrix model we don't allow the $M^\Psi$ and $M^\Omega$ lines to interact \footnote{According to \cite{Jafferis:2022wez}, having two matter species that don't interact with each other, their chords can freely pass through each other in the chord diagram language, and that implies existence of higher order vertex between the two matrices. So our choice of not allowing higher vertices between $M^\Psi$ and $M^\Omega$ is the opposite of that. This is a physically reasonable measurement if we think of the record as an apparatus.}. Moreover, we will not encounter a scenario in this construction where the record line intersects itself, so we don't need to consider the higher order vertices of $M^\Omega$ itself. 
Finally, the single trace object corresponding to the measurement looks like 
\begin{align}\label{eq:3traces}
    \scalebox{0.85}{$\displaystyle
    \wick{\left( \mathbf{P}^*_{\phi_1}(H) \right)_{ij}  \c1 M^{\Omega'}_{ji} \times e^{i\De_{\Omega'}T} \times \Big( \c1 M^{\Omega'}_{kl} \c2 M^{\Omega}_{mn}\tilde{\mathbf{F}}^{\Omega, \Omega'}_{n}(H, M_\Psi)_{lk,nm}\Big) \times e^{-i\De_\Omega T}\times \c2 M^{\Omega}_{pq} \left(\mathbf{P}_{\phi_1}(H)\right)_{qp} } $}
\end{align}
Since we assumed the record matrix model to be Gaussian, i.e. 
\begin{align}
    \wick{\c1 M^{\Omega}_{ab}\c1M^{\Omega'}_{cd}}  &= \de^{\Omega \Omega'}g_{\De_{\Omega}}(E_a, E_b) \de_{ad}\de_{bc}  \, ,
\end{align}
we see that the product of three traces in \eqref{eq:3traces} collapses into one:
\begin{align} \label{eq:coord_trace_precur}
    \scalebox{0.85}{$\displaystyle
    \sum_I g_{\De_{\Omega'}}(E_i,E_j)e^{-i\De_\Omega T} g_{\De_{\Omega}}(E_k,E_l)e^{+i\De_{\Omega'}T} \, \left( \mathbf{P}^*_{\phi_1}(H) \right)_{ij} \times \left(\tilde{\mathbf{F}}^{\Omega, \Omega'}_{n}(H, M_\Psi)\right)_{ji,lk}   \left(\mathbf{P}_{\phi_1}(H)\right)_{kl} $}
\end{align}
which can be written in a simpler form 
\be \label{eq:coord_trace}
\tilde{\Tr}\Big(\tilde{\mathbf{P}}^*_{\phi_1, \Omega', T}(H) \tilde{\mathbf{F}}^{\Omega,\Omega'}_{n}(H,M_\Psi)\tilde{\mathbf{P}}_{\phi_1, \Omega, T}(H)  \Big)
\ee 
where $\tilde{\mathbf{P}}_{\phi_1, \Omega_1, T}(H)_{ij} = \mathbf{P}_{\phi_1}(H)_{ij}e^{-i\De_\Omega T}g_{\De_\Omega}(E_i, E_j)$. Note that due to the index structure of $\tilde{\mathbf{F}}^{\Omega, \Omega'}_{n}(H,M_\Psi)$, \eqref{eq:coord_trace} is not the usual trace, rather it's a shorthand for the expression in \eqref{eq:coord_trace_precur}. We will call this $\tilde{\Tr}$ a `coordinated trace'. We will discuss a Hilbert space interpretation of this quantity in the next section. Schematically the whole object can be denoted by the following figure:
\begin{align} \label{eqfig:POP_1}
    \vcenter{\hbox{\includegraphics[scale=0.3]{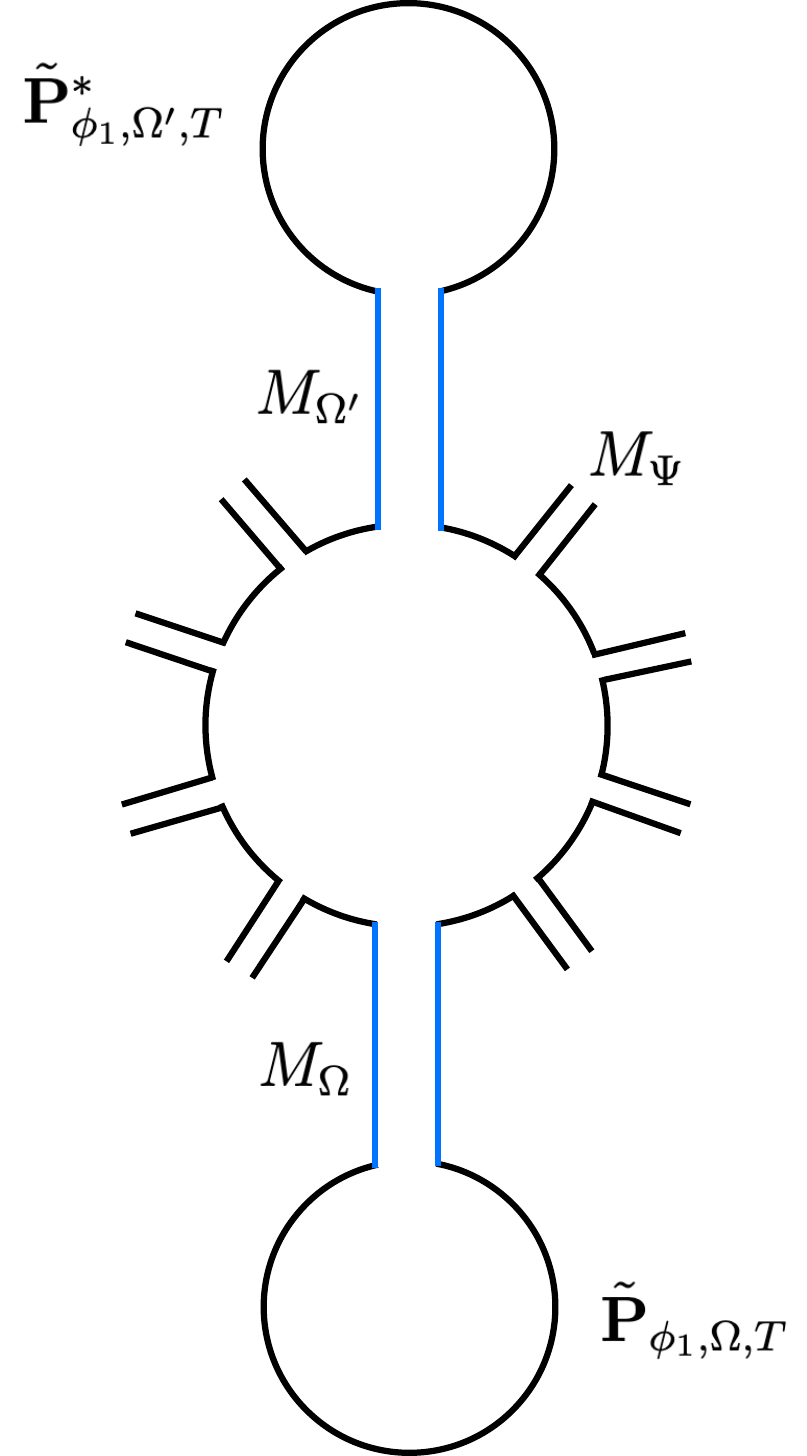}}}.
\end{align}
The figure \eqref{eqfig:POP_1} is schematic, to be precise the coordinated trace is a sum of pictures like this, see fig. \eqref{eq:MpsiMomega}.

The single coordinated trace in \eqref{eq:coord_trace} is just the integrand of the matrix integral. In a ensemble-averaged theory, we would like to take \eqref{eq:coord_trace} and integrate over the matrices $H$ and $M_\Psi$ with the appropriate matrix model potential. Additionally, we should integrate over the masses $\De_\Omega$ and $\De_{\Omega'}$ as well. We can in principle do an integral transform and fix the record mass, and let the proper time $T$ be variable, that would just be a different kind of conditioned expectation value which is related to the other one via Laplace transform. By writing the Wick contraction in \eqref{eq:3traces}, we have also implicitly integrated over the record matrix -- we will discuss this more in the next section. 

\paragraph{Normalization:} As discussed in the previous section, an important distinction that makes the conditioned expectation values well defined, is the normalization. Since we are combining the measurement of $\Psi^n$ with the dilaton projection, we should normalize it by the same path integral, but instead of the localized observable \eqref{eq:obs_1}, we should insert identity at the top of the Lorentzian contour. This should be the identity both in the `JT plus matter' space, as well as the vector space of the record mass. So we should insert, schematically 
\be \label{eq:identity}
\mathbbm{1} = \int d\De_\Omega d\De_{\Omega'} \frac{\de(\De_{\Omega}- \De_{\Omega'})}{g_{\De_\Omega}(E_i, E_j)}\Big(\mathbbm{1}_{\text{JT+matter}}\otimes\ket{\De_{\Omega'}}\bra{\De_{\Omega}}\Big) .
\ee 
We postpone the proper treatment of the path integral insertions as operators on some effective Hilbert space to a later section. Note that this object, inserted in the coordinated single trace \eqref{eq:coord_trace_precur} instead of $\tilde{\mathbf{F}}^{\Omega, \Omega'}_n$, cancels one of the record propagators as well as setting the mass of the record on the upward and downward Lorentzian contour to be the same. As a result, the time evolution factors $\exp[\pm i\De_\Omega T]$ exactly cancel. So the normalization is not dependent on $T$ at all. This makes perfect sense from a Schwinger-Keldysh path integral point of view. Indeed, in a path integral, going up in the Lorentzian direction, and coming down without doing anything should not change the path integral answer. 
Taking this into account, the normalized conditioned expectation value is given by 
\begin{align}\label{eq:precon_obs_local}
     \langle \Psi^n \rangle_{{\phi_*}, T}   &= 
     \scalebox{0.85}{ $\displaystyle
     \frac{\int{d\De_\Omega} d\De_{\Omega'}\int dH dM^\Psi e^{- S[H, M^\Psi]} \tilde{\Tr} \left( \tilde{\mathbf{P}}^*_{\phi_*,\Omega', T}(H)  \, \tilde{\mathbf{F}}^{\Omega'\Omega}_{ n}(H,M_\Psi)  \, \tilde{\mathbf{P}}_{\phi_*,\Omega, T}(H) \right)}{\int{d\De_\Omega} d\De_{\Omega'}\int dH dM^\Psi e^{- S[H, M^\Psi]}\tilde{\Tr} \left( \tilde{\mathbf{P}}^*_{\phi_*,\Omega', T}(H) \mathbbm{1}^{\Omega'\Omega}(H, M_\Psi)\tilde{\mathbf{P}}_{\phi_*,\Omega, T}(H) \right)} $}\\
     &= \scalebox{0.85}{$\displaystyle
     \frac{\int{d\De_\Omega} d\De_{\Omega'}\int dH dM^\Psi e^{- S[H, M^\Psi]} \tilde{\Tr} \left( \tilde{\mathbf{P}}^*_{\phi_*,\Omega', T}(H)  \, \tilde{\mathbf{F}}^{\Omega'\Omega}_{ n}(H,M_\Psi)  \, \tilde{\mathbf{P}}_{\phi_1,\Omega, T}(H) \right)}{\int{d\De_\Omega} \int dH dM^\Psi e^{- S[H, M^\Psi]}\sum_{i,j} \left( \mathbf{P}^*_{\phi_*}(H)_{ij}g_{\De_\Omega}(E_i, E_j) {\mathbf{P}}_{\phi_1}(H)_{ji} \right)} $},
\end{align}
where $S[H, M^\Psi]$ is the matrix model action for JT gravity with matter \cite{Jafferis:2022wez}, and in the second line we have simplified the identity insertion, as we discussed above. We are using the notation that quantities marked by $\tilde{\quad}$ differ from those without it by a factor of $g_{\Delta}$.

\paragraph{Sequential measurements:} With the construction above, generalising to more complicated observables is straightforward. 

One way to generalize is to measure multiple things along the record's (Lorentzian) worldline: let's say we measure $\Psi^{n_1}$ after proper time $T_1$ and $\Psi^{n_2}$ subsequently after proper time $T_2$. In the notation of \eqref{eq:precon_obs_local} the computation will look like  
\begin{align}\label{eq:seq_obs_1}
    \scalebox{0.85}{$\displaystyle
    \langle (\Psi^{n_2})_{T_2} (\Psi^{n_1})_{T_1}\rangle_{{\phi_*}} = \frac{\int \prod_i d\De_{\Omega_i}\Big\langle \tilde{\Tr} \left( \tilde{\mathbf{P}}^*_{\phi_*,\Omega_3, T_1 + T_2} \, \tilde{\mathbf{F}}^{\Omega_3\Omega_2}_{ n_2}  \, e^{-i\De_{\Omega_2}T_2} \,\tilde{\mathbf{F}}^{\Omega_2\Omega_1}_{n_1}\tilde{\mathbf{P}}_{\phi_*,\Omega_1, T_1} \right)\Big\rangle_{MM}}{\int \prod_i d\De_{\Omega_i}\Big\langle\tilde{\Tr} \left( \tilde{\mathbf{P}}^*_{\phi_*,\Omega_3, T_1 + T_2}  \, \mathbbm{1}^{\Omega_3\Omega_2}  \, e^{-i\De_{\Omega_2}T_2} \mathbbm{1}^{\Omega_2\Omega_1}\tilde{\mathbf{P}}_{\phi_*,\Omega_1, T_1} \right)\Big\rangle_{MM}} $},
\end{align}
where we have denoted the matrix model expectation value with $\Big\langle \Big\rangle_{MM}$. The reader should compare this expression with the schematic in \eqref{contour_seq}. Note that \eqref{eq:seq_obs_1} depends on the order of the measurements. Since we can define an ordering in the record's reference frame, that makes the algebra of observables nontrivial. At the level of the matrix integral, the $M^\Omega$ propagators impose the specific ordering of the operators. So we have solved the abelian observable algebra issue mentioned earlier. Note that in principle, one can go forward and backward in Lorentzian time, so the operator order is not tied to the time order. Rather, it is specified by the question. 

We can also do multiple conditionings for the same observable. For example, we can condition on the dilaton value, and then after proper time $T_1$ we condition on the dilaton value again (or something else, like the matter field $\Psi$ itself), and then measure $\Psi^n$ after proper time $T_2$. Note the subsequent projectors will have two record lines connected to them, so they are on similar footing as localized observables, similar to \eqref{eq:obs_2}, let's denote its matrix model translation as ${\mathbf{P}}^{\Omega_1, \Omega_2}_{\phi_*}(H)_{ji,lk}M^{\Omega_1}_{ij}M^{\Omega_2}_{kl}$. Its expression can be obtained explicitly as well, following the procedure of Appendix \ref{appB}, in particular \eqref{appB_pphi2}. This modification is also easy to write down in the matrix model language:

\begin{align}\label{eq:seq_obs_2}
 \scalebox{0.75}{$\displaystyle
 \langle \Psi^n \rangle_{T_2, \phi_2, T_1, \phi_1} = 
 \frac{\int{\prod_i d\De_{\Omega_i}}  \Big\langle\tilde{\Tr} \left( \tilde{\mathbf{P}}^*_{\phi_1,\Omega_4, T_1} \, (\tilde{\mathbf{P}}^{\Omega_4\Omega_3}_{\phi_2})^*e^{+i\De_{\Omega_3}T_2} g_{\De_3}\,\tilde{\mathbf{F}}^{\Omega_3\Omega_2}_{ n}  \, e^{-i\De_{\Omega_2}T_2} g_{\De_2}\,\tilde{\mathbf{P}}^{\Omega_2\Omega_1}_{\phi_2}\tilde{\mathbf{P}}_{\phi_1,\Omega_1, T_1} \right)\Big\rangle_{MM}}{\int{\prod_i d\De_{\Omega_i}\Big\langle\tilde{\Tr} \left( \tilde{\mathbf{P}}^*_{\phi_1,\Omega_4, T_1} \, (\tilde{\mathbf{P}}^{\Omega_4\Omega_3}_{\phi_2})^*e^{+i\De_{\Omega_3}T_2}g_{\De_3}\,\mathbbm{1}^{\Omega_3\Omega_2} g_{\De_2} \, e^{-i\De_{\Omega_2}T_2} \,\tilde{\mathbf{P}}^{\Omega_2\Omega_1}_{\phi_2}\tilde{\mathbf{P}}_{\phi_1,\Omega_1, T_1} \right)}\Big\rangle_{MM}} $}. 
\end{align}
Again the reader should compare this with the GPI schematic in \eqref{contour_mult_cond}. 
In both \eqref{eq:seq_obs_1} and \eqref{eq:seq_obs_2}, we can simplify the identity operator in the denominator as we did in \eqref{eq:precon_obs_local}, and that will clarify how the record worldline is connected in a consistent way. For example one can verify that the denominator of \eqref{eq:seq_obs_2} is independent of $T_2$ but depends on $T_1$. 

Although the intermediate projectors are seemingly on similar footing as observables, it's easy to see the difference by looking at \eqref{eq:seq_obs_1} and \eqref{eq:seq_obs_2}. A localized observable is inserted once in the single trace, while in the case of the projector, both it and its complex conjugate are inserted in the single trace. Furthermore, a projector is also inserted in the denominator, which is expected as we are conditioning on the projector, while the observable is absent in the denominator. 

For practical calculations, as explained in section \ref{sec:example}, it will be convenient to include a Gaussian envelope in the $\De_i$ integrals in e.g. \eqref{eq:seq_obs_2}, 
\be \label{envelope}
d\De_\Omega \longrightarrow d\De_\Omega \exp[-\frac{(\De-\De_*)^2}{2\s^2}]
\ee 
which will make some integrals easier to deal with. This is similar to the discussion in \cite{Chen:2026boh}(see their eq. 3.1) in the context of static patch holography, where a similar Gaussian envelope was included for the observer mass to make quantities well defined. The mean $\De_*$ should be chosen appropriately for each problem, for example by analysing the relevant classical saddle.

\subsection*{Another note on dS}
Now that we have all the elements for the translation between MM and JT, we want to make a remark about how this applies to the de Sitter closed universe and how much needs to be modified. Indeed, as we saw in the first note on dS in Section \ref{JT_matter_CQ}, above a certain threshold of the matter field mass, the weight $\Delta$ becomes complex. Hence, to use the chord rules for JT with matter, we need to know the values of $\langle OO\rangle $ and $\langle OO^*\rangle $, (where $O$ is the matrix corresponding to the heavy matter in the dS JT matrix integral). In the sections that follow, we will be assuming that the closed universe with matter has AdS metric, which can be immediately extended to the dS case with low enough mass. But eventually we will need to introduce a matter species that acts as an observer or a record, and that matter field should be heavy, especially if we want to interpret it as a clock that can measure realistic time-scales \cite{Chen:2024rpx,Kudler-Flam:2024psh,Kaplan:2024xyk,Speranza:2025joj}, similar to the discussions in \cite{Chandrasekaran:2022cip, Witten:2023qsv}, see also \cite{Maldacena:2024spf}. So the observer part of the discussion will be modified if we want to discuss de Sitter space. For that case, one would need more ingredients (such as chord rules for $\langle OO^*\rangle $) which we leave to future work. With those additional chord rules at hand, the procedure for translating to matrix model description should be analogous, just with different propagator and vertex functions.

Although a light (de Sitter scale mass) record cannot be approximated by a classical particle, and, when functioning as a clock, can't resolve times less than the de Sitter scale, the resulting conditioned observable is still well-defined. For such questions, the formalism we have described already gives the result without additional ingredients. 

\subsection{Ensemble average vs Single instantiation }
For the ensemble averaged theory, \eqref{eq:precon_obs_local} represents the full answer. Pictorially, the numerator looks like inserting \eqref{eqfig:POP_1} in a compact topology, so the leading (in $e^{S_0}$) contribution comes from evaluating the coordinated trace in the sphere topology, and subleading contribution from sphere with handles and so on. Similarly, the denominator is like the insertion \eqref{eqfig:POP_1}, but without the middle blob, and with the record lines joined:
\begin{align}
    \vcenter{\hbox{\includegraphics[scale=0.3]{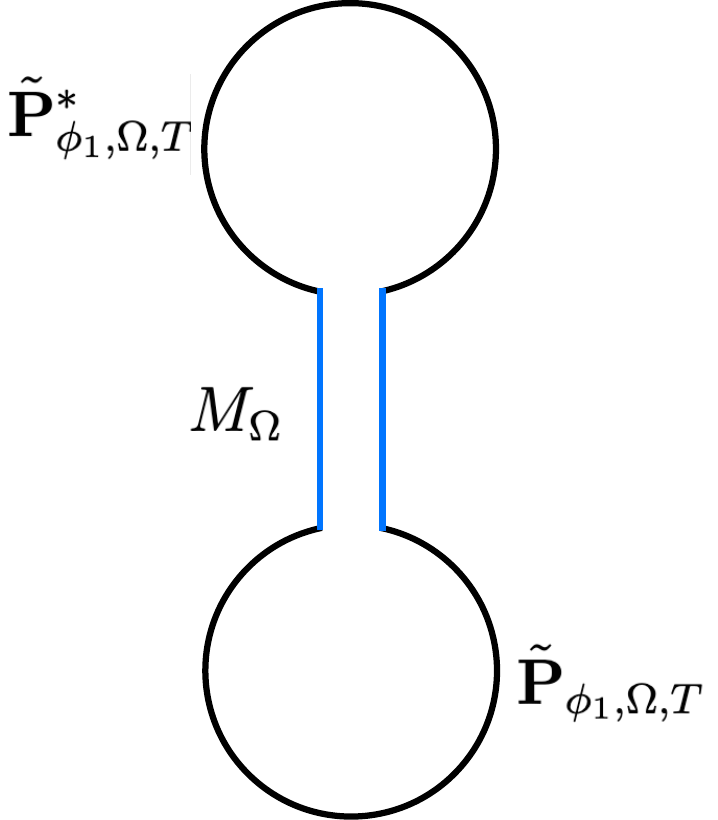}}}.
\end{align}
It will also have a genus expansion like the numerator. Also note that, since it boils down to the computation of a single trace operator, we can also interpret the leading contribution as a disk computation, and the subleading as disk with handles and so on. The Wick contraction of the record matrix as well as the explicit $\De_\Omega$ integrals also imply that we have integrated over the record matrix $M^\Omega$ (and its mass) as well. 

If we are instead in a fixed ensemble theory, then the spectrum $\{E_i\}$ and the matrix elements $M^\Psi_{ij}$ are fixed numbers, not random variables. Hence there is no matrix integral in \eqref{eq:precon_obs_local}, which is as expected from the discussion about single instantiation theories earlier in the paper. But note that even in this setting, we are still supposed to integrate over the record matrix $M^\Omega$. That is, the Wick contraction and the explicit $\De_\Omega$ integrals are still part of the computation. So \textbf{even in a single instantiation theory, we need to integrate over the record degrees of freedom}. This is a consequence of using idealized abstract conditioned observables. If we wanted to consider conditioning only on the present existence of a record which indicated (imperfectly) that there had been a prior measurement some given proper time ago, we also know how to do that in our formalism, as discussed further toward the end of the paper. The reader can convince themselves that this feature is effectively responsible for being able to define sequential measurements that don't give an abelian algebra, as in \eqref{eq:seq_obs_1}. Also, we will show in section \ref{prior_work} that incorporating this effect reproduces the size of the effective Hilbert space obtained by the authors of \cite{Abdalla:2025gzn}.  

We treat the record in this way when we take it to be an abstract perfect record. The idea is that usually in a physical theory, we discuss observables that are not terms in the Hamiltonian, and we in principle allow any observable. If we think about the physical evolution, this is obviously an approximation - this is the topic of quantum measurement theory. However, we might say that the interpretation of QM is that the expectation value of any observable is given by the usual formula, without this implying anything about a physical observation (and obviously no projection of the state). In that sense, we can discuss similar abstract observables in quantum gravity, with the distinction that they are conditioned. This is what we are really doing in most of the paper. If we want to talk about a physical measurement, then the record should be an object of the theory, with a coupling in the Lagrangian, etc. Then the conditioned measurement is only at the end, where it is a measurement of something conditioned on the existence there of the physical (imperfect) record. We talk about this in the discussion section.

We also note that more generally, the conditioned observables of interest don't depend on the details of the on-shell action, since that cancels out between the numerator and the denominator as they are dominated by the same saddle (this is true only when the leading saddle is isolated). For example, the conditioned expectation values would not be sensitive (to leading order) to the sign of the path integral as discussed by \cite{Maldacena:2024spf, Ivo:2025yek, Chen:2025jqm,Polchinski:1988ua,Gibbons:1978ac,Anninos:2020hfj}, although it can in principle depend on factors of $i$ in the subleading contributions, as that can ruin the reality properties of the answer. 
In unitary theories, this problem will not arise, essentially by definition. To put it another way, if there is a relative $i$ between different saddles, it means that one of them has extra negative mode directions (unless it is a complex saddle, but then it would appear in conjugate pairs), and the integration contour shouldn't pick it up. So if this issue appears, it's a genuine pathology, and the theory is non-unitary and can't be given a physical interpretation.

\subsection{Check of the methodology}\label{sec:example}

To illustrate how our procedure for conditioned measurements works, and establish its match with the semi-classical computations of the same quantities, let us consider the following simple setup. Working in AdS JT, do the following sequence of operations on the sphere: at time $t_0$ measure the dilaton to be $\phi=\phi_1$ , which creates a record; wait for a proper time $T_1$ along the record's worldline, then once more measure the dilaton value and find $\phi=\phi_2$; then wait for a time $T_2$ and measure the observable $e^{-\alpha \phi}$ where $\alpha \in [ 0, 2\pi ]$, conditioning on the two earlier dilaton measurement.  We emphasize that the time $t_0$ is arbitrary and not part of the conditioning, the parameters $\phi_1, T_1, \phi_2$ define the conditioning, and based on that we measure  $e^{-\a\phi}$ after a proper time $T_2$.
\begin{align}
    \vcenter{\hbox{\includegraphics[scale=0.5]{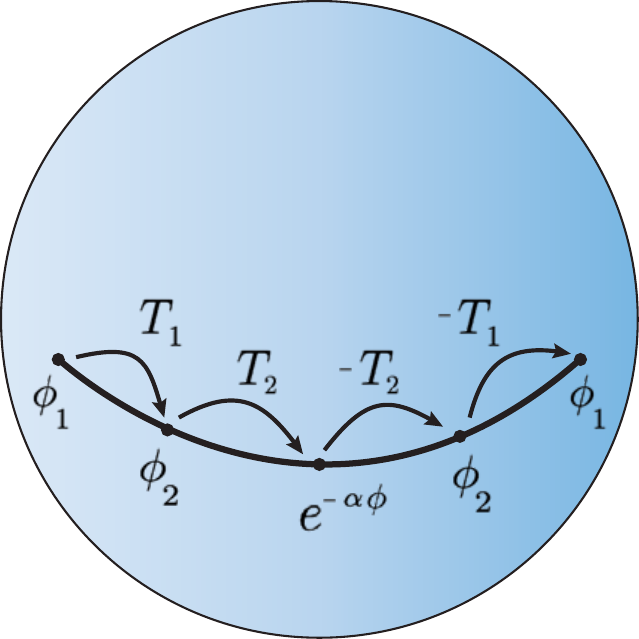}}}
\end{align}
We would like to check that the answer obtained by treating this as a classical measurement with no backreaction matches the saddle point evaluation of the matrix model integrals. This can be thought of as a test that the chord rules for the worldline indeed give the JT gravity answer on compact topologies.

\paragraph{Classical geometry:} The Lorentzian solution relevant to this problem is the big-bang big-crunch solution discussed in section \ref{closedRecap}, given by 
\be \label{eq:bb_bc_again}
ds^2 = -dt^2 + b^2 \cos^2(t)d\theta^2, \quad \phi(t) = \phi_* \sin(t)
\ee 
where $t\in(-\pi/2, \pi/2)$, and $\theta$ is the isometric direction. The periodicity of the $\theta$ coordinate is not probed by the conditioned observable in question, and behaves non-classically in this example - the saddle point value is imaginary. On this solution, we can easily obtain the answer to the question. 

Let's say the first projection happens at time $t=t_0$, i.e 
\be \label{eq:proj_1}
\phi_*\sin(t_0) = \phi_1,
\ee 
then the second projection constraint gives us the following relation
\be \label{eq:proj_2}
\phi_*\sin(t_0+T_1) = \phi_2.
\ee 
These two equations fix the variables $t_0, \phi_*$,
\be \label{eq:saddle_parameter}
t_0 = \arctan\Big(\frac{\phi_1\sin T_1}{\phi_2 - \phi_1\cos T_1}\Big) \ ; \ \phi_* = \frac{\sqrt{\phi_1^2 + \phi_2^2 - 2\phi_1\phi_2\cos T_1}}{\sin T_1}.
\ee 
This makes it clear why we are projecting on two $\phi$ values in the question. Since the classical solution \eqref{eq:bb_bc_again} has a free parameter $\phi_*$, projecting on the dilaton value at one point would not fix the solution, so in the GPI we would have to do an integral over all solutions. But fixing the dilaton at two points fixes the solution so we expect a match from the classical solution and an approximation of the GPI. 

Now the classical answer is easy to compute, it is given by 
\be \label{eq:meas_1}
\phi_f = \phi(t_0 + T_1 + T_2) = \phi_*\sin(t_0 + T_1 + T_2) = \phi_2 \cos(T_2) + \sqrt{\phi_*^2 - \phi_2^2}\sin(T_2),
\ee 
and $e^{-\a\phi_f}$ can be similarly computed. Note that the two conditions fixed $\phi_*$ but not $b$ in \eqref{eq:bb_bc_again}, but now we see that the answer doesn't depend on $b$. For future purposes, we should also note that the constant of motion, denoted by $E$ for this solution is given by 
\be \label{E_classical}
E = \phi^2 - (\nabla\phi)^2 = \phi_*^2, 
\ee 
which is again fixed by the saddle. 

Some clarifications about the above computation are in order. We did the analysis in the solution \eqref{eq:bb_bc_again} without any record matter lines, but we know from earlier discussion that measuring the dilaton creates backreaction and hence produces a record. This implies that the above analysis is not accurate, or in other words, will not match with the GPI in a generic regime. However, it can be the approximate answer in an appropriate regime. In particular, we want to be in a setting where the backreaction from the dilaton projection and the measurement is small, meaning in particular that we want $\alpha$ to be small. Furthermore, ignoring the record worldline means the jump discontinuity across it should be small, that means the record mass should be small. We will see that under these assumptions, the GPI and the matrix model expression for the answers to the question matches with the semi-classical answer.

\paragraph{Gravitational path integral:} In this section we will show how the gravitational path integral answer in principle matches with the classical answer, and leave the detailed matching of the saddle for the following section. We will also notice some peculiarity of the no boundary GPI calculation that is specific to AdS JT gravity in a closed universe. 

Usually in a no boundary GPI computation, we look for Euclidean saddles with the correct properties (e.g. $S^d$ saddles for $dS_{d-1,1}$ gravity computations \cite{Gibbons:1976ue,Hartle:1983ai}), and any explicit Lorentzian piece to the calculation is done by a Lorentzian excursion of the saddle, i.e. via the Schwinger-Keldysh contour prescription. 

But the simplest solution of AdS JT gravity of sphere topology belongs to the family
\begin{equation}
  ds^2 = -dt^2 + b^2\cos^2(t)\,d\theta^2, \qquad \phi(t) = \phi_*\sin(t),
  \qquad \theta\sim\theta+2\pi ,
\end{equation}
which for real $b$ is a Lorentzian big-bang/big-crunch universe whose maximal
spatial slice, at $t=0$, has circumference $2\pi b$. First we note that
regularity at the south pole ($t\to-\pi/2$) requires $b^2=-1$, i.e.\ $b=\pm i$,
where the geometry becomes a sphere with $(-,-)$ signature \cite{Maldacena:2019cbz,Maldacena:2019cbz,Usatyuk:2024mzs}. This is an
important observation: the wavefunction of the universe computed from the
no-boundary GPI is a delta function supported at $b=i$ for the maximal spatial
slice size, i.e.\ away from the real-$b$ Lorentzian solutions.

This is again specific to pure JT gravity, in a more realistic (e.g. higher dimensional or $W(\phi)$ dilaton gravity) theory the wavefunction of the universe will have a distribution in the size of the maximal spatial slice (or the minimal slice for de Sitter). 

The $t$ coordinate is Lorentzian to begin with. So the Schwinger Keldysh contour will instead look like the following: 
\be \label{fig:contour_num}
\vcenter{\hbox{\includegraphics[scale=0.3]{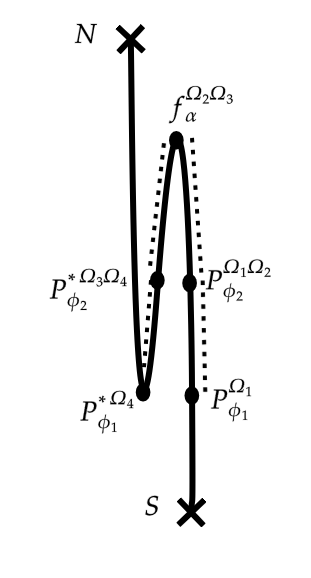}}}
\ee 
where we start from the south pole and move up till some point (to be fixed by saddle point analysis) and insert the field operator $P^{\Omega_1}_{\phi_1}$ that corresponds to projecting on $\phi = \phi_1$ and creating a record or clock $\Omega_1$, move up by proper time $T_1$ and insert the operator $P^{\Omega_1 \Omega_2}_{\phi_2}$ for projecting on $\phi_2$ (which interacts with the clock as well, hence the label in the superscript), and then move up by time $T_2$ and insert the gauge invariant operator $f^{\Omega_1\Omega_2}_{\a}$ that measures $e^{-\a\phi}$ along the record's worldline. We have discussed in detail what the individual operators look like in the matrix model language in section \ref{subsec_localized_obs}, and will also explain in the next section where we do a detailed saddle point analysis. After the $e^{-\a\phi}$ insertion, we should come down the Lorentzian $t$ contour and insert the complex conjugates of the two projection operators, and then continue up to the north pole, so the whole contour looks like fig.\eqref{fig:contour_num}. The dotted lines in \eqref{fig:contour_num} denotes the existence of record worldlines in those parts.

As emphasized before, the correct normalization is crucial, since otherwise we will get nonsensical answers and it won't match the expected classical answer. In this case the denominator will again be a no boundary path integral, with the contour for $t$ like the following: 
\be 
\vcenter{\hbox{\includegraphics[scale=0.3]{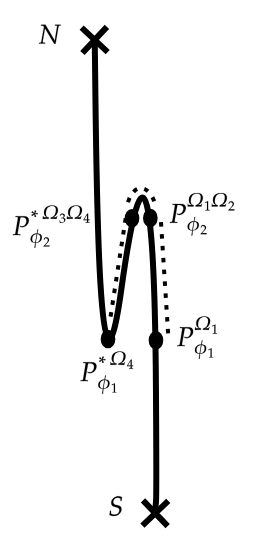}}},
\ee 
where we insert the two projectors and their complex conjugates as in the numerator, but without the measurement. 

Let us see qualitatively how the saddle point analysis of the GPI mentioned above gives the classical answer in leading approximation. As discussed above, the two projections involving $\{\phi_1, T_1, \phi_2\}$ picks up a unique saddle of the path integral, defined by the same equations as \eqref{eq:saddle_parameter}. Importantly, note that since this part of the path integral is common to both the numerator and the denominator, the same saddle dominates in both of them. In addition, using the approximation of small conical angles and small record mass, we can approximate the GPI as 
\be \label{eq:GPI_saddle_example}
\begin{split}
    \langle e^{-\a\phi}\rangle_{\phi_1, T_1, \phi_2, T_2} &\sim \frac{e^{-S_{saddle}}\times (\text{fluctuation det.}) \Big(e^{-\a \phi_f} \Big)+ O(e^{-S_0})}{e^{-S_{saddle}}\times (\text{fluctuation det.})\Big(1 \Big) + O(e^{-S_0})}\\
    &\sim e^{-\a\phi_f} + O(e^{-S_0}),
\end{split}
\ee 
where we used the fact that the on-shell action of the saddle and the one loop determinant around the action is the same in the numerator and the denominator. The limit in which we expect this expression to hold is the regime where JT is semi-classical, and where the record behaves like a classical particle traveling along a worldline whose backreaction is small compared to the background.

So we get the answer $e^{-\a\phi_f}$ where $\phi_f$ is the same as the classical answer, i.e. \eqref{eq:meas_1}. This exemplifies our previous claim that an appropriate conditioned expectation value doesn't have the normalization or the large backreaction problem. The arguments leading to \eqref{eq:GPI_saddle_example} were qualitative, in the next section we use the appropriate operators and do the honest saddle point analysis of the matrix model translation of the path integral.

\paragraph{Matrix model: }
In this section we will make the path integral computation precise, by using the matrix model language developed in section \ref{matrix_description}. First let's write down the quantity we are computing using the following building blocks, obtained from expressions in section \ref{matrix_description} and appendix \ref{appB}. The relevant single trace insertions, corresponding to the two dilaton projections and the $e^{-\a\phi}$ insertion are 
{\small
\begin{align}
    &\mathbf{P}^{\Omega_1}_{\phi_1}(E) = \int_{-\infty}^{\infty} d\alpha' e^{i \alpha' \phi_1} \int_{-\infty}^{\infty} dl_1 e^{-\Delta_1 l_1} \exp \left( -2 e^{-l_1} \coth \frac{\alpha'}{2} \right) 2 K_{2 i \sqrt{E}} \left( \frac{-2 e^{-l_1}}{\sinh \frac{\alpha'}{2}} \right), \label{PO} \\
    & \mathbf{P}^{\Omega_1 \Omega_2}_{\phi_2}(E,E) = \int_{-\infty}^{\infty} d\alpha'' e^{i\alpha'' \phi_2} \int_{-\infty}^{\infty} dl_2 dl_3 e^{-\Delta_1 l_2 - \Delta_2 l_3} \exp \left( -2 \left( e^{-l_2} + e^{-l_3} \right) \tanh \frac{\alpha''}{4} \right) \nonumber \\ 
    & \quad \qquad \qquad \qquad \qquad \qquad\qquad \qquad \qquad \qquad \qquad \qquad \times \left(2K_{2i\sqrt{E}} \left( \frac{-2 i e^{-\frac{l_2+l_3}{2}}}{\cosh \frac{\alpha''}{4}} \right) \right)^2, \label{POO} \\
    & f^{\Omega_2 \Omega_3}_{\phi, \alpha}(E,E) = \int_{-\infty}^{\infty} dl_4 dl_5 e^{-\Delta_2 l_4 -\Delta_3 l_5} \exp \left( 2i \left( e^{-l_4}+e^{-l_5} \right) \tan \frac{\alpha}{4} \right) \nonumber \\
    & \qquad \qquad \qquad \qquad \qquad \qquad \qquad \qquad \times \left( 2 K_{2i\sqrt{E}} \left( \frac{-2i e^{-\frac{l_4 + l_5}{2}}}{\cos \frac{\alpha}{4}} \right) \right)^2. \label{fOO}
\end{align} }
We have explicitly derived \eqref{PO}, \eqref{POO} and \eqref{fOO} in appendix \ref{appB}, see \eqref{appB_pphi*}, \eqref{appB_pphi2} and \eqref{n=2q}. Note that in this section, the notation we use is slightly different from Appendix \ref{appB} and Section \ref{matrix_description}. Here, the objects $\mathbf{P}$ and $f$ are understood to not have any $g_\Delta$ factors -- these are stripped off and manipulated separately. Instead, the $g_\Delta$ factors then appear explicitly in the combined integrals, and the reader can check that using the original definitions gives the same final form. 

The full conditioned quantity we want to compute is

\begin{align}\label{exp_alpha_phi}
    &\langle e^{-\alpha \phi} \rangle = \frac{A}{D} \\
    &A = \int dE \rho(E)  \Big(\prod_{i=1}^{4} \int d\Delta_i (g_{\Delta_i}(E))^{-1} \Big)\mathbf{P}_{\phi_1}^{\Omega_1}(E) e^{-i \Delta_1 T_1} \mathbf{P}^{\Omega_1 \Omega_2}_{\phi_2}(E,E) e^{-i\Delta_2 T_2} \nonumber \\
    & \qquad \qquad \qquad \qquad  \times f_{\phi, \alpha}^{\Omega_2 \Omega_3}(E,E) e^{i \Delta_3 T_2} \mathbf{P^*}_{\phi_2}^{\Omega_3 \Omega_4}(E,E) e^{i \Delta_4 T_1} \mathbf{P^*}^{\Omega_4}_{\phi_1}(E) \\
    &D = \int dE \rho(E)  \Big(\prod_{i=1}^{4} \int d\Delta_i (g_{\Delta_i}(E))^{-1}\Big) \mathbf{P}_{\phi_1}^{\Omega_1}(E) e^{-i \Delta_1 T_1} \mathbf{P}^{\Omega_1 \Omega_2}_{\phi_2}(E,E) \nonumber \\
    & \qquad \qquad \qquad \qquad \qquad \times {g_{\De_2}(E,E)\delta(\Delta_2-\Delta_3)} \times \mathbf{P^*}_{\phi_2}^{\Omega_3 \Omega_4}(E,E) e^{i \Delta_4 T_1} \mathbf{P^*}^{\Omega_4}_{\phi_1}(E)
\end{align}

This is the prediction for the exact JT gravity path integral answer on the sphere topology from chord rules, and we now proceed to check its classical limit. We will explain below how each component of this expression corresponds to individual pieces of the GPI. Effectively we slice the no boundary configuration into chunks, and glue them using appropriate functions to be described below. Each of the functions $P^{\Omega_1}_{\phi_1}, P^{\Omega_1\Omega_2}_{\phi_2}, f^{\Omega_2\Omega_3}_{\phi,\a}$ and their complex conjugate correspond to parts of the following slicing
\begin{align}
    \vcenter{\hbox{\includegraphics[scale=0.5]{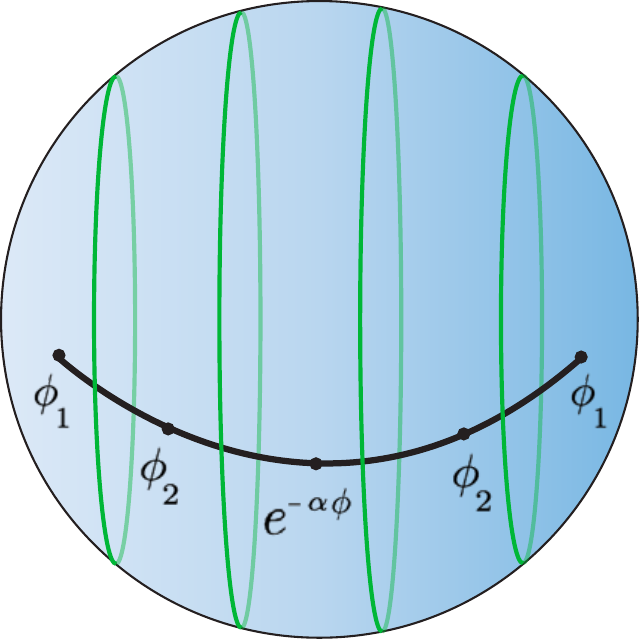}}}.
\end{align}
Notably, here the green slices are being done at asymptotic infinity. The reason for this is the fact that we defined the functions $P, f$ etc by comparing with the classical solution with an asymptotic boundary. The fact that the renormalized lengths in \eqref{PO} or \eqref{POO} range between $(-\infty, \infty)$ is a result of that. The resulting pieces from this cutting procedure are disks and cylinders with conical angles and record lines as shown in \eqref{disk_cyl}. The green boundaries are understood as having boundary condition defined by the invariant $E$, which agrees with the functions in \eqref{PO}, \eqref{POO}.
\begin{align}\label{disk_cyl}
    \vcenter{\hbox{\includegraphics[scale=0.5]{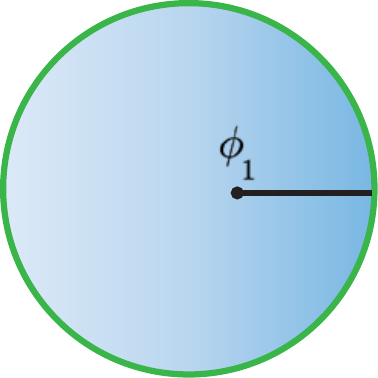}}} \qquad \qquad \qquad  \vcenter{\hbox{\includegraphics[scale=0.5]{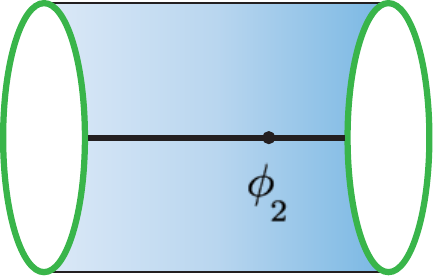}}}
\end{align}

The price we pay for this decomposition is that we must go out to asymptotic infinity, glue with the next piece,  and come back. This gluing is captured by the inclusion of the $1/g_{\Delta}$ factors (inverse of the matter propagator) each time this cut is performed -- these are precisely the factors needed to compensate for a matter particle $\Delta$ propagating to infinity and back. We can see explicitly from computations such as (2.10) in \cite{Jafferis:2022wez} that the factor of $g_{\Delta}(E) = \frac{\Gamma(\Delta\pm 2i\sqrt{E}) \Gamma(\Delta)^2}{\Gamma(2\Delta)}$ arises from computing configurations of the form 
\begin{align}
    \langle \Tr e^{-\beta H} O(\tau) O(0) \rangle_{D} &= e^{S_0} \int_0^{\infty} ds_1 ds_2 \rho(s_1) \rho(s_2) e^{-(\tau s_1^2 + (\beta-\tau) s_2^2)} \frac{\Gamma(\Delta \pm i s_1 \pm i s_2)}{\Gamma(2\Delta)} \\
    & \sim  \qquad \vcenter{\hbox{\includegraphics[scale=0.3]{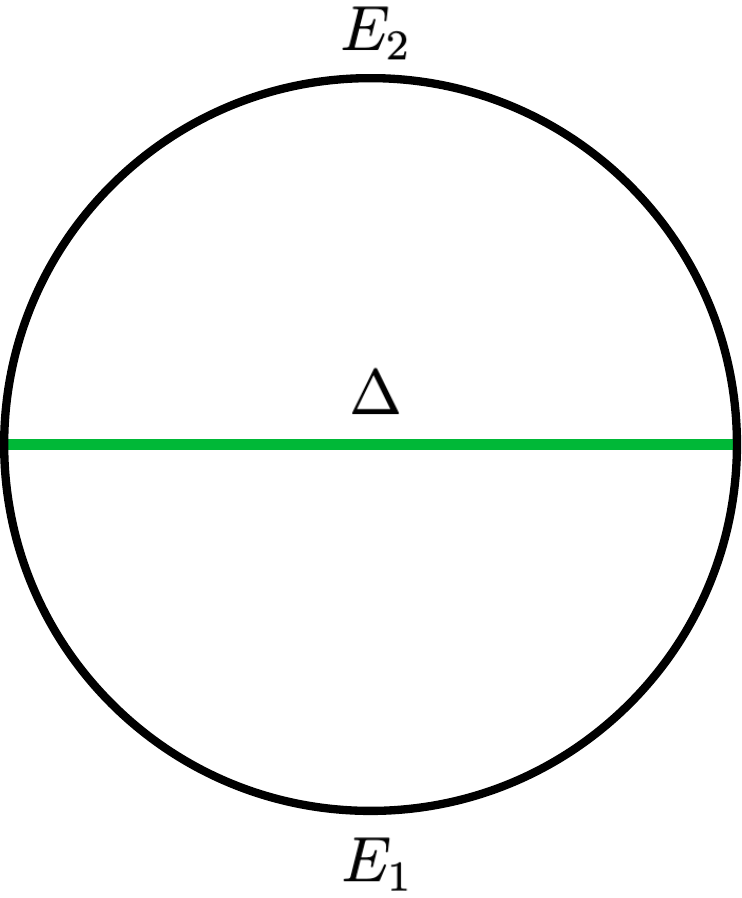}}}
\end{align}
We can extract the expression in energy basis and select $s_1=s_2=s = \sqrt{E}$ for this quantity to get exactly
\begin{align}
    e^{\Delta \hat l} \sim \frac{\Gamma(\Delta \pm 2is) \Gamma(\Delta)^2}{\Gamma(2\Delta)}
\end{align}
where the LHS may have some energy dependence outside of the exponential.

In the semi-classical approximation of large $E$, we can use the Stirling approximation for $g_{\Delta}$:
\begin{align}
    g_{\Delta}(E) &= \frac{\Gamma(\Delta \pm 2i\sqrt{E}) \Gamma(\Delta)^2}{\Gamma(2\Delta)} \sim 2 \pi^{3/2} \frac{\Gamma(\Delta)}{\Gamma(\Delta + \frac12)} E^{\Delta-\frac12} e^{-2\pi \sqrt{E}} \\
    \frac{1}{g_{\Delta}(E)} & \sim \frac{\Delta}{2\pi} E^{-\Delta+\frac12} e^{2\pi \sqrt{E}} \sim e^{-\Delta \hat{l}} \label{g} 
\end{align}
where we identify the quantity which multiplies $\Delta$ in the exponent as the length parameter $\hat{l} = \log E$, which agrees with the classical length relation in JT. The shift by $1/2$ is not something that our formalism is sensitive to since we are operating in the setting where $E \gg \Delta \gg 1$, which is why we ignore it in this analysis. We will use these results shortly. 

To compare this quantity to the semi-classical analysis, we need to take the appropriate limit, which in this case amounts to $E\gg1$ and using the saddle point approximations for all the integrals. In particular, for the saddle point analysis it is helpful to use the following presentation of the Bessel K functions \cite[eq. 10.32.9]{NIST:DLMF}:
\begin{align}
    K_{\nu}(z) = \frac12 \int_{-\infty}^{\infty} dt e^{-z \cosh t +\nu t} .
\end{align}

Our comparison consists of three parts. First, we want to check that the individual components of the formalism match up between the MM presentation and gravity descriptions. The second thing we need to check is that the energy which arises from the MM computations is the same as what is dictated by the JT equations of motion. The third thing we want to check is that the saddle point answer to \eqref{exp_alpha_phi} agrees with \eqref{eq:GPI_saddle_example}. Then we can claim that the formalism indeed reproduces the gravity computations in a way that should work for general observables thanks to the second check.
Let's perform these checks in order.

\paragraph{1.} We need to check that the saddle points for the $l_i$ in each of the pieces in \eqref{PO} - \eqref{fOO} match the values of $l_i$ computed from gravity. We can check this explicitly for each of them. 
The $l$ saddles are the following for each of the ``projector" pieces (for the saddles of the other integration variables, see Appendix \ref{appC}):
\begin{align}
    \mathbf{P}^{\Omega_1}_{\phi_1} &: \quad 2 e^{-l_1} = 2i \phi_1 + i \sqrt{4 \phi_1^2 - \Delta_1^2 -4E} \label{l1_saddle}\\
    \mathbf{P}^{\Omega_1 \Omega_2}_{\phi_2} &: \quad 2 e^{-l_2} = 2i \phi_2 + i \sqrt{4\phi_2^2 -\Delta_1^2 -4E} \label{l2_saddle}\\
    & \, \, \, \, \, \quad 2e^{-l_3} = 2i\phi_2 - i \sqrt{4\phi_2^2 - \Delta_2^2 -4E} \label{l3_saddle}
\end{align}
These precisely match the saddles obtained from computing each of these pieces classically as shown in Appendix \ref{appC}. There is a subtlety we should highlight about how the $l$ variables in the MM saddle integrals relate to the length variables we used in classical geometry computations. It turns out that they are in fact related by a shift of $i\pi/2$ due to the shift in coordinates when analytically continuing between the disk and trumpet metrics. The upshot is that in order to match \eqref{l1_saddle}-\eqref{l3_saddle} to classical lengths, we need to shift the $l$ variables by $i\pi/2$. Upon doing this, the saddles derived above match the classical answers. This is shown in detail in Appendix \ref{appC}.

\paragraph{2.} To obtain the energy value from the MM computation, we recall that the numerator of the computation \eqref{exp_alpha_phi} involves an integral over $\Delta_{1\dots4}$ which for the purpose of this check we can choose to do first. By rewriting $1/g_{\Delta_i}$ using \eqref{g}, the integral over $\Delta_1$ becomes
\begin{align}\label{length_int}
    \int d\Delta_1 e^{-\Delta_1 (l_1+l_2-iT_1+\log E)}
\end{align}
 where we may assume $l_1, l_2$ are the saddle point values computed earlier. This integral results in a delta function which sets \footnote{More precisely, we include a Gaussian envelope over the record weight $\De$ centred around some $\De_*$ (see \eqref{envelope}) that is parametrically smaller than the variables $\phi_i, T_i$. The the integral \eqref{length_int} is dominated by \eqref{E_saddle}, where we have ignored $\De_*$ for being smaller than the other quantities.}
\begin{align}\label{E_saddle}
    l_1 + l_2 - iT_1 + \log E = 0
\end{align}
from which one can solve for $E$ using \eqref{l1_saddle},\eqref{l2_saddle}. We simplify this equation at small $\Delta \ll E$ to be:
\begin{align} \label{saddle_E}
    \log \left(-\frac{E}{\left(\phi_1+\sqrt{\phi_1^2-E}\right)\left(\phi_2+\sqrt{\phi_2^2-E}\right)}\right) = iT_1.
\end{align}
From the classical geometry, using the solution to the dilaton and $E = \phi^2 -(\nabla \phi)^2 $, we get
\begin{align} \label{classical_E}
    \cos T_1 = \frac{\phi_1 \phi_2 + \sqrt{(\phi_1^2-E)(\phi_2^2-E)}}{E}.
\end{align}
By computing $\frac12 (e^{iT_1} + e^{-iT_1})$ using the expression in \eqref{saddle_E}, we find that it matches the classical answer \eqref{classical_E}. Therefore the energy picked up by the matrix integral saddle is the same as the classical solution invariant \eqref{E_classical}. We can also start with the other end of the integrals in \eqref{exp_alpha_phi}, i.e. $P^{*\Omega_4}_{\phi_1}$ and $P^{*\Omega_3\Omega_4}_{\phi_2}$ and obtain the saddle values for the corresponding lengths and the energy, and verify that they correspond to the same numbers. 

This has an important consequence. Note that in getting the saddle value of energy $E$, we didn't have to look at the $f^{\Omega_2\Omega_3}_{\phi, \a}$ piece, this was obtained by just analysing the $P_{\phi_1}^{\Omega_1}$ and $P^{\Omega_1\Omega_2}_{\phi_2}$ pieces. And this piece is common to both the numerator and denominator in \eqref{exp_alpha_phi}. So the saddle geometries (determined by $E$) are the same in the numerator and the denominator. Hence, this shows how the conditioned expectation value doesn't suffer from the large backreaction problem discussed in section \ref{issueswithdelta}.

\paragraph{3.} Finding the value of the dilaton at time $T_2$ after the measurement prescription we described is straightforward in the approximation of small back-reaction.
This is simply given by $e^{-\alpha \phi_f}$ where $\phi_f$ was evaluated in \eqref{eq:meas_1}. The result is then
\begin{align} \label{classical_answer}
    \exp \left( -\alpha \phi(T_2) \right) = \exp \left( -\alpha \left(\phi_2 \cos T_2 + \sqrt{E-\phi_2^2} \sin T_2 \right) \right)
\end{align}

Now, from the MM side, we need to compute \eqref{exp_alpha_phi} and verify that it matches $\exp(-\alpha \phi(T_2) )$ as computed in \eqref{classical_answer}. 
We already evaluated the saddle points for $\mathbf{P}^{\Omega_1}_{\phi_1}$ and $\mathbf{P}^{\Omega_1 \Omega_2}_{\phi_2}$ in \eqref{l1_saddle}-\eqref{l3_saddle}, so finding the saddles for $l_8$ in $\mathbf{P^*}^{\Omega_4}_{\phi_1}$ and $l_6, l_7$ in $\mathbf{P^*}^{\Omega_3 \Omega_4}_{\phi_2}$ is a matter of checking which terms change sign upon conjugation. A subtle point is that the $\delta$ function in $\phi$ stays the same upon complex conjugation, so the $e^{i\alpha \phi_i}$ term is not affected. 

One can then check we have the following saddles:
\begin{align}
    \mathbf{P^*}^{\Omega_4}_{\phi_1} &: \quad 2 e^{-l_8} = 2i \phi_1 - i \sqrt{4 \phi_1^2 - \Delta_4^2 -4E} \label{l8_saddle}\\
    \mathbf{P^*}^{\Omega_3 \Omega_4}_{\phi_2} &: \quad 2 e^{-l_6} = 2i \phi_2 - i \sqrt{4\phi_2^2 -\Delta_3^2 -4E} \label{l6_saddle}\\
    & \, \, \, \, \, \quad 2e^{-l_7} = 2i\phi_2 + i \sqrt{4\phi_2^2 - \Delta_4^2 -4E} \label{l7_saddle}
\end{align}
where we can check that 
\begin{align}
    16E^2 = 2e^{-l_1} \, 2e^{-l_2} \, 2 e^{-l_7} \, 2 e^{-l_8}
\end{align}
as needed.
So, the only left-over variables are $l_4$ and $l_5$, which are fixed by the integrals over $\Delta_2, \Delta_3$ in terms of known data: 
\begin{align}
    l_3 + l_4 + iT_2 + \log E = 0 \label{l4_saddle}\\
    l_6 + l_5 - iT_2 +\log E = 0 \label{l5_saddle}
\end{align}
As described before, there is a subtlety in how these $l$ variables relate to the length variables we used in classical geometry computations. They are related by a shift of $i\pi/2$ as explained in Appendix \ref{appC}, so for the purposes of this computation we write the shift at this stage so that we can compare the final answer to the classical analysis more easily. Under this shift, we get the relations
\begin{align}
    l_3 + l_4 + iT_2 + \log E + i\pi = 0 \label{l4_saddle_shift}\\
    l_6 + l_5 - iT_2 +\log E +i\pi = 0 \label{l5_saddle_shift}
\end{align}
which are now in the form we can compare directly to \eqref{classical_answer}.

In fact, at the saddle point of $E$ and $l_4, l_5$, all the ingredients of \eqref{exp_alpha_phi} cancel except for the following remaining part of the $f_{\phi,\alpha}$ integral:
\be
\begin{split} \label{leading_alpha_phi}
   \scalebox{0.85}{$\displaystyle
   \langle e^{-\alpha \phi} \rangle = \int dt_1 dt_2 e^{2i\sqrt{E}(t_1+t_2)} \exp \left( 2i\left(e^{-l_4}+e^{-l_5}\right) \tan \frac{\alpha}{4} \right) \exp \left( 2i e^{-\frac{l_4 + l_5}{2}} \frac{\cosh t_1 + \cosh t_2}{\cos \frac{\alpha}{4}} \right) $}
\end{split}
\ee
This makes the heuristic argument mentioned in \eqref{eq:GPI_saddle_example} precise i.e. since the saddle point of the numerator and the denominator are identical, the on-shell actions cancel between them, and we end up with the saddle value of the desired insertion. The saddle points for $t_1, t_2$ are at
\begin{align}
    \sinh t_1 = \sinh t_2 = -\sqrt{E} \, e^{\frac{l_4+l_5}{2}} \cos \frac{\alpha}{4}
\end{align}
In the limit of small $\alpha$, the saddle value for \eqref{leading_alpha_phi} is given by
\begin{align}
    \langle e^{-\alpha \phi} \rangle_{saddle} &= \exp \left(\frac{i\alpha}{2} \left( e^{-l_4}+e^{-l_5} \right) \right) \\
    &= \exp \left(\frac{i\alpha}{2} E \left( e^{l_3 + iT_2 + i\pi}+e^{l_6 - iT_2 + i\pi} \right)  \right) \\
    &=  \exp \left(-\alpha \left( \phi_2 \cos T_2 + \sqrt{E-\phi_2^2} \sin T_2 \right) \right)
\end{align}
where in the second step we used the saddles in \eqref{l4_saddle}, \eqref{l5_saddle}, and then in the third step substituted their values and simplified.
We see that this is exactly the same result as the classical value in \eqref{classical_answer}, so we have a match.

In summary, we have shown that for simple enough conditioned observables, the matrix model machinery developed in section \ref{matrix_description} agrees (to leading order in saddle point approximation) with the result expected from the classical Lorentzian geometry. We also showed how each component of the overall complicated looking expression \eqref{exp_alpha_phi} has an intuitive explanation. Furthermore, this analysis clarified our claim on how the conditioned expectation value solves the problem of large backreaction and normalization.

\section{Conditioned and sequential full slice observables}\label{nonlocal_observables}
In this section, we quickly go over how our proposed formalism that includes a record worldline between the projection and the successive measurements modifies the computation of the full-slice observables, and gives meaningful answers. We postponed this discussion until now because we are more interested in localized observables, but for completeness we include full-slice treatment here.

Consider the full slice operators  $O_f$ that we described in Section \ref{full_slice}. A natural kind of conditioning can be fixing the length of the slice at some point in the past to be in a window $I = [b_1, b_2]$. That can be done by introducing a similar observable 
    \be 
    O_{b_0} = \int_I b db \, \ket{b}\bra{b}
    \ee 
We could also condition on the variable $E$ in the past, since $b$ and $E$ are related via \eqref{basis_change}. Physically we would like to imagine that there is some apparatus that can measure the full slice observables, and the fact that the conditioning and the measurement is done by the same apparatus essentially connects the two observables causally. 

Following the discussion on the localized observable, we continue to model the record as a scalar particle minimally coupled to gravity. It is clear that more complicated choice of preconditioning puts more structure on the observer/record, but the basic rules aren't changed. So, for the sake of explaining the formalism, we will stick to a simple model of a record with a clock.

With this setup, let us write down the prescription for determining ``the expectation value of the observable $O$ given another observable $O_1$ was measured $T$ proper time before in the past (in the record's frame)". The pictorial description of the path integral computation takes the following form:
\begin{align} \label{nl_cond_1}
\langle O \rangle_{O_1} &= \left. \left( \quad \vcenter{\hbox{\includegraphics[scale=0.35]{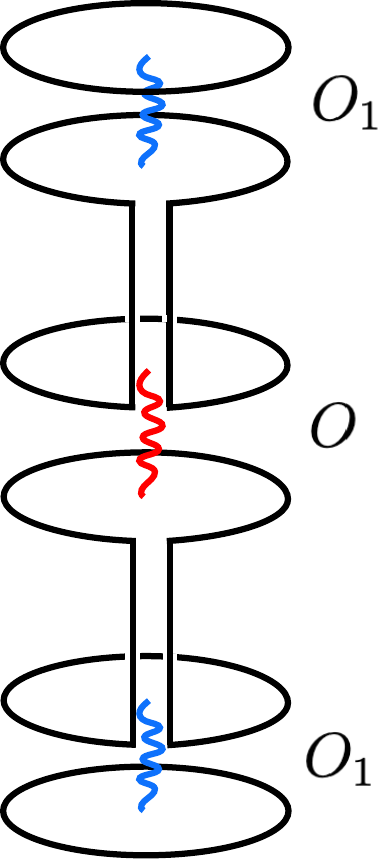}}} \right) \middle/ \right. \left( \quad \vcenter{\hbox{\includegraphics[scale=0.4]{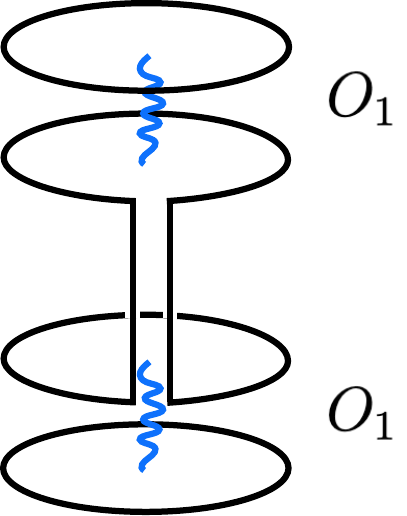}}} \right) \\
&= \left. \left( \quad \vcenter{\hbox{\includegraphics[scale=0.35]{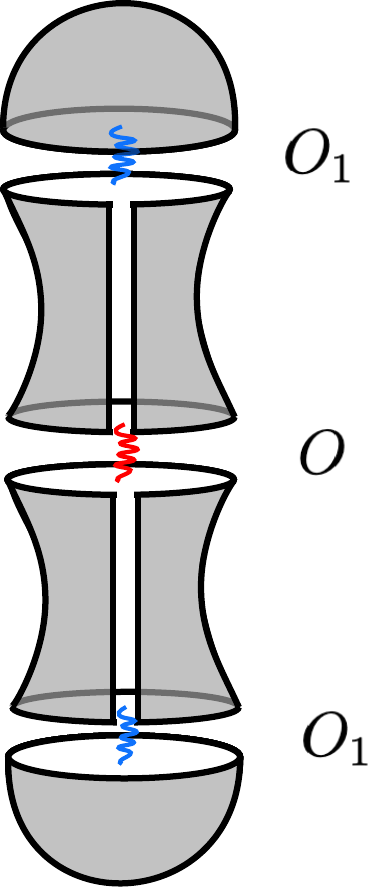}}} \quad + \mathcal{O}(e^{-S_0}) \right) \middle/ \right. \left( \quad \vcenter{\hbox{\includegraphics[scale=0.4]{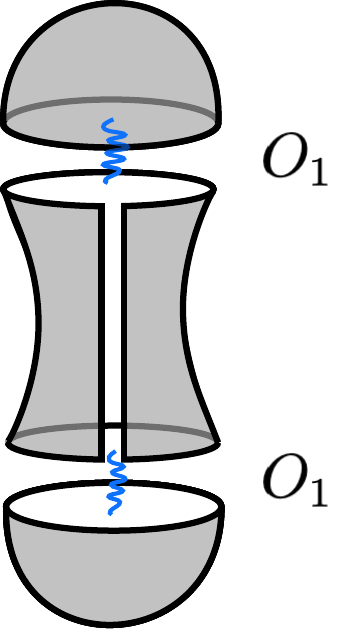}}} \quad + \mathcal{O}(e^{-S_0}) \right)
\end{align}
\\
where $\mathcal{O}(e^{-S_0})$ means contribution from subleading topologies.
To be precise, parts of the diagram includes Lorentzian excursion, which we have not shown for simplicity. Let's focus on the numerator first. We have the observable $O$ in the middle, with two observer lines connecting to the conditioning observable $O_1$ on two sides (we are assuming $O_1^*(b_2, b_1)= O_1(b_1, b_2)$ for simplicity, otherwise we should add the Hermitian conjugate in the bra). We integrate over all possible geometries while keeping this structure fixed. Additionally, we again allow record mass to change before and after the insertions, and integrate over the record mass $\De_{\Omega}$. The steps are identical to that of the localized observable. The leading contribution is shown in the first term on the RHS of \eqref{nl_cond_1}.
We can evaluate the answer by plugging in JT matrix integral expressions using the following rules: 
\begin{itemize}
\item plug in $f(E, E')$ (or $f_1(E,E')$) for each observable $O$ (or $O_1$) (see \eqref{lc_obs_2}) insertion,
\item plug in $e^{\pm i\De_\Omega T}g_{\De_\Omega}(E,E')$ (see \eqref{eq:matter_prop})for the record worldline propagator depending on the up or downward Lorentzian excursion, and
\item fill in every disk topology with the JT density of states $\rho_0(E)$ (for leading answer). 
\end{itemize}
Using this prescription, we end up with the following leading order expression for the numerator of \eqref{nl_cond_1}:
\be \label{cond_exp_2}
\begin{split} 
    \text{num.} &= \int d\De_1 d\De_2\int \Big(\prod_{i=1}^4 dE_i\Big) \rho_0(E_1) f_1(E_1, E_2)e^{-i\De_1 T}g_{\De_1}(E_2, E_2)\rho_0(E_2)\\
    &\hspace{90pt} \times f(E_2, E_3) e^{+i\De_2T}g_{\De_2}(E_3, E_3)\rho_0(E_3)f_1(E_3, E_4)\rho_0(E_4),
\end{split}
\ee 
and for the denominator 
\be \label{cond_exp_denom}
\begin{split}
    \text{denom.} &= \int d\De_1 \int \prod_{i=1}^3dE_i \rho_0(E_1)f_1(E_1, E_2) g_{\De_1}(E_2, E_2)\rho_0(E_2) f_1(E_2, E_3)\rho_0(E_3),
\end{split}
\ee  
which is equivalent to the numerator but replacing $O_f$ with the identity
\be 
\mathds{1} = \int \Big(\prod_{i=1}^2 dE_i d\De_i\Big)\frac{\de(E_1 - E_2)\de(\De_1 - \De_2)}{\rho_0(E_1)g_{\De_1}(E_1, E_1)}.
\ee 
As we explained before, the leading contribution is the full answer for the single instantiation theory, with the integrals replaced by sums and so on. And for well-behaved functions $f_a(E_i, E_j), g_{\De}(E_i, E_j)$ the expression \eqref{cond_exp_2} is a good approximation to the discrete sum of single instantiation theory. On the other hand, for the ensemble averaged theory,  there are subleading contributions which we can express using the usual matrix model treatment of JT gravity.

Practically, including the observer line accomplishes two things: first, it disallows the nucleation of universes, i.e. the disconnected contributions to the expectation value coming from capping off with the sphere at each end\footnote{This was the motivation for the authors of \cite{Abdalla:2025gzn} to add an observer in closed universe JT gravity.}; second, it fixes the order of observables, therefore fixing the abelian observable algebra problem by making a choice of order. 

As explained in Section \ref{observables}, the denominator \eqref{cond_exp_denom} is an important ingredient for a normalized expectation value. 

This is our proposal for computing conditioned expectation values of observables in closed universe quantum gravity, applied to full-slice observables in pure JT gravity.  
Generalising to more conditioning is straightforward. To condition with more observables in the past, we add the same connected object with different operator labels into the path integral. Put simply, the objects and their normalizations ``stack" as follows:
\begin{align}
\langle O \rangle_{O_1,O_2} = \left. \left( \quad \vcenter{\hbox{\includegraphics[scale=0.3]{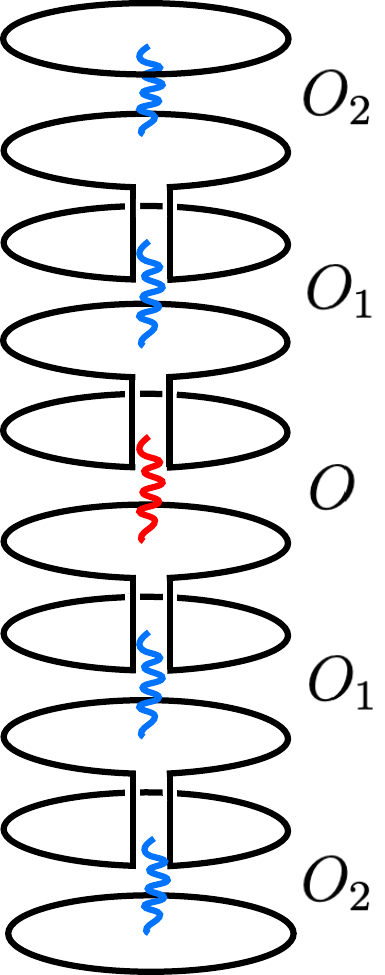}}} \right) \middle/ \left( \quad \vcenter{\hbox{\includegraphics[scale=0.35]{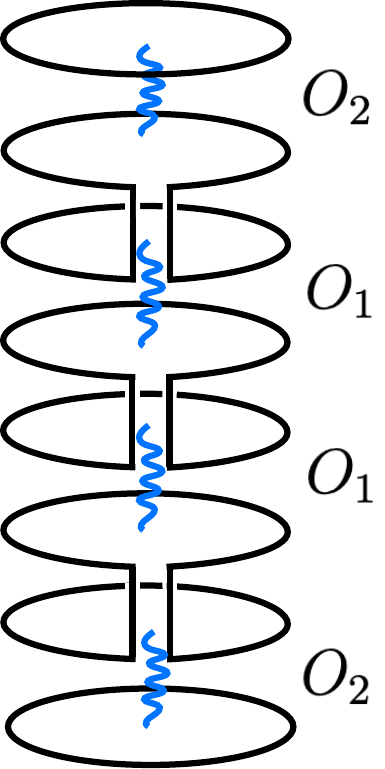}}} \right) \right.
\end{align}

What this formalism means for a putative quantum mechanical description of the results will be discussed in section \ref{hilbert_space_picture} in detail. 

Although we used the record with a clock in this section, we can also consider an ``inert" record which does not keep time and so does not carry any information beyond the fact that the prior measurement took place. The only difference is that the inert record would not carry an extra factor of Hilbert space associated to its internal state.

\section{Hilbert space interpretation}\label{hilbert_space_picture}

In this section, we will interpret  the matrix model expressions we derived as objects acting on an effective Hilbert space. We will present results for both full-slice and localized observables.

\subsection{Full slice observables}
Let us see how to interpret the conditioned measurement of the full slice observables as  an expectation value of an operator in some state. 
In the single instantiation theory, the conditioned expectation value of the full slice observable $O$ \eqref{nl_cond_1} is given by the ratio of \eqref{cond_exp_2} and \eqref{cond_exp_denom}, but the integral over $E_i$ with weight $\rho_0(E_i)$ now replaced by discrete sums. 

Imagining \eqref{nl_cond_1} as a Lorentzian computation, and making a state cut at a given time suggests that the relevant states for the problem correspond to circular spatial slices with a marked point. This is precisely the canonical extended or observer Hilbert space, in which the GPI formulation of the computation can approximately be interpreted as an ordinary QM conditioned observable. 

This extended Hilbert space is very similar to the perturbative Hilbert space that we talked about in section \ref{closedRecap}. States are still labeled by the length of the spatial slice, i.e $\ket{b}, b \in \mb{R}^+$, or equivalently $\ket{E}, E\in \mb{R}^+$\footnote{Remember we are looking at pure JT gravity for this part.}, but in addition is also characterized by the mass (or dimension $\De$) of the record. The inner product is computed by the corresponding Euclidean gravitational path integral with annulus topology, which gets modified due to the presence of the worldline of the record. In the convenient $E, \De$ basis, it is now given by 
\be \label{nonlocinnerprod}
\bra{E_1, \De_1}E_2, \De_2\rangle = \de(E_{12})\de(\De_{12})\ \times \vcenter{\hbox{\includegraphics[scale=0.2]{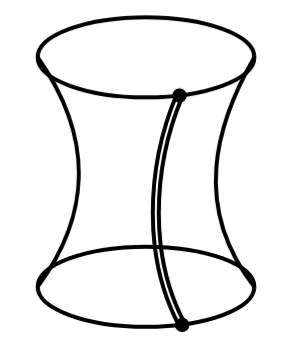}}} = \de(E_{12})\de(\De_{12}) g_{\De_1}(E_1, E_1) \rho_0(E_1).
\ee 
For a discrete set of energies (as in the single instantiation case), this inner product has the form
\begin{align}
    \bra{E_{i_1}, \De_1}E_{i_2}, \De_2\rangle = \delta_{i_1 i_2} \de(\De_{1 2}) g_{\De_{1}}(E_{i_1}, E_{i_1})  
\end{align}

With this extended Hilbert space, consider the following set of operations, 
\begin{enumerate}
    \item Define the projected state, 
    \be \label{proj_state}
    \ket{\psi_{O_1}} := \int dE dE' d\De\ \rho_0(E') O_1(E, E') \ket{E, \De}
    \ee 
    where importantly $\rho_0(E)$ is the JT disk density of states. 
    \item Take the expectation value, 
    \be 
    \bra{\psi_{O_1}}O(T) \ket{\psi_{O_1}} := \int dE_1 dE_1 O(E_1, E_2) \langle \psi_{O_1}|U(-T)\ket{E_1, \De} \langle E_2, \De |U(T)\ket{\psi_{O_1}}
    \ee 
    using the inner product \eqref{nonlocinnerprod} and using $U(T)=e^{-i\De T}\ket{\De}\bra{\De}\otimes \mb{1}_E$. 
    \item Divide by the normalization $\langle \psi_{O_1}\ket{\psi_{O_1}}$. 
\end{enumerate}

Comparing with \eqref{nl_cond_1} and \eqref{cond_exp_2}, we see that the gravitational path integral expression approximately equals the QM expression obtained above 
\be \label{approx_match_nl}
\langle O\rangle_{O_1, \text{GPI}} \equiv \text{\eqref{nl_cond_1}} = \frac{\bra{\psi_{O_1}}O(T) \ket{\psi_{O_1}}}{\langle \psi_{O_1}\ket{\psi_{O_1}}} + O(e^{-S_0})
\ee 

Thus we find a QM interpretation in an extended Hilbert space of  the leading contribution of the path integral. But they are not equal. The inequality comes from the fact that the single instance GPI expression has a sum over discrete labels $E_i$, whereas the RHS of \eqref{approx_match_nl} has an integral over continuous variables, $\sum_{E_i} \to \int dE_i \rho_0(E_i)$.  The integral is only an approximation to the discrete sum, hence the canonical QM answer only approximates the single instance GPI answer, and the corrections are captured by higher topology contributions to the GPI. Thus the extended canonical Hilbert space discussed here only works before the `sum over topologies' done by the GPI.

Explicitly, we can write the mapping between the canonical extended Hilbert space and the exact Hilbert space that results from reading off the single instantiation of the matrix model expression from \eqref{cond_exp_2} as
\begin{align}
    \int dE \, \psi(E) | E , \Delta \rangle^{\mathrm{CQ}, \, \mathrm{ext.}} \longrightarrow \sum_i  \psi(E_{i}) |E_i, \Delta \rangle
\end{align}
where $\mathrm{CQ}, \, \mathrm{ext}$ is the Hilbert space of canonical quantization with a record factor attached. We fixed the matrix model instantiation on the RHS. This implies that the inner products don't match exactly, but are close if the wavefunction $\psi$ is slowly varying compared to the level spacing:
\begin{align}
    \int dE \, \psi^*_1 (E) \psi(E_2) = \sum_i \psi^*_1(E_i) \psi_2(E_i) + \mathcal{O}(e^{-S_0})
\end{align}
Operators in this Hilbert space act in the following manner:
\begin{align}
    \hat O \, | E_{i_1} \rangle = \sum_{i_2} O_{i_1 i_2} |E_{i_2} \rangle
\end{align}
Indeed, the identity operator in CQ gets mapped to the identity operator in the effective Hilbert space, but projection operators don't square to themselves.

\subsection{Localized observables}\label{sec_local_obs}
Let us now explain the Hilbert space interpretation for localized conditioned observables. In section \ref{matrix_description}, we outlined the mapping from GPI observables to their matrix model presentation. Although the expression \eqref{eq:precon_obs_local} for the conditioned expectation value looks like a coordinated single trace operator in the matrix integral, thinking of it as a single trace is not very physical.  This is a feature of JT gravity being $1+1$ dimensional, which makes the worldline have a left and right side. 
The simplest way to see that is in the trace expression: the localized observable piece, i.e. \eqref{eq:obs_2} breaks up into two parts and the final single trace \eqref{eq:coord_trace} actually looks like 
\be 
\tilde{\Tr}\Big(\tilde{\mathbf{P}}^*(H) \tilde{\mathbf{F}}_{n}(H,M_\Psi)\tilde{\mathbf{P}}(H)  \Big) = \sum_{i} \Tr\,(\mathbf{F}^{(i)}_2(H, M_\Psi) \tilde{\mathbf{P}}^*(H) \mathbf{F}^{(i)}_1(H,M_\Psi)\tilde{\mathbf{P}}(H) ),
\ee 
where we needed to split up the $\tilde{\mathbf{F}}_n$ into $\mathbf{F}^{(i)}_1$ and $\mathbf{F}^{(i)}_2$. As a result, the notion of \textit{ordered} localized observables is lost. Instead, a more meaningful way to look at it is the following. Since the record is represented by a matrix $M^{\Omega}_{ab}$ in the energy basis, the meaningful Hilbert space to consider is the `doubled Hilbert space', spanned by the matrix indices, or equivalently $\{\ket{E_i, E_j}\}$ which labels the energies in the two lines of the record matrix $M^{\Omega}$ in the matrix integral:
\begin{align} \label{index_labels}
    \vcenter{\hbox{\includegraphics[scale=0.5]{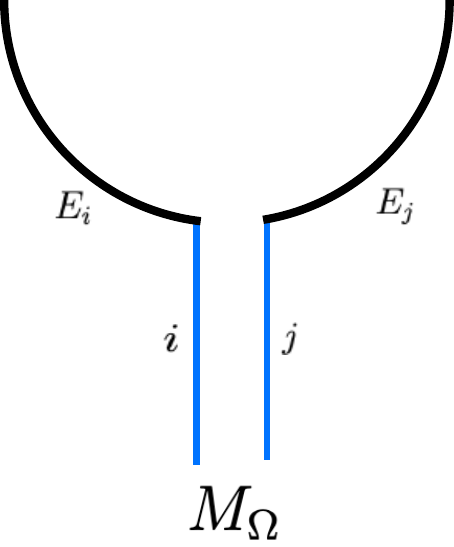}}}
\end{align}
Additionally we need to tensor in the record mass state $\ket{\De_{\Omega}}$.  For this analysis, we fix the matrix instantiation, so there is not integral over energies $E_i$.

With this setup, we can give a Hilbert space interpretation of the expression \eqref{eq:precon_obs_local}. The conditioning produces the following state in the doubled Hilbert space (tensored with the record state):
\be \label{Proj_Hspace}
\int d^2\s \sqrt{g} \, \de(\phi- \phi_1)\vert_{record} \Longrightarrow \mathbf{P}_{\phi_1, \Omega}(H, M_\Psi)_{ij}\ket{E_i,E_j}\otimes\ket{\De_{\Omega}}
\ee

Since the observable \eqref{eq:obs_2} has 4 indices as well as two record matrices $M^\Omega$ and $M^{\Omega'}$, it has the correct structure to be an operator in this doubled Hilbert space, i.e 
\be \label{obs_Hspace}
\int d^2\s \sqrt{g} \, \Psi(\sigma)^n \vert_{record} \Longrightarrow  \tilde{\mathbf{F}}^{\Omega'\Omega}_{n}(H,M_{\Psi})_{ij, kl}  \Big(\ket{E_i,E_j} \otimes \ket{\De_{\Omega'}}\Big)\Big(\bra{E_k,E_l}\otimes\bra{\De_{\Omega}}\Big)
\ee 
Note that because of the index structure, this is an operator of nontrivial rank in the doubled Hilbert space. The Lorentzian time evolution of the record acts trivially on the doubled Hilbert space, and acts as $\exp[-i\De_{\Omega}T]$ on the $\ket{\De_{\Omega}}$ state, i.e. it can be represented as the operator 
\be 
U(T) = \sum_{i,j} \int d\De_\Omega \frac{e^{-i\De_\Omega T}}{g_{\De_\Omega}(E_i,E_j)}  \ket{\De_{\Omega}, E_i, E_j}\bra{E_i, E_j, \De_{\Omega}} 
\ee 
Let us make an important observation here. In terms of continuous $E$, the vertices will be Hermitian, and the propagator will be unitary (given an appropriate inner product). Note that there is a bit of arbitrariness of dividing the answer into matter line propagator pieces and vertex pieces, since one could absorb part of the propagators into the vertices. But once one replaces $E$ by the discrete set, it can change what is unitary. This doesn't affect operators that are real in the $E$ basis here, but it would affect general operators. Indeed, being real in $E$ basis is likely related to being time reflection-invariant (at least in the AdS case)! 

The last ingredient in the matrix integral is the matter propagator $g_{\De_\Omega}(E_i, E_j)$ which can be thought of as the inner product between states 
\be \label{norm_Hspace}
\langle E_i, E_j, \De_{\Omega'}\ket{E_k, E_l, \De_{\Omega}}= g_{\De_{\Omega}}(E_i, E_j)\de_{ik}\de_{jl}\de(\De_{\Omega}-\De_{\Omega'}). 
\ee 
With these ingredients, we can interpret the integrand in the numerator of \eqref{eq:precon_obs_local} as the expectation value of the operator in a state created by projection. The integrand in the denominator has a similar interpretation, with the operator $\tilde{\mathbf{F}}$ replaced by the identity operator. Moreover if we recall the simplification that occurred due to the identity (around \eqref{eq:identity}), we can see that the denominator of \eqref{eq:precon_obs_local} (or the integrand of the path integral to be precise) is just the norm of the projected state.
Thus in a given instantiation of the ensemble, which fixes the set $\{|E_i,E_j \rangle\}$, \eqref{eq:precon_obs_local} has the following expression:
\begin{align}
    \scalebox{0.8}{$\displaystyle \langle \Psi^n \rangle $} &= \scalebox{0.8}{$\displaystyle \frac{ \int d\Delta_{\Omega} \, d\Delta_{\Omega'} \mathrm{Tr} \, \tilde{\mathrm{\textbf{P}}}^*_{\phi_1,\Omega'} (H, M_{\Psi}) e^{i T \Delta_{\Omega'}}  \, \tilde{\mathrm{\textbf{F}}}_{n}^{\Omega' \Omega} (H,M_{\Psi}) \, e^{-i T \Delta_{\Omega}} \tilde{\mathrm{\textbf{P}}}_{\phi_1,\Omega} (H, M_{\Psi})}{\int d\Delta_{\Omega} d\Delta_{\Omega'} \, \mathrm{Tr} \, \tilde{\mathrm{\textbf{P}}}^*_{\phi_1,\Omega} (H, M_{\Psi}) \, \mathbbm{1}^{\Omega' \Omega}(H,M_{\Psi}) \tilde{\mathrm{\textbf{P}}}_{\phi_1,\Omega} (H, M_{\Psi})} $} \\
    &= \scalebox{0.75}{$\displaystyle \frac{\int d\Delta_{\Omega} \, d\Delta_{\Omega'} \,  \sum_{i,j}\mathrm{\textbf{P}}^*_{\phi_1,\Omega'} (H, M_{\Psi})_{ij} \, g_{\Delta_{\Omega'}} (E_i,E_j) \, e^{i T \Delta_{\Omega'}} \, \tilde{\mathrm{\textbf{F}}}_{n}^{\Omega' \Omega} (H,M_{\Psi})_{ij,ij} \, e^{-i T \Delta_{\Omega}} \, g_{\Delta_\Omega} (E_i,E_j) \, \mathrm{\textbf{P}}_{\phi_1,\Omega} (H, M_{\Psi})_{ij}}{\int d\Delta_{\Omega} \, \sum_{i,j} \mathrm{\textbf{P}}^*_{\phi_1,\Omega} (H, M_{\Psi})_{ij}  g_{\Delta_{\Omega}}(E_i,E_j) \, \mathrm{\textbf{P}}_{\phi_1,\Omega} (H, M_{\Psi})_{ij}} $} \label{hilbert_conditioning}
\end{align}
where the trace is being taken over the fixed matrix energies. We can read this single trace from top to bottom (in diagrams such as \eqref{index_labels} and \eqref{eqfig:POP_1}) as an expectation value in a doubled Hilbert space with a fixed record parameter factor $|E_i,E_j \rangle \otimes| \Delta_\Omega\rangle$. Note that the $|\Delta_\Omega \rangle$ factor is appearing because we are talking about ideal clocks for this abstract conditioned observer, where we fix the time parameter, so its weight has to be integrated over.

Schematically we write 
\be \label{exp_value_exact}
\eqref{hilbert_conditioning} = \frac{\bra{P_{\phi_1}}F_n \ket{P_{\phi_1}}}{\langle P_{\phi_1} | \mathbbm{1} | P_{\phi_1} \rangle } \, ,
\ee 
which has the form of a conditioned expectation value in quantum mechanics. The state $|P_{\phi_1}\rangle$ is a state in the doubled Hilbert space $\{ |E_i , E_j \rangle \}$ of size $e^{S_0} \times e^{S_0}$, tensored with the record factor which is not in a fixed state.  

Doing this computation in the disorder averaged theory does not have a Hilbert space interpretation of a conditioned observable. Rather, they give a disorder average of the above. 
Of course, we can fix a different member of the matrix ensemble, in which case \eqref{exp_value_exact} will give a different answer. In general, we expect the different instatiations to give answers that differ by $e^{-S_0}$. Our view of this result is that this is a fundamental issue -- if we had the correct theory (i.e. correct instantiation), it would have the correct answer computed by \eqref{exp_value_exact}. We don't expect that we should be in a situation where we sample multiple times from the ensemble. Instead, in our framework, we are asking about the properties of the exact answer.

This form of conditioned observables was also considered in \cite{Nomura:2026igt, Zhao:2026mpl}. Note that the inner product \eqref{norm_Hspace} justifies the choice of identity we made in \eqref{eq:identity}; moreover, we now understand that the vaguely defined ``JT plus matter" Hilbert space in that section is precisely the doubled Hilbert space. 

Given the Hilbert space interpretation of the fixed instantiation expectation value, we need to address two important questions next: 
\begin{enumerate}
    \item What is its relation with the semiclassical Hilbert space of JT gravity with matter, with an observer included? 
    \item To what extent are the properties of the Hilbert space interpretation protected once we do the path integral (or the matrix integral in this case)? What about in the single instantiation theory?  
\end{enumerate}
We will answer both of these questions below.

\subsubsection*{Relation to semiclassical gravity} \label{semiclassical_gravity}
The Hilbert space we used in the previous section is spanned by states with two `energy' labels and a record mass, and the matter matrices act as nontrivial operators on these states, see e.g. \eqref{obs_Hspace}. But if we were unaware of the matrix model formulation of the problem, the Hilbert space we would naively assign to the quantization of JT gravity with matter in the presence of a marked point (an observer) would be quite different. Following the discussion of Section \ref{JT_matter_CQ}, the states given by canonical quantization are the same as in JT gravity plus matter (see fig. \eqref{jt_matter_basis}) with a special marked point among the energies -- we can call it the record marked point $\Omega$:
\begin{align}\label{jt_matter_basis}
    \vcenter{\hbox{\includegraphics[scale=0.3]{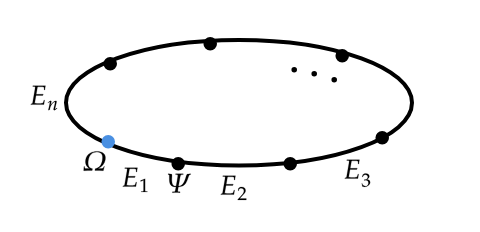}}}
\end{align}
So the states are characterised by lengths, or energies (related by the same integral transforms in \eqref{basis_change})
\be \label{matter_CQ_Hspace}
\{\ket{E_1, \dots , E_n}\}, \ E_i \in \mb{R}^+
\ee 
but without the cyclic permutation redundancy (since the special marked point gives a natural cyclic ordering to the energies). The total Hilbert space would then be the Fock space of states with one record marked point $\Omega$ and multiple matter insertions ($n$ in this example), ranging in value from zero to infinity. 

The inner product of the states also follows the discussion in section \ref{JT_matter_CQ}, where the inner product gets contribution from different `chord' diagrams, 
\be \label{eq:sc_pdt_1}
\begin{split}
    \langle E_1, \dots E_m \ket{E_1',\dots E_n'} &= \de_{mn}\times \Bigg( \  \vcenter{\hbox{\includegraphics[scale=0.5]{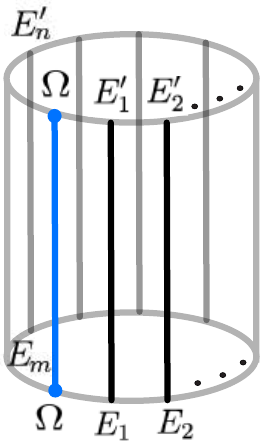}}} \ + \ \vcenter{\hbox{\includegraphics[scale=0.5]{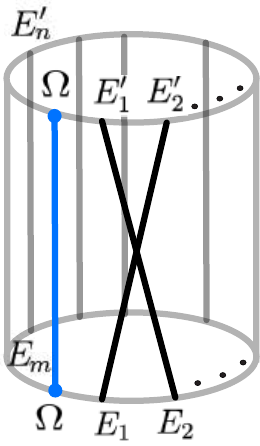}}} \ + \dots \Bigg),
\end{split}
\ee 
where the individual diagrams have similar expressions as in section \ref{JT_matter_CQ}.

Now the following question arises: How is the semiclassical Hilbert space \eqref{matter_CQ_Hspace} related to the doubled Hilbert space of section \ref{sec_local_obs}? We expect that the leading order (in $e^{S_0}$) answer to any question obtained by the double Hilbert space calculation is the same as the answer obtained by the semiclassical method. This is motivated by the equivalence of the chord diagram method of \cite{Berkooz:2018jqr} and the matrix model of \cite{Jafferis:2022wez}\footnote{In making this claim, we assume that the chord rules generalize to topologies beyond the disk. While we have not found any rigorous check of this in the literature beyond the disk and cylinder, the local nature of the derivation motivates us to believe that it is true. }. 
Explicitly, the mapping is given by
\begin{align}
    &\int dE_1 \dots dE_{n+1} \, \psi (E_1, \dots , E_{n+1}) |E_1, \dots , E_{n+1}; \Delta_{\Omega} \rangle^{\mathrm{CQ} \, \mathrm{ext.}} \\
    &\longrightarrow \sum_{i_1, \dots i_{n+1}} \frac{\psi(E_{i_1},\dots, E_{i_{n+1}})}{\sqrt{\rho(E_{i_1})} \rho(E_{i_2}) \dots \rho(E_{i_n}) \sqrt{\rho(E_{i_{n+1}})}} O_{i_1 i_2} O_{i_2 i_3} \dots O_{i_{n-1} i_n} O_{i_n i_{n+1}} \,,
\end{align}
where $\mathrm{CQ} \, \mathrm{ext.}$ means the Hilbert space from canonical quantization extended to include the record factor with its parameter $\Delta_{\Omega}$; $\rho(E)$ is the disk density, and $O$ are the operators in the effective Hilbert space of our proposal.

In a single instantiation, the $E_i$'s are all fixed and so $\psi$ is just a number. The matrix elements of matter operators $O_{ij}$ are also fixed numbers.

Therefore, a conditioned observable such as \eqref{exp_value_exact} in the single instantiation theory will differ from the semiclassical ($sc$) value in the following way:
\be 
\begin{split}
    \frac{\langle P F P \rangle_{exact}}{\langle P \mathds{1} P \rangle_{exact} } &= \frac{\langle P F P \rangle_{sc} + \mathcal{O}(e^{-S_0})}{\langle P \mathds{1} P \rangle_{sc} + \mathcal{O}(e^{-S_0}) }\\
    &= \frac{\langle P F P \rangle_{sc}}{\langle P \mathds{1} P \rangle_{sc} } + \mathcal{O}(e^{-S_0}).
\end{split}
\ee 
Note that the subleading corrections are captured by precisely the higher topology calculations. This tells us that any quantization procedure will only give us the correct answer approximately. Alternatively we could say that in the single instantiation theory, there are corrections from half wormhole-like objects \cite{Saad:2021rcu, Mukhametzhanov:2021nea, Peng:2022pfa,Garcia-Garcia:2021squ,Blommaert:2021fob}, whose contribution can be related to the subleading higher topology contribution of the ensemble averaged theory.

\section{Relation to prior work on observer Hilbert space}\label{prior_work}

There has been a lot of recent research \cite{Harlow:2025pvj,Abdalla:2025gzn, Chandrasekaran:2022cip,Witten:2023qsv,Zhao:2026mpl,Nomura:2026igt,Abdalla:2026mxn,Blommaert:2025bgd,Nomura:2025whc,Ivo:2024ill,DeVuyst:2024khu,Wei:2025guh,Kudler-Flam:2025cki,Liu:2025cml} on the nonperturbative one dimensionality of the closed universe Hilbert space, and how inclusion of an observer can save the physics from being trivial. In this section we will review the two approaches of \cite{Abdalla:2025gzn} (AAIL) and in \cite{Harlow:2025pvj} (HUZ), and explain how our work fits into that discussion. In particular, we will show that AAIL is essentially a special case of our formalism, although some interpretations differ.

We will try to keep the notation as close as possible to the pre-existing literature to make it easier for the readers already familiar with the topic.

The setting we are working in is the UV complete toy model given by a single instantiation of the JT gravity + matter matrix ensemble. This means we fix both the JT Hamiltonian $H$ and the matter matrix $M_\Psi$.
Moreover, to draw parallels with \cite{Abdalla:2025gzn, Harlow:2025pvj}, let's include $K$ noninteracting species of matter coupled to JT gravity via the mechanism described in \cite{Jafferis:2022wez}. For simplicity of notation, we denote the corresponding matrices as $M_i$. In the fixed instantiation theory, we therefore fix the eigenvalues $E_a$ of $H$ and the matrix elements $M_{i,ab}$.

Let us recap our discussion in section \ref{subsec_1D} how the one-dimensionality arises in this setting. For simplicity, we focus on states with single matter insertion (following the other authors). We can represent these states in the JT matrix integral as\footnote{We can choose any other function $\psi(H)$ instead of $e^{-\b H}$, the argument doesn't depend on it.}: 
\be \label{mapMatter}
\ket{i, \b} \longrightarrow \text{Tr}\left( e^{-\beta H} M_i \right) \, .
\ee 
Since we have fixed the matrices $H, M_i$, the state $|i \rangle \in \mathcal{H}_{m}$ becomes a number, i.e. an element of a one dimensional Hilbert space. As a result the inner product between two states is factorized 
\be 
\langle i, \b_1  \ket{ j, \b_2} = \text{Tr}\left(e^{-\beta_1 H} M^*_i \right)\text{Tr}\left( e^{-\beta_2 H} M_j\right).
\ee 
Hence, the Hilbert space of the matter system is one-dimensional: 
\be 
\ket{ i,\b} = \text{Tr}\left( e^{-\b H} M_i \right) \ket{1} \ ; \ \quad \mc{H}_m = \{ \text{span} \ket{1} \}.
\ee 
This is equivalent to, e.g. the argument in \cite{Abdalla:2025gzn, Harlow:2025pvj} about the inner product (Gram) matrix having rank equal to one \cite{Penington:2019kki}.

In the analysis below, we will rephrase the existing proposals in terms of the matrix model formalism. We will highlight that the ways of introducing the observer in the two cases is different, in particular resulting in different dimensionality of the extended Hilbert space. Some of these distinctions were also discussed in \cite{Akers:2025ahe}. Moreover we will see that one of the approaches is very much related to how we have modeled the record in section \ref{subsec_localized_obs}.

\subsection{AAIL Approach}
First, let's look at the AAIL formalism \cite{Abdalla:2025gzn}, in the toy theory defined by having an observer inserted in a single instantiation of JT + matter matrix ensemble. In their approach, the observer $\Omega$ is treated differently than ordinary matter fields $\Psi_i$. In particular, we are supposed to ensure that in the path integral, nonzero contribution comes from only those configurations where ``the observer stays in their own universe", and their worldline has a directionality, i.e. they have a direction of time. This is equivalent to excluding the disconnected contributions in the inner product calculation\footnote{ The authors of \cite{Abdalla:2025gzn} have given a detailed prescription on how to ensure this in the path integral which we will not repeat here.}. Furthermore, they allow the observer to have multiple internal states $\ket{\a} \in {\mc{H}}_{Ob}, \ \text{dim}({\mc{H}}_{Ob})= e^{S_{Ob}}$. 
Note that in order to demand continuity of the observer line, AAIL modify the path integral rule. On the other hand, our approach takes a different interpretation: we regard the connection of measurements by a worldline as an optional feature of a conditioning question. 

To translate the AAIL prescription to the matrix model language, we associate a (complex) random matrix $M^\Omega_\a$ to each state $\ket{\a}$ in $\mc{H}_{Ob}$. We remind the reader about our discussion at the end of section \ref{subsec_localized_obs}, that even in the single instantiation theory we don't fix the observer matrix $M^\Omega_\a$. Instead, we fix $H, M$ and draw $M^\Omega_\a$ from a Gaussian ensemble -- this ensures that observer lines don't intersect, which is physically sensible. In that sense, an observer in the AAIL prescription is a special species of matter governed by a purely Gaussian potential, which is what we expected from our record\footnote{Indeed, this directly encodes the idea that one has an idealized observer that never self-intersects. This is the same logic as our approach.}. Finally, AAIL enforce the rule that every state has only one observer, which is also what we in our analysis.\footnote{Creating a consistent description with multiple observers amounts to conditioning on the presence of several worldlines coming together. We leave detailed analysis of this to future work.} 

We can represent a state with the observer in this setup as 
\be 
\ket{i,\a} = \text{Tr}\left(e^{-\b H}M_iM^\Omega_\a \right) \, ; \ \bra{j,\a} = \text{Tr} \left(M^{\Omega\dagger}_\a M_je^{-\b H} \right),
\ee 
where $\beta$ is the renormalized asymptotic boundary length of a euclidean state preparation of a closed universe configuration containing the observer and a matter particle. Taking $M^\Omega_\a$ to be complex in the above ensures that the observer has a direction of time.

Let's see how this modified rule affects the size of the Hilbert space. Let us compute the inner product  
\be \label{AAILsize}
\begin{split}
    \langle j, \a \ket{i, \a} &= \int dM^\Omega_\a e^{-\half \text{Tr}\left(M^\Omega_\a \mc{G_\a}^{-1} M_\a^{\Omega \dagger}\right)} \text{Tr}\left(e^{-\b H}M_iM^\Omega_\a\right) \text{Tr}\left(M^{\Omega\dagger}_\a M_j e^{-\b H}\right)\\
&\sim \text{Tr} \left(M_je^{-\b H}\mc{G_\a}e^{-\b H}M_i \right),
\end{split}
\ee 
where we have denoted the propagator of the $M^\Omega_\a$ matrix to be $\mc{G}_\a$. For the record, $\mc{G}_\a$ was given by \eqref{eq:matter_prop}. 

The first thing to note here is the states of \cite{Abdalla:2025gzn} are defined as closed loops, not a line segment as in our model. 

Additionally, we see that the inner product between the states $i$ and $j$ is equivalent to the trace inner product between vectors represented by matrices $e^{-\b H}M_i$ and $e^{-\b H}M_j$.\footnote{The trace inner product is a natural inner product on the vector space of matrices. In particular, the inner product between two complex matrices $A$ and $B$ is given by $\langle A, B\rangle = \Tr(A^{\dagger}B)$.} Therefore the effective size of the Hilbert space is the dimension of the space of Hermitian matrices of size $e^{S_0} \times e^{S_0}$, i.e. $\sim e^{2S_0}$. Since the observer can have different states $\ket{\a}$ as well, the total size of the Hilbert space is $\text{dim}(\mc{H}_{Ob})\times e^{2S_0} = e^{S_{Ob}}\times e^{2S_0}$.
Another equivalent way to see this effect is the following. The effect of allowing the observer matrix to be random is that now the states are effectively represented as an object with hanging matrix indices in the following way: 
\be 
\ket{i,\a} = \text{Tr}(e^{-\b H}M_i O_\a) \to (e^{-\b H}M_i)_{ab}, \ \ a, b \in \{1, \dots e^{S_0}\},
\ee 
i.e. states are not represented by numbers anymore, rather they are represented as vectors of the vector space of (complex) matrices, and their inner product is computed by the trace inner product. Hence the dimension of the Hilbert space (after fixing the state of the observer $\ket{\a}$) is the dimension of the vector space of the Hermitian matrices, i.e. $\sim e^{2S_0} (\times{e^{S_{Ob}}})$. This is also the answer obtained by the authors of \cite{Abdalla:2025gzn}. So we establish that the rules we have set up for the record (and more generally for conditioned observables) agrees with the size of the physical Hilbert space found in \cite{Abdalla:2025gzn}.

Yet another simple way to see the size of the Hilbert space is to consider the second moment of the inner product: 
\be 
\begin{split}
    \langle \psi_j\ket{\psi_i}_\a\langle\psi_i\ket{\psi_j}_\a &= \int dO_\a e^{-\half \text{Tr}(O^2_\a)} \text{Tr}(e^{-\b H}M_iO_\a) \text{Tr}(O^{\dagger}_\a M_j e^{-\b H}) \\
    &\qquad \times \int dO_\a e^{-\half \text{Tr}(O^2_\a)} \text{Tr}(e^{-\b H}M_jO_\a) \text{Tr}(O^{\dagger}_\a M_i e^{-\b H})\\
    &= \text{Tr}(M_je^{-2\b H}M_i)\text{Tr}(M_ie^{-2\b H}M_j)\\
    &\neq \int dO_\a e^{-\half \text{Tr}(O^2_\a)}\text{Tr}(e^{-\b H}M_iO_\a)\text{Tr}(O^{\dagger}_\a M_j e^{-\b H}) \\ &\qquad \qquad \times \text{Tr}(e^{-\b H}M_jO_\a)\text{Tr}(O^{\dagger}_\a M_i e^{-\b H}),
\end{split}
\ee 
So the Gram matrix defined this way has nontrivial higher order moments, in contrast with the usual closed universe Hilbert space Gram matrix discussed in \cite{Usatyuk:2024isz,Harlow:2025pvj}. The interpretation of this result is that each inner product contains an individual observer, so there are different integrals over each of the distinct observer matrices.  

Now that we have outlined the AAIL approach, let us highlight the way our models differs. The observer in AAIL is eternal and indestructible, whereas our record/observer is initialized at a point and lives along a finite worldline. Moreover, the interpretations of the two formalisms are distinct: in our approach, we define an idealized observable and compute its expectation value in the theory; in AAIL, the definition of observables is part of how the theory is defined. 
Indeed, this is the reason that in our formulation, asking questions such as, ``can there be other observer lines", are meaningless because that is not the question being asked by our definition of the observable.

\subsection{HUZ Approach} 
One of the first approaches to analyzing observers making measurements in closed universes was proposed in HUZ \cite{Harlow:2025pvj}. The observer is modeled slightly differently than in AAIL and in our formalism. In the HUZ approach, the observer is just another matter field species, but they have a preferred set of pointer states, and there exists a quantum to classical channel that `keeps their experience classical'. This means the density matrix of the observer is approximately diagonal in the pointer basis, with the off-diagonal entries suppressed by $e^{S_{Ob}}$. They gave an equivalent way to describe this, which is useful in comparing to our formalism, by taking the observer $\Omega$ to be entangled to an external reference system with an identical Hilbert space $\mc{H}_R$. 

Our goal is to explain how to use the matrix model translation to compute inner products between states in $\mathcal{H}_{Ob} \otimes \mathcal{H}_m$ in the HUZ framework, given that we have access to states in $\mathcal{H}_{Ob} \otimes \mathcal{H}_R$ (which we prepare) and states in $\mathcal{H}_m$ (which is described by the matrix theory). We should keep in mind that the external reference is completely auxiliary, meaning it does not interact with the other parts of the system. 

Let us take the observer and reference system to be in an entangled state:
\begin{align}
\ket{\chi}= \sum_{\alpha, \alpha'} \chi_{\a \a'} \, \ket{\a ,\a'}\in \mathcal{H}_{Ob}\otimes \mc{H}_R.
\end{align}
The special case of $\chi_{\alpha \alpha'}$ being diagonal is when it is written in the pointer basis. 

Following the discussion in the previous section, we assign a different matrix $M^\Omega_\a$ corresponding to each basis state $\ket{\a}\in \mc{H}_{Ob}$ . Then the state of the entire system $\mathcal{H}_{Ob} \otimes \mathcal{H}_{R} \otimes \mathcal{H}_{m}$ should be represented as (again keeping the $\b$ dependence of the state implicit )
\be 
\ket{\chi, i} \longrightarrow \sum_{\alpha, \alpha'} \chi_{\a\a'} \text{Tr}\left( e^{-\beta H} M_i M^\Omega_\a \right) |1 \rangle \ket{\a'}_{R} \, ,
\ee 
where we have a hanging reference state $\ket{\a '}$ and the state from the 1-dimensional  Hilbert space $|1 \rangle$. We see that the inner product in the presence of the observer is completely dictated by the reference Hilbert space structure, since we are in a single instantiation of the theory and so all the matrices are fixed. That is, 
\be 
\begin{split} \label{HUZsize}
\langle i \ket{j}_{Ob} \equiv \bra{\chi, i} \chi, j \rangle &= \scalebox{0.9}{$\displaystyle \sum_{\alpha, \alpha', \beta, \beta'}\chi^*_{\a\a'}\chi_{\b\b'} \text{Tr}\left(e^{-\beta H} M_i M^\Omega_\a \right)^{\dagger} \text{Tr}\left(e^{-\beta H} M_j M^\Omega_\b\right) \langle{\a'}\ket{\b'} $} \\
&= \sum_{\a, \b}N_{i,\a} N_{j,\b} \sum_{\g}\chi^*_{\a\g}\chi_{\b\g}\\
 &\equiv \sum_{\a, \b}(N_{i,\a}\overrightarrow{\chi}_{\alpha})^*\cdot(N_{j, \b} \overrightarrow{\chi}_{\beta}) \,,
\end{split}
\ee 
where $N_{i\a} = \Tr(e^{-\b H}M_i M^{\Omega}_\a)$. We used the orthonormality of the reference states $\ket{\a'}$ to write the inner product in the observer Hilbert space in terms of an inner product between the vectors $\overrightarrow{\chi}_{\alpha} = \{\chi_{\a 1}, \dots , \chi_{\a \a'}, \dots , \chi_{\a d} \}$ in the reference Hilbert space, where $d= e^{S_{Ob}}$. We see that in the presence of an observer, the effective dimension of the Hilbert space is $\text{dim}(\mc{H}_R) = e^{S_{Ob}}$.

Some comments are in order. In this approach, the observer is not represented as a matrix that needs to be integrated over. Rather, it is the reference system, or the pointer states of the observer, that produces a nontrivial inner product. Additionally, in the ensemble averaged theory, treating the observer as a matter field means we should include its interaction vertices, which implies the possibility of the observer intersecting itself. 

The spirit of HUZ is to take the observer to be a physical object of the theory, rather than an abstract insertion. In our formalism, we can also consider a physical record, to which the abstract one we focused on in this paper is an approximation. However, in such a treatment, we would not have an external reference system, as we explain in the discussion section \ref{discussion}.
 
Another difference between HUZ and our approach can be seen in the effect of factorized contributions. In HUZ, factorized contributions (i.e. the ones that led to a one-dimensional Hilbert space) are not explicitly excluded, rather they appear at a subleading order of $e^{S_{Ob}}$. In particular, the prescription allows the possibility of the record disintegrating after the conditioning and reappearing before measurement, although this is weighted by $e^{-S_{Ob}}$ compared to the scenario where the record exists. But this would lead to a problem, if the two processes (i.e. the record existing and not existing between the conditioning and the measurement) differ in their topology. We can find examples where the `disintegrated' observer scenario is accompanied with a disconnected geometry, so the relative weight between the two possibilities is actually $e^{S_0 - S_{Ob}}$. And in any realistic theory we expect $S_0 \equiv S_{\text{dS}} \gg S_{Ob}$. So the disconnected contribution will always dominate, unless we explicitly ban disconnected geometries to contribute in the path integral. 
As mentioned previously, in our formalism, connection of measurements by a worldline is an optional feature which can be implemented if the conditioning question demands it. In the case that it is, connectivity is enforced by matrix contractions in the observable algebra. As a result, the effective Hilbert space size differs between HUZ and our model.

\section{Discussion}\label{discussion}
In this work, we have developed a formalism to compute observables in a closed universe, in particular the big-bang big-crunch cosmology of AdS JT gravity. We have discussed a notion of `projected' localized observables that are gauge invariant and explained the challenges with the naive expectation value of such observables in the gravitational path integral. We have established that the meaningful quantities computable from the gravitational path integral are conditioned expectation values. The inclusion of a record (or an observer) is a natural way to describe sequential abstract conditioning processes.  We showed how computing expectation values of operators using this formalism gives answers that don't have the aforementioned problems, and agrees with classical answers in the appropriate limit. We  discussed the analogous steps for a kind of `full-slice' observables in parallel. We give a precise dictionary of this conditioned expectation value in the matrix model language of JT gravity, and work out an example of measuring the dilaton expectation value given two previous conditionings on the dilaton value itself. We showed how the complicated looking matrix model expression produces the classical answer under appropriate assumptions. We also explained how the pieces of the matrix integral expression have the interpretation of doing the gravitational path integral in a chunk of spacetime. This shows that the matrix model rules for JT gravity with matter \cite{Saad:2019lba, Jafferis:2022wez} that were originally obtained for spacetimes with boundaries, works equally well for compact geometries. While this is expected to some extent, given the local nature of the rules, it was reassuring to verify this with a calculation. We also explain how the matrix model expressions give a Hilbert space quantum mechanics structure to the observables, but that fails to hold once we include the sum over topologies. 

Let us make some comments about the interpretation and some conceptual implications of the results in this paper. The first thing we want to emphasize is that the starting state is \textit{not} a choice. Instead, it is determined by the theory, the logic of the no-boundary path integral and the first conditioning (which is when the record is born) -- we might call this the measurement protocol. 

The second thing we want to explain is how to extend the abstract record discussion in this paper to physical records that couple directly to the fields. This would involve a term in the action $S$ of the form
\begin{align}
    \int d^2 x \sqrt{-g(x)} R(x) P_{\phi_*}(\phi) \in S 
\end{align} 
where $R(x)$ is the record field. Conditioned observables will then schematically look like
\begin{align}
\frac{ \langle \, \vcenter{\hbox{\includegraphics[scale=0.5]{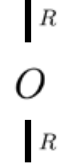}}} \, \rangle }{ \langle \, \, \, \vcenter{\hbox{\includegraphics[scale=0.5]{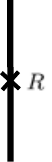}}} \rangle } = \frac{\langle \, \vcenter{\hbox{\includegraphics[scale=0.5]{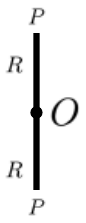}}} + \, \vcenter{\hbox{\includegraphics[scale=0.5]{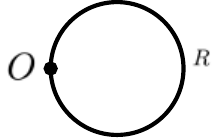}}} \rangle}{ \langle \, \, \vcenter{\hbox{\includegraphics[scale=0.5]{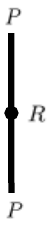}}} + \,  \vcenter{\hbox{\includegraphics[scale=0.5]{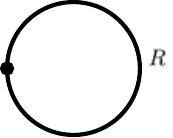}}} \rangle }
\end{align}
There are then two contributions in competition: the pair production (the loop) and the $OR$ vertex.  The observable is being conditioned on the existence of the record $R$, which can also arise in one of two mechanisms. However, note that they are both on the sphere topology, so they will not give any competing factors of $e^{S_{dS}}$.

Another point we want to highlight is that mutually exclusive conditionings don't result in orthogonal states, since the Hilbert space is not large enough. This is reflected in the fact that ``projectors don't square to themselves":
\begin{align}
    \langle P_{\phi_*} | P_{\phi_*'} \rangle \neq 0 \,, \quad \phi_* \neq \phi_*'.
\end{align}
Nevertheless, the map is still normalized since it is linear in the observable, so the normalization is the same expression with the identity inserted. Hence, probabilities add up to 1 exactly. Indeed, it is clear that for full-slice observables, the leading correction to $P^2=P$ is a bra-ket wormhole \cite{Chen:2020tes, Anous:2020lka,Fumagalli:2024msi} and is of order $e^{-S_0}$. Similarly, in our localized conditioned observables discussion, we find a correction of the same order.

A possible interpretation of this is that we have a theory without (a choice of) states, and the fundamental object is the algebraic structure of the conditioned observables. This gives a quantitative meaning to intrinsic uncertainty: repeating an ideal measurement in a closed universe need not return the same answer:
\begin{align}
    \text{prob}(a|a) = \frac{\langle \psi | P_a P_a P_a | \psi \rangle}{\langle \psi | P_a P_a | \psi \rangle } = 1- \mathcal{O}(e^{-S_0})
\end{align}

This is very suggestive given a basic feature of quantum theory -- there are two distinct physical operations on observables which underlie the algebraic structure of quantum mechanics \cite{Kapustin:2013yda}. One is the Lie bracket, which arises from acting in succession:
\begin{align}
    [A,B]_{\text{Lie}} = \frac{1}{i\hbar} (AB-BA).
\end{align}
The other is the Jordan product, coming from measuring the square of a quantity: 
\begin{align}
    A \circ B = \frac12 (AB+BA).
\end{align}
In ordinary quantum mechanics, the Jordan product and the Lie bracket combine to give the associative matrix product in the following way:
\begin{align}
    AB = A \circ B + \frac{i\hbar}{2} [A,B]_{\text{Lie}}.
\end{align}
For us, successive measurements are still ordered along the record, but the Jordan product appears to be modified: the translation of the square of a measured quantity is not the square of its translation. It is in this spirit that one might interpret the correction of order $e^{-S_0}$ as a novel type of intrinsic  uncertainty.

\paragraph{Future directions}
Let us now discuss some future applications of the work described in this paper, and what the formalism established here offers us.
As mentioned in the main text, one important followup we are working on is to determine what happens when we consider de Sitter JT gravity including matter fields $\Psi$ with $m^2 L^2 >1/4$. We think there shouldn't be any conceptual difference there, but the putative matrix model description will be different. Different kinds of boundary conditions for the matter field suggests that the dual matrix $M_\Psi$ might not be Hermitian anymore. This suggests two different kinds of chord rules \cite{Berkooz:2018jqr} in the bulk  when the boundary insertions are $\Psi, \Psi^*$ and $\Psi,\Psi$. 

Another technical extension we want to explore is to see what happens if one projects onto values of matter fields instead of values of the dilaton. Since the dilaton acts quite differently from a usual scalar field, we expect some of the details to be different, and this would have more similarity with the higher dimensional cases. In particular, the issue of large backreaction and the need to include a record was very clear when we projected on the dilaton, but we suspect this would be more subtle for matter fields.

The computational power of the machinery we have developed gives a precise way to tackle the puzzle about anti-scrambling in de Sitter, which was recently explored in \cite{Cui:2026bcd,Harlow:2026pwe,Chen:2026boh,Milekhin:2026tbi}. We can compute two-point functions and out-of-time-ordered (OTOC) four-point correlators using the formalism we have outlined here and check explicitly whether and how positivity is violated in a situation where we have precise Hilbert space trace expressions for the answers. This would shed light on whether this violation is an indication of non-unitarity of the quantum theory in the MM dual. 

Another interesting direction to explore is to extend the constructions in this paper to higher dimensions. The reason for choosing JT gravity with matter as our toy model is that it has an exact path integral prescription in terms of the matrix integral. Similar descriptions in higher dimensions do exist, for instance putative 3d gravity ensembles \cite{Cotler:2020ugk,Belin:2020hea,Chandra:2022bqq,Maloney:2007ud,Jafferis:2024jkb, Jafferis:2025yxt} which can be used as the dual description. $\mathrm{AdS}_3$ gravity also has closed universe cosmologies, which can be obtained by analytically continuing the Maldacena-Maoz \cite{Maldacena:2004rf} type wormholes. We will need to extend the path integral description to include matter fields to $\mathrm{AdS}_3$ gravity, which has seen some recent progress, see \cite{Castro:2023bvo, Haupfear:2025grb, Bourne:2025azc, Bourne:2026jbx}.

One can also ask about the implications of our findings for string theory.
Does the full string field theory path integral (which is the UV complete analogue of the GPI) naturally compute conditioned expectation values? It would be interesting to find a tractable example (possibly along the lines of \cite{Anninos:2026eqv}) and tackle these questions.

\section*{Acknowledgments}
We would like to thank Ahmed Abdalla, Jan de Boer, Victor Godet, Daniel Harlow, Victor Ivo, Hong Liu, Juan Maldacena, Douglas Stanford, Diandian Wang, Zixia Wei, Jiuci Xu, Cynthia Yan, Zhenbin Yang, Ying Zhao for meaningful discussions at various stages of this project. We would also like to thank Neeraj Tata for initial collaboration on an earlier stage of the project.

DLJ, LR, and DS were supported in part by the Simons Investigator in Physics Award MP-SIP-0001737 and U.S. Department of Energy grants DE-SC0007870 and DE-SC0021013. 

\paragraph{AI use statement} The authors used the assistance of Claude and of ChatGPT for some verification of calculations and literature review. All derivations were carried out and written up by the authors, who
take full responsibility.

\section*{Appendix}

\appendix

\section{$W(\phi)$ theories of gravity and single trace observables} \label{appA}
Let's see how to find the single trace operators in the matrix model that correspond to functions of dilaton in JT gravity. This is based on \cite{Witten_2020}, where the author considers a modified theory of dilaton gravity \cite{Turiaci:2020fjj, Maxfield:2020ale} with the potential 
\be 
W(\phi) = 2\phi + \eps U(\phi)
\ee 
where $2\phi$ corresponds to pure JT gravity. For small $\eps$, we can approximate the observables, e.g. some partition function in the modified theory as 
\be 
\begin{split}
    Z &= \int Dg \, D\phi \, \exp\Big( -I_{JT} - \frac{S_0}{4\pi} \eps \int d^2\s \sqrt{g} \, U(\phi)\Big)\\
    &\sim \int Dg \, D\phi \, \exp(-I_{JT})\Big(1 - \frac{S_0}{4\pi}\eps\int d^2\s \sqrt{g}\,  U(\phi)\Big) + \mc{O}(\eps^2)\\
    &\sim Z_{JT} - \frac{\eps S_0}{4\pi} \langle U(\phi)\rangle_{JT} + \mc{O}(\eps^2)
\end{split}
\ee 
where the expectation value in the last line is unnormalized. 

In \cite{Witten_2020} they show that the modified density of states in the dual matrix model is given by 
\be 
e^{S_0}\rho(E) = e^{S_0}\rho_0(E) + \eps \, e^{S_0}\frac{e^{2\pi\sqrt{E}} \, U(\sqrt{E}) + e^{-2\pi\sqrt{E}}\, U(-\sqrt{E})}{8\pi\sqrt{E}} + \mc{O}(\eps^2)
\ee 
Now our statement is that the insertion of $U(\phi)$ is equivalent to a single trace insertion $\Tr f_U(H)$ in the matrix integral. Let's see how to extract the function $f_U(H)$ from the above result. Let's see the effect of adding this term in the potential on an observable. Let's say we are computing 
\be 
\begin{split}
    \langle \Tr\, O(H) \rangle &= \int dH \exp\Big(-\Tr \, V(H) - \eps \Tr \,f_U(H)\Big) \, \Tr \, O(H)\\
    &= \langle \Tr \, O(H) \rangle_0 - \eps \langle \Tr \, f_U(H)  \Tr \, O(H) \rangle  + \mc{O}(\eps^2)
\end{split}
\ee 
So the $\mc{O(\eps)}$ correction is given by a two point function. Now we can go to double scaling limit \cite{Brezin:1990rb,Douglas:1989ve,Gross:1989vs}, take $V\equiv V_{SSS}$, and consider $\rho(E)$ as the observable $O$ (and we should note that in the double scaling limit $\Tr(f_U(H))\to \int dE\rho(E)f_U(E)$), so we end up with, at genus zero 
\be
\begin{split} 
\rho^{(0)}(E) &= \rho^{(0)}_{SSS}(E) - \eps \int dE' \langle \rho(E)\rho(E')\rangle^{g=0} f_U(E')\\
&= \rho^{(0)}_{SSS}(E) - \eps \int dE' C(E, E') f_U(E')
\end{split}
\ee
up to $\mc{O}(\eps^2)$ terms. Here $C(E, E')$ is the cylinder two point correlator. Comparing the two expressions we get 
\be 
\begin{split}
&\frac{e^{2\pi\sqrt{E}}U(\sqrt{E}) + e^{-2\pi\sqrt{E}}U(-\sqrt{E})}{8\pi\sqrt{E}} = -\int dE'C(E, E')f_U(E')\\
    \implies& f_U(E') = -\int dE\, C^{-1}(E', E) \frac{e^{2\pi\sqrt{E}} \, U(\sqrt{E}) + e^{-2\pi\sqrt{E}} \, U(-\sqrt{E})}{8\pi\sqrt{E}}
\end{split}
\ee 
where $C^{-1}$ is the functional inverse of $C$, and given by $C^{-1}(E, E') = \log(E-E')$. 

This gives us the desired map between the functions of the dilaton and single trace operators in the matrix model. Essentially, 
\be 
\frac{S_0}{4\pi}O(\phi) \Longleftrightarrow \Tr f_O(H) \, , \ee
such that
\be \label{Witten_dict}
f_O(E') = \int dE\, C^{-1}(E', E) \frac{e^{2\pi\sqrt{E}}O(\sqrt{E}) + e^{-2\pi\sqrt{E}}O(-\sqrt{E})}{8\pi\sqrt{E}} 
\ee
For the second case $O(\phi) = \de(\phi- \phi_*)$ things can be simplified more. We have 
\be 
\begin{split}
    \frac{e^{2\pi\sqrt{E}}\de(\sqrt{E}-\phi_*) + e^{-2\pi\sqrt{E}}\de(\sqrt{E}+\phi_*)}{8\pi\sqrt{E}} &= e^{2\pi\phi_*}\inv{4\pi}\de(E - \phi_*^2)
\end{split}
\ee 
Therefore we have 
\be
\begin{split} 
S_0\de(\phi - \phi_*) \Longleftrightarrow \Tr f_{\phi_*}(H) \text{ such that, } f_{\phi_*}(E)&= e^{2\pi\phi_*}C^{-1}(E, \phi_*^2) \\
&\equiv e^{2\pi\phi_*}\log(E - \phi_*^2)
\end{split}
\ee

\section{Localized observables with matter} \label{appB}
In this section we outline the matrix model operator corresponding to the gauge invariant operator given by the following expression:
\be 
\int d^2\s \sqrt{g} \, \de(\phi(\s)- \phi_*)\Psi^n(\s)
\ee 
In Appendix \ref{appA} we have seen that without matter insertions, the matrix model translation of the expression above is a single trace operator \eqref{Witten_dict}. Following the logic of \cite{Jafferis:2022wez}, the above expression should also translate to a single trace insertion, with $n$ matter matrix $M_\Psi$ insertions. Schematically, this can be drawn as a disk with each double line being a $M_{\Psi}$ insertion: 
\be\label{app_Psi_insert_figs}
\vcenter{\hbox{\includegraphics[height=4cm]{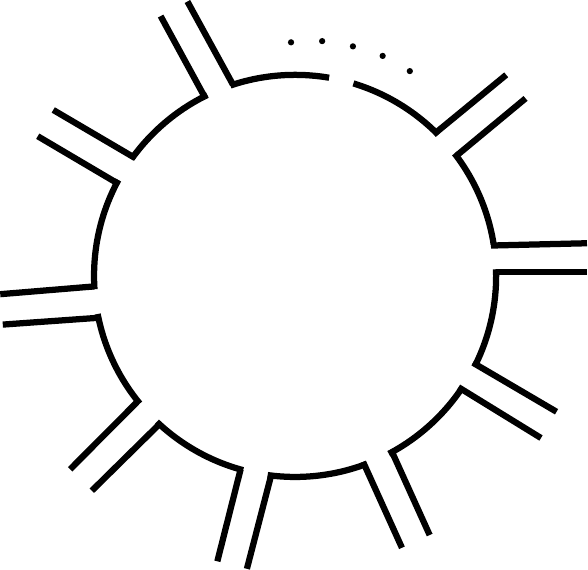}}} \qquad \qquad \qquad  \vcenter{\hbox{\includegraphics[height=4cm]{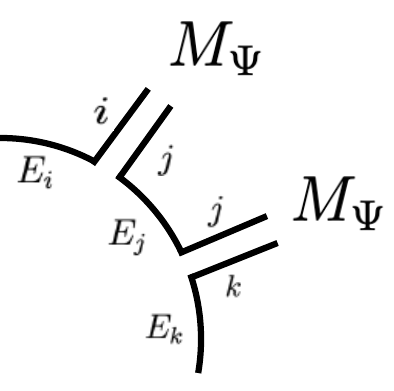}}}
\ee
So it can be written as 
\be \label{conical_matter_1}
\Tr \, F_{\phi_*,n}(H, M_\Psi) \equiv \prod_i\int dE_i \, \rho(E_i) f_{\phi_*}(E_1, \dots, E_n) M_{\Psi,12} M_{\Psi, 23} \dots M_{\Psi, n1}
\ee 
where $M_{\psi, ij}$ denotes the $ij$-th element of the $M_\psi$ matrix. This form is guaranteed by the nature of minimally coupled matter in JT gravity \cite{Jafferis:2022wez} . So our task boils down to obtaining the expression for $f_{\phi_*}(E_1, \dots, E_n)$. 
In order to compute it, let's insert this observable in a disk with $n$ matter insertions on the boundary
\be \label{eq:appA_nmatter}
\vcenter{\hbox{\includegraphics[scale=0.15]{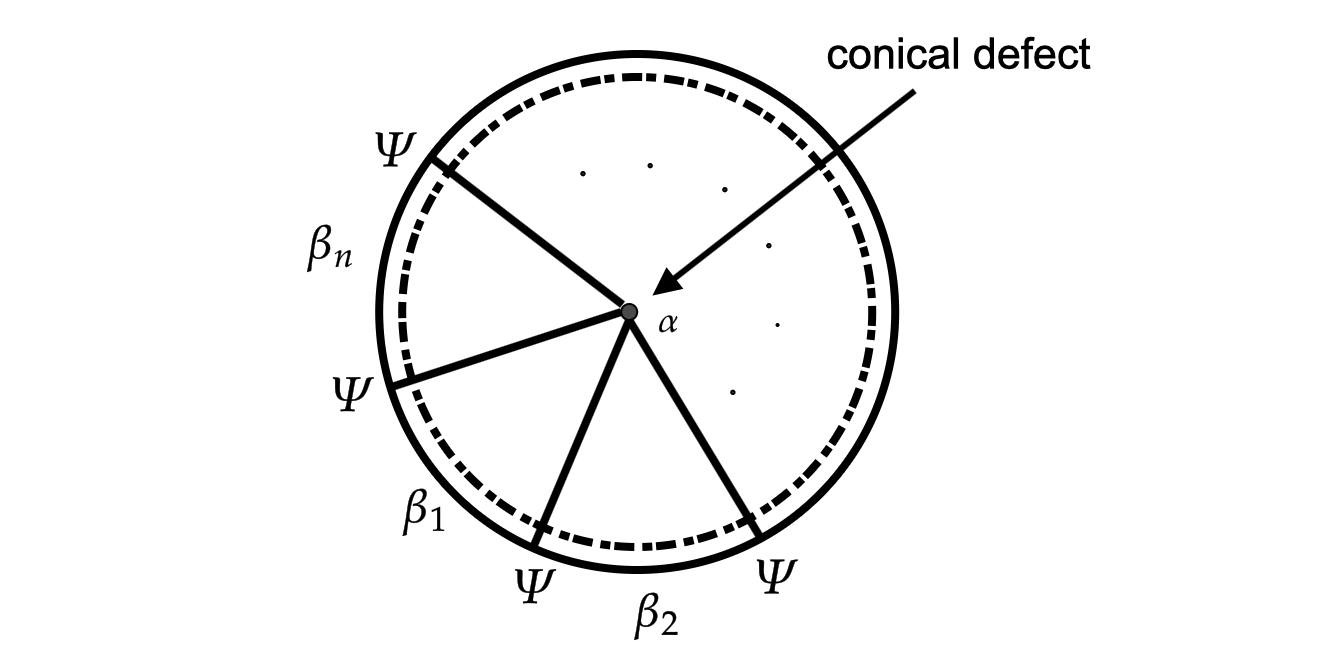}}}  \vcenter{\hbox{ \includegraphics[scale=0.15]{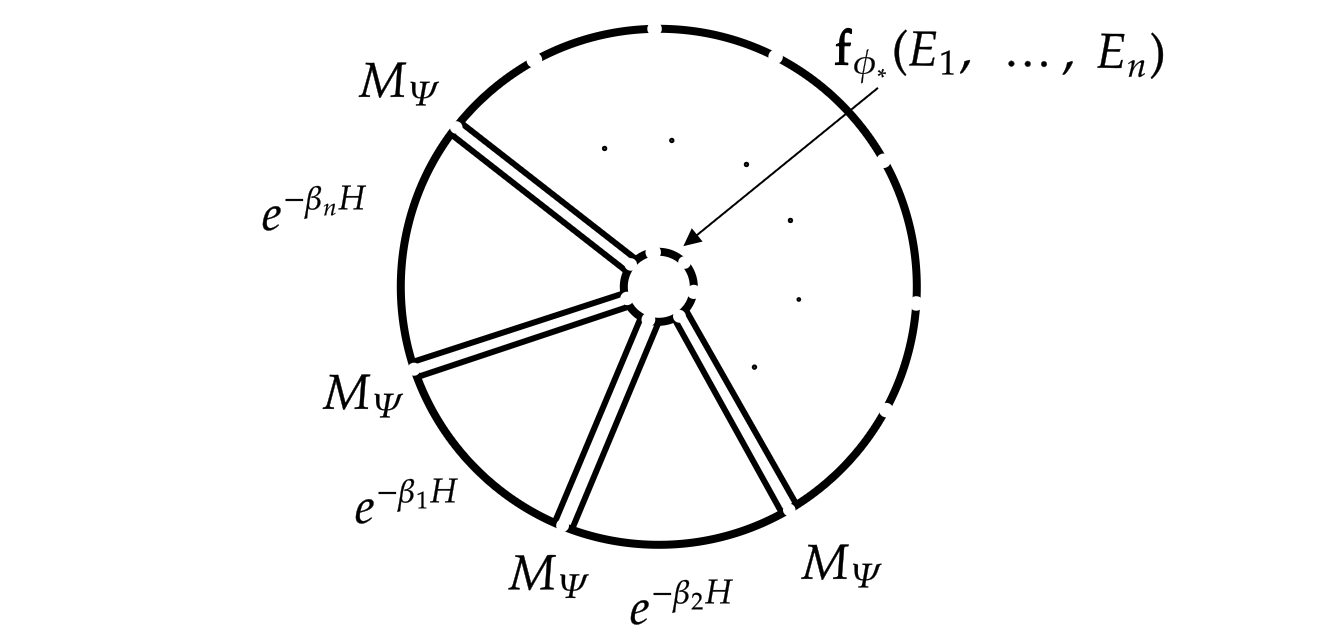}}}
\ee 
In principle, the matter lines are allowed to cross. However, we can focus on the case where they do not cross to make it simpler to extract $f$ as long as we adopt this restriction both in the matrix model and gravity description. 

From the matrix model perspective, we have the (planar) expression (see the right picture of \eqref{eq:appA_nmatter})
\be \label{MMcomp}
 \int \prod_{i=1}^n dE_i \, \rho_0(E_i)e^{-\b_i E_i} g_{\De_\Psi}(E_i, E_{i+1}) \, f_{\phi_*}(E_1, \dots , E_n) 
\ee 
where $g_\De$ is the matter propagator given by \cite{Jafferis:2022wez}
\begin{align}
    g_{\De}(E_i, E_{i+1}) = \frac{\Gamma(\Delta \pm i \sqrt{E_i} \pm i \sqrt{E_{i+1}})}{\Gamma(2\Delta)}.
\end{align}
In \eqref{MMcomp} we set $E_{n+1} \equiv E_1$.
The $(\pm\, A \pm B)$ notation denotes a product of 4 sign combinations, and $\Delta$ is the parameter related to the mass of the matter field.

Now, from the perspective of semiclassical gravity we also focus on the case where matter lines don't cross. We are inserting the following object in the GPI
\begin{align}
    \int d^2 \sigma \sqrt{g} \Psi^n \delta(\phi-\phi_*) = \int d^2\sigma \sqrt{g}\int_{-\infty}^{\infty} d \alpha \, \Psi^n e^{i\alpha(\phi-\phi_*)}
\end{align}
where we rewrote the delta function insertion as an integral over (imaginary) defect angle $\alpha$. 

In this case, the basic building blocks are given by quadrilateral slices: the sides are $\Psi$ worldlines, the tip ends at the puncture of the disk with angle $\alpha$, and the outer arc is the $\beta$ boundary: 
\be
\vcenter{\hbox{\includegraphics[height=4cm]{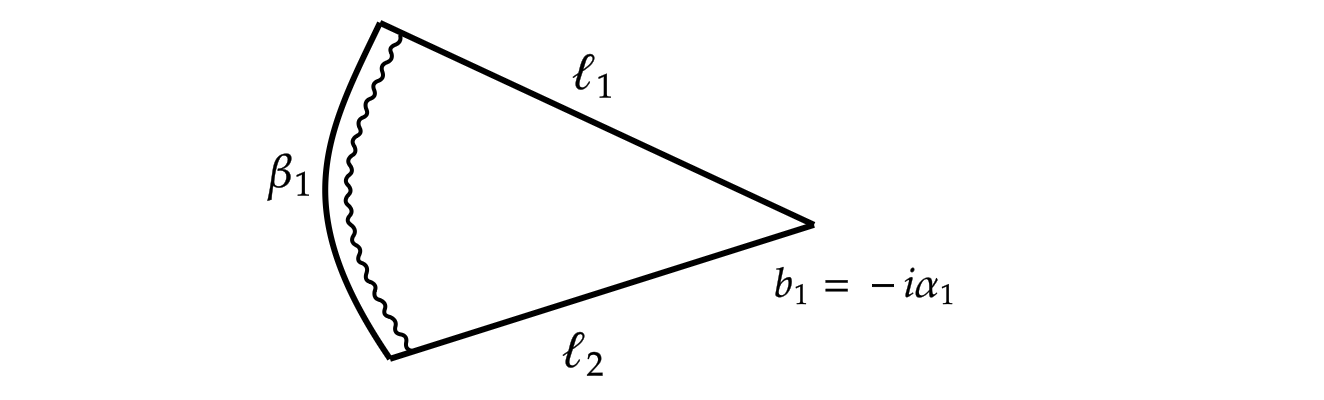}}}
\ee 
It is useful to represent the conical deficit angle $\alpha$ in terms of the geodesic length $b$ basis using the analytic continuation $b(\alpha) \equiv i(2\pi - \alpha)$ \cite{Maxfield:2020ale}.
We can then write down the formula for the quadrilateral \cite{Yang:2018gdb, Jafferis:2022wez}:
\be
\begin{split}
\scalebox{0.85}{$\displaystyle
    g(\beta,b,\ell_1, \ell_2) = \exp{\left( - (e^{-\ell_1}+e^{-\ell_2}) \coth \frac{b}{2} \right)} \, \frac{e^{-\frac{\ell_1+\ell_2}{2}}}{\sinh \frac{b}{2}} \int_0^\infty ds \, \rho(s) e^{-\beta s^2} \, 2 K_{2is} \left(2 \frac{e^{-\frac{\ell_1+\ell_2}{2}}}{\sinh \frac{b}{2}} \right) $}
\end{split}
\ee
where $\beta$ is the physical length which is related to the energy $E=s^2$ via a Laplace transform \cite{Witten_2020} and $K$ is the modified Bessel function of the second kind. We can rewrite this in energy basis:
\begin{align}
     g(E,b,\ell_1, \ell_2) &= \exp{\left( - (e^{-\ell_1}+e^{-\ell_2}) \coth \frac{b}{2} \right)} \, \frac{e^{-\frac{\ell_1+\ell_2}{2}}}{\sinh \frac{b}{2}} 2 K_{2i \sqrt{E}} \left(2 \frac{e^{-\frac{\ell_1+\ell_2}{2}}}{\sinh \frac{b}{2}} \right)\\
     &= \frac{e^{-\frac{\ell_1+\ell_2}{2}}}{\sinh \frac{b}{2}} \hat{g}(E, b, \ell_1, \ell_2),
\end{align}
where in the second line we have extracted some piece that will cancel in the relevant integrals. We now want to glue together $N$ quadrilaterals to form a disk with a conical defect angle $\alpha$. Gluing $N$ of these objects together requires gluing along adjacent $\ell_i$, so there will in total be $n$ lengths at play, along which we integrate. We can analytically continue back to the conical angle variables using analytic continuation $b_i = i\alpha_i$ \footnote{The length variable $b$ is usually related to the conical defect angle $\a$ via $b= i(2\pi - \a)$, but in our discussion $\a$ is the angular width, hence we should use $b= i\a$} and impose that the total conical defect angle is  $2\pi - i\alpha =\sum_{i=1}^n \alpha_i$ using a Lagrange multiplier. We should clarify that since $\a$ is a Lorentzian conical angle, so the angles $\a_i$ should sum up to the above expression. This expression looks problematic, but since we are using other expressions at their analytic continued values as well, we expect sensible answers. 

The final expression after integrating over energies, the total conical angle, and incorporating the weight of the matter lines is
\begin{align}\label{GPIcomp}
  \int_{-\infty}^{\infty} d\alpha e^{i\alpha \phi_*} \, \prod_{i=1}^{n} &\,\int \Big(d\ell_i e^{\ell_i}\sinh\frac{i\a_i}{2}\Big) \, e^{-\Delta_i \ell_i} e^{-\beta_i E_i} \nonumber \\
  &\times \int d \alpha_i \, {g}(E_i,i\a_i,\ell_i,\ell_{i+1}) \, \delta \left( {2\pi -i\alpha -  \sum_{i=1}^{n} \alpha_i} \right) \, ,\\
  = \int_{-\infty}^{\infty} d\alpha e^{i\alpha \phi_*} \, \prod_{i=1}^{n} & \,\int d\ell_i  \, e^{-\Delta_i \ell_i} e^{-\beta_i E_i} \nonumber \\
  &\times \int d \alpha_i \, \hat{g}(E_i,i\a_i,\ell_i,\ell_{i+1}) \, \delta \left( {2\pi -i\alpha -  \sum_{i=1}^{n} \alpha_i} \right) \,
\end{align}
(the measure of the $\ell_i$ integral is explained in \cite{Jafferis:2022wez}, Appendix E) where we substituted $b_i \to i\a_i$ in the $\hat{g}$ expression, and in the second line we noted that certain terms cancel, so we end up with $\hat{g}$. We use the identification $\ell_{n+1} \equiv \ell_1$. The $\delta(2\pi -i\alpha - \sum_{i=1}^{n} \alpha_i)$ imposes a fixed total conical angle $\alpha$.

Finally, we compare expressions \eqref{MMcomp} and \eqref{GPIcomp} and extract the formula for $f_{\phi_*}$:
\begin{align}\label{conical_matter_2}
    f_{\phi_*}& (E_1,\dots,E_n) = \frac{1}{\prod_{i=1}^n g_{\De_\Psi}(E_i,E_{i+1})} \int_{-\infty}^{\infty} d\alpha e^{i\alpha \phi_*} \nonumber \\
    &\times \prod_{i=1}^n \int d\ell_i \int_{0}^{2\pi} d\alpha_i \, \delta(2\pi-i\alpha-\sum_{i=1}^n \alpha_i) \, e^{-\Delta_\Psi \ell_i} \, \hat{g}(E_i,i\a_i,\ell_i,\ell_{i+1}) \\
    & g_{\De_{\Psi}}(E_a, E_b) = \frac{\Gamma(\Delta_\Psi \pm i\sqrt{E_a}\pm i\sqrt{E_b})}{\Gamma(2\Delta_\Psi)}
\end{align}
once again bearing in mind that $E_{n+1} \equiv E_1$ and $\ell_{n+1} \equiv \ell_1$.

We also require matrix model insertions which has two $M_\Omega$ along with $H$ and $M_\Psi$. Let's look at the contribution in 
\be \label{2record_disk}
\vcenter{\hbox{\includegraphics[scale=0.14]{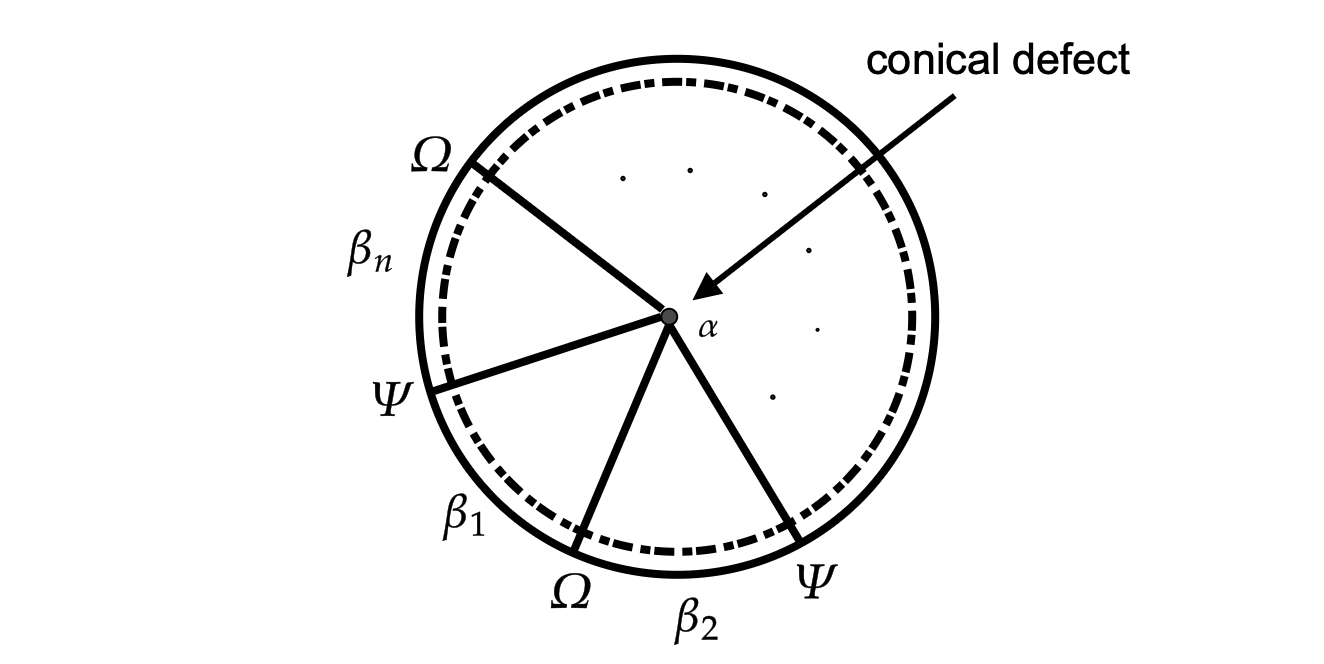}}} \vcenter{\hbox{\includegraphics[scale=0.14]{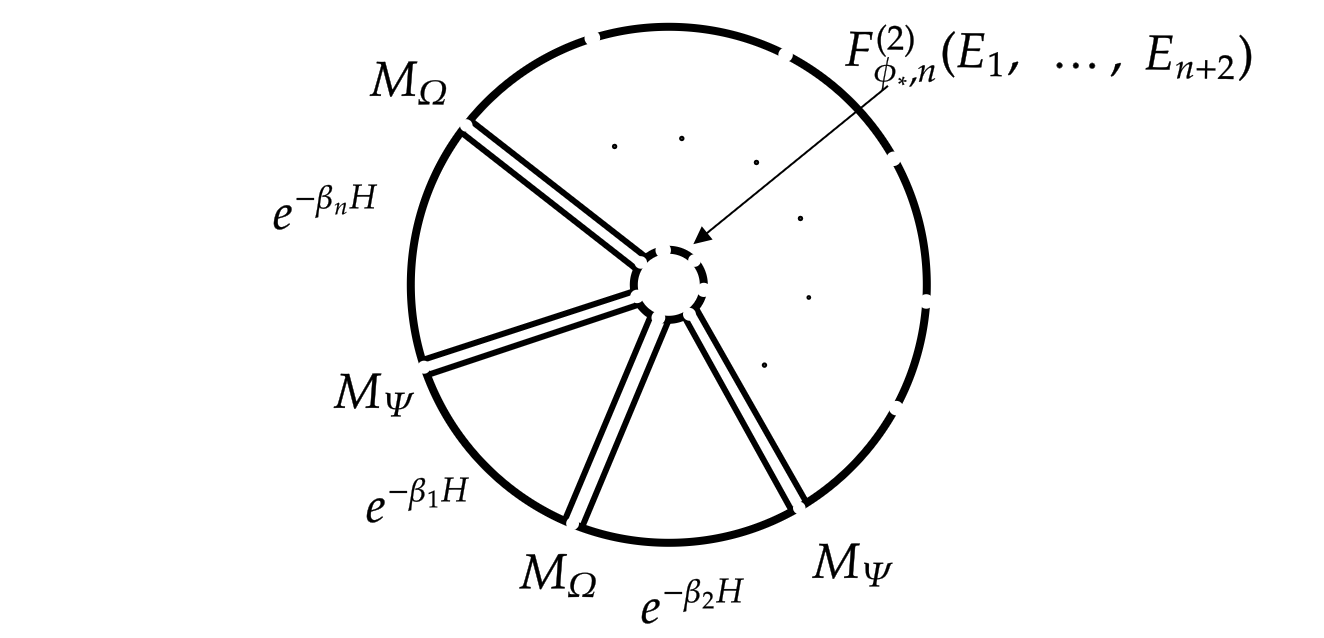}}}
\ee 
which corresponds to the following single trace
\be
\begin{split} \label{conical_matter_2obs_1}
\Tr \mathbf{F}^{(i)}_{\phi_*, n} &(H, M_\Psi, M_\Omega) =  \\
&\prod_i \int dE_i \rho(E_i) \mathbf{f}^{(i)}_{\phi_*}(E_1, \dots, E_n)M_{\Omega, 12}M_{\Psi,23}\dots M_{\Omega, i(i+1)} \dots M_{\Psi, n1}
\end{split}
\ee
Note that this is one contribution to the computation of $\int d^2\s \sqrt{g}\de(\phi - \phi_*)\Psi^{n-2}\vert_{Ob}$. 
To determine the full answer, we sum over the position $i$, as discussed in the main text. We again insert \eqref{conical_matter_2obs_1} in a disk with appropriate boundary insertions, as shown in \eqref{2record_disk}, and match the matrix model and semiclassical answer. The final answer is 
\be \label{conical_matter_2obs_2}
\begin{split}
    \scalebox{0.85}{$\displaystyle \mathbf{f}^{(k)}_{\phi_*}(E_1, \dots, E_n)$} &= \scalebox{0.85}{$\displaystyle \inv{\mc{G}^{(i)}(E_1, \dots, E_n)} \int d\a e^{i\a\phi_*}\Bigg(\prod_{i=1}^n\int \mu(l_i)dl_i d\a_i \,\hat{g}(E_i, i\a_i, l_i, l_{i+1})\Bigg) $}\\
    &\hspace{100pt} \scalebox{0.85}{$\displaystyle \times\de(2\pi -i\a - \sum_i\a_i) \Big(\prod_{i\neq\{1,k\}}e^{-\De_\Psi l_i}\Big)e^{-\De_\Omega(l_1 + l_k)} $}
\end{split}
\ee 
where $\mc{G}^{(i)}(E_1, \dots, E_n) = g_{\De_{\Omega}}(E_1, E_2)g_{\De_{\Omega}}(E_i, E_{i+1}) \Big(\prod_{k\neq\{1,i\}}^ng_{\De_\Psi}(E_k, E_{k+1})\Big)$ (with $n+1\equiv 1$).

Finally, we consider the same scenario of two $M_\Omega$ and $n$ $M_\Psi$, but without any coupling to the dilaton. That means in the semiclassical computation there won't be any conical defects. And following our usual argument, we will insert the $M_\Omega$ matrices at any two points and sum over them. Let's look at one of them, that again looks like \eqref{eq:MpsiMomega}. In the matrix model it looks like 
\be
\begin{split} \label{smooth_matter_2obs_1}
\Tr & \mathbf{F}^{\Omega_1 \Omega_2, (i)}_{n}(H, M_\Psi, M_{\Omega^1}, M_{\Omega^2})  \\
&= \prod_i \int dE_i \rho(E_i) \mathbf{f}^{(i)}_{n}(E_1, \dots, E_n)M_{\Omega^1, 12}M_{\Psi,23}\dots M_{\Omega^2, i(i+1)} \dots M_{\Psi, n1}.
\end{split}
\ee 
This is what we have used in \eqref{eq:obs_2}. 

\paragraph{\textbf{\textit{n=1}}:} The case of interest is $n=1$, where the matter field is the record.
\be
\begin{split}
\mathbf{P}^{\Omega}_{\phi_*}(E) = \inv{g_{\De_\Omega}(E_1,E_1)} \int_{-\infty}^{\infty} d\a e^{i\a \phi_*} \int & dl_1 e^{-\De_\Omega l_1} \exp{\left( -2 e^{-l_1} \coth \frac{i(2\pi - i \alpha)}{2} \right)} \\
&\times 2 K_{2i \sqrt{E_1}} \left(2 \frac{e^{-l_1}}{\sinh \frac{i(2\pi - i \alpha)}{2}} \right) 
\end{split}
\ee
The formula simplifies slightly
\be \label{appB_pphi*}
\begin{split}
    \mathbf{P}^{\Omega}_{\phi_*}(E) &= \inv{g_{\De_\Omega}(E,E)} \int d\a e^{-i\a \phi_*} \int d\ell e^{-\De_\Omega \ell} \hat{g}(E, 2\pi i-\a, \ell, \ell),\\
    &= \scalebox{0.85}{$\displaystyle \inv{\Gamma(\De_\Omega)} \int d\a e^{-i\a \phi_*} \sinh(\frac{\alpha}{2})^{\De_{\Omega}} e^{-\frac{\a}{2}(\De_\Omega + 2is)} {}_2F_1(\De_\Omega, \De_\Omega + 2is; 2\De_\Omega, 1 - e^{-\a}) $}
\end{split}
\ee 
where in obtaining the second line (where we substitute $s^2= E$) we have used the integral identity of the Bessel function from eqn. 6.621.3 in \cite{Gradshteyn:2014}. We can see the confusing factors of $i$ from analytic continuation drop out in the end. We can further do the inverse Fourier transform in $\a$ and obtain 
\be 
\begin{split}
    \scalebox{0.85}{$\displaystyle
    \mathbf{P}^{\Omega}_{\phi_*}(s) $} = &
    \scalebox{0.85}{$\displaystyle
    \frac{\Gamma(2\De_\Omega)}{\Gamma(\De_\Omega)^2} $} \\
    & \scalebox{0.85}{$\displaystyle \times \sum_{n=0}^{\infty}\Bigg[A_{n}(\De_\Omega, +s) \de(\phi_* -s - i(\frac{\De_\Omega}{2}+n)) + A_n(\De_\Omega, -s) \de(\phi_* +s - i(\frac{\De_\Omega}{2}+n)) \Bigg] $},
\end{split}
\ee 
where 
\be 
A_n(\De, s) = \frac{\Gamma(-2is)}{\Gamma(\De-2is)}\frac{(\De)_n (\De +2is)_n}{(1+2is)_n n!},
\ee 
where $(X)_n$ is the Pochhammer symbol. We see that the result localizes to a bunch of delta functions in terms of the energy $s^2$. This is an artifact of using the strict delta function projector. If we instead regulate the projector, the function $\mathbf{P}^{\Omega}_{\phi_*}(E)$ will become smooth. We analyse this example in more detail in appendix \ref{appC} and compare it with the relevant classical geometry. 

\paragraph{\textbf{\textit{n=2}}:} We are again measuring $e^{i\alpha \phi_*}$, this time with two matter lines both of which are observer lines. This gives 
\be
\begin{split} \label{appB_pphi2}
    \scalebox{0.85}{$\displaystyle \mathbf{P}_{\phi_2}^{\Omega_1,\Omega_2}(E_1,E_2) $}&= \scalebox{0.85}{$\displaystyle \frac{1}{g_{\Delta_1}(E_1,E_2) g_{\Delta_2}(E_2,E_1)} \int_{-\infty}^{\infty} d\alpha e^{- i \alpha \phi_2} \int_0^{2\pi} d\alpha_1 \int^{\infty}_{-\infty} dl_1 dl_2 e^{-\Delta_{1}l_1-\Delta_{2} l_2} $}  \\
    & \quad \scalebox{0.85}{$\displaystyle \times \exp \left( -(e^{-l_1}+e^{-l_2}) \left(\coth(\frac{i\alpha_1}{2})+\coth(\frac{i(2\pi -i\alpha-\alpha_1)}{2})\right) \right) $} \\
    & \quad \scalebox{0.85}{$\displaystyle \times 2 K_{2is_1}\left( 2 \frac{e^{-\frac{l_1}{2}}e^{-\frac{l_2}{2}}}{\sinh(\frac{i\alpha_1}{2})} \right) 2 K_{2is_2}\left( 2 \frac{e^{-\frac{l_1}{2}}e^{-\frac{l_2}{2}}}{\sinh(\frac{i(2\pi-i\alpha-\alpha_1)}{2})} \right) $} 
\end{split}
\ee
Let's also work out the case where there are only 2 matter lines and both are observer lines, and that we are measuring the observable $e^{-\alpha \phi}$. (We need this case for demonstrating agreement with GPI computation). This boils down to evaluating the following expression:
\be
\begin{split} \label{n=2q}
    \scalebox{0.85}{$\displaystyle
    f_{\phi, \a}^{\Omega_1,\Omega_2}(E_1,E_2) $}& = \scalebox{0.85}{$\displaystyle\frac{1}{g_{\Delta_1}(E_1,E_2) g_{\Delta_2}(E_2,E_1)} \int_0^{2\pi} d\alpha_1 \int^{\infty}_{-\infty} dl_1 dl_2 e^{-\Delta_{\Omega_1}l_1-\Delta_{\Omega_2} l_2} $}\\
    & \scalebox{0.85}{$\displaystyle \times \exp \left( -(e^{-l_1}+e^{-l_2}) \left(\coth(\frac{i\alpha_1}{2})+\coth(\frac{i(2\pi-\alpha-\alpha_1)}{2})\right) \right) $} \\
     & \scalebox{0.85}{$\displaystyle \times 2 K_{2i\sqrt{E_1}}\left( 2 \frac{e^{-\frac{l_1}{2}}e^{-\frac{l_2}{2}}}{\sinh(i \frac{\alpha_1}{2})} \right) 2 K_{2i\sqrt{E_2}}\left( 2 \frac{e^{-\frac{l_1}{2}}e^{-\frac{l_2}{2}}}{\sinh(i\frac{(2\pi - \alpha-\alpha_1)}{2})} \right) $}
\end{split}
\ee
For convenience, we will use the notation $s_i=\sqrt{E_i}$.
Doing the $l_1,l_2$ integrals reduces to only doing one integral in the following way:
\be
\begin{split}
    & \scalebox{0.75}{$\displaystyle f_{\phi}^{\Omega_1,\Omega_2}(E_1,E_2)= \frac{16 \, (i/2)^{\Delta_{\Omega_1}+\Delta_{\Omega_2}}}{g_{\Delta_{\Omega_1}}(E_1,E_2) g_{\Delta_{\Omega_2}}(E_2,E_1)}\int_{0}^{2\pi} d\alpha e^{-\alpha \phi} \int_{0}^{2\pi} d\alpha_1  \left( \sin \left(\frac{\alpha_1}{2} \right)\sin \left(\frac{\alpha+\alpha_1}{2}\right) \right)^{\Delta_{\Omega_1}+\Delta_{\Omega_2}} $} \\
    & \qquad \scalebox{0.75}{$\displaystyle \times \int_{0}^\infty du \,u^{\Delta_{\Omega_1}+\Delta_{\Omega_2}-1} K_{2is_1}\left(u \sin \left(\frac{\alpha+\alpha_1}{2}\right) \right) K_{2is_2}\left(u \sin \left(\frac{\alpha_1}{2}\right) \right) K_{\Delta_{\Omega_1}-\Delta_{\Omega_2}}\left(u \sin \left(\frac{\alpha}{2}\right) \right) $}
\end{split}
\ee
We want to highlight that this is the same type of triple $K$ integral which appears in computations of CFT 3-point functions in momentum space \cite{Bzowski:2013sza}. In fact, linear combinations of triple-$K$ integrals of this form are precisely the solutions to the conformal Ward identities \cite{Bzowski:2015pba}. Also, note that the arguments of the Bessel functions should obey the law of sines.

We can also generalize to a case where one of the insertions in the operator are of a different matter field. Such an object doesn't show up in our simplest example of the formalism, but might be important for more complicated conditioning. As a single trace, it has a form
\be \label{conical_matter_1obs_1}
\Tr \mathbf{P}_{\phi_*, n}(H, M_\Psi, M_\Omega) = \int dE_i \rho(E_i) \mathbf{p}_{\phi_*}(E_1, \dots, E_n) M_{\Omega, 12} M_{\Psi, 23}\dots M_{\Psi, n1}
\ee 
To determine $\mathbf{p}_{\phi_*}$, we insert this object in the disk with appropriate boundary insertions and compare the answers of matrix model and semiclassical GPI. Following the same steps as above, we obtain 
\be \label{conical_matter_1obs_2}
\begin{split}
    \mathbf{p}_{\phi_*}(E_1, \dots, E_n)&= \inv{g_{\De_\Omega}(E_1, E_2)\prod_{i=2}^n g_{\De_\Psi}(E_i, E_{i+1})} \\
    &\times \int d\a e^{-i\a \phi_*}\Bigg(\prod_{i=1}^n\int dl_i d\a_i \hat{g}(E_i, i\a_i, l_i, l_{i+1})\Bigg) \\
    &\times \de(2\pi -i\a - \sum_i\a_i) \Big(\prod_{i=2}e^{-\De_\Psi l_i}\Big)e^{-\De_\Omega l_1}
\end{split}
\ee 
(with $n+1\equiv 1$).

\section{Classical solution vs. Matrix integral saddle}\label{appC}

\subsection{The disk}\label{appC_disk}

To justify the use of the matrix model single trace operators like \eqref{appB_pphi*} and \eqref{conical_matter_2}, we will show in this section that for an example which has a clear geometric solution, the physical quantities match with the saddle points of the expressions \eqref{appB_pphi*} or \eqref{conical_matter_2}.

We work in the Euclidean hyperbolic disk geometry, where we insert the ``$n$=1" dilaton projector, i.e. \eqref{appB_pphi*}. It physically corresponds to projecting the dilaton value to $\phi_1$ at some point, and a record of dimension $\De$  originating from there and going off to the boundary. The geometry can have a specified temperature $\b$ but that will drop out from both the calculations for our quantities of interest. We will discuss solutions in terms of the invariant quantity $E$.

The classical solution of this problem is easy to construct. We pick the disc solution to AdS JT gravity
\be 
ds^2 = d\rho^2 + \sinh^2\rho d\th^2 \ ; \ \phi = \phi_h \cosh\rho.
\ee 
The solution has an invariant 
\be 
2\phi_r E = \phi^2 - (\nabla \phi)^2 = \phi_h^2,
\ee 
where $\phi_r$ is arbitrary and sets the scale of $E$, we will take $\phi_r = \half$ for simplicity. 

In this solution, $\phi = \phi_1$ is attained at $\rho = \rho_1 = \cosh^{-1}(\phi_1/\phi_h)$. Our solution of interest should have a outgoing record line of dimension $\De$ from this point. This is again easy to do, following the discussion in section \ref{conical_particle}. For simplicity, we do an isometry transformation $(\rho, \th)\to (u, \th')$ such that the point of interest sits at $u=0$. In this coordinate the solution looks like 
\be 
ds^2 = du^2 + \sinh^2u d\th'^2 \ ; \ \phi = \phi_1 \cosh u + \sqrt{\phi_1^2 - E}\sinh u \cos\th'.
\ee 
One can check that constant $\th'$ lines are still geodesics. So we can pick two geodesics at $\th' = \pm \de/2$, and remove the wedge between them, and identify the two lines. The relevant geometry is given by 
\be 
\vcenter{\hbox{\includegraphics[scale=0.3]{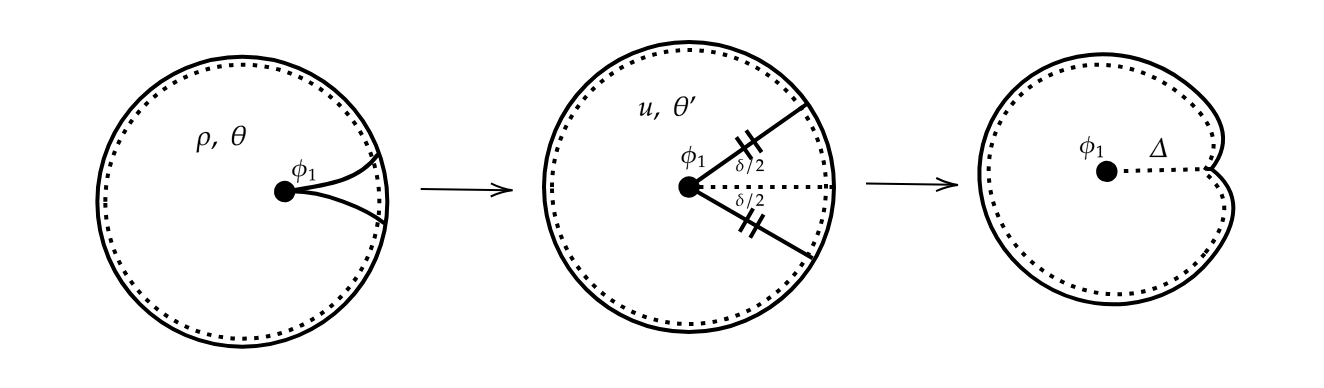}}}
\ee 
This will create an Euclidean conical angle of defect angle $\de$. As discussed in section \ref{conical_particle}, this creates the appropriate record worldline whose dimension $\De$ is given by 
\be \label{angle_classical}
\De =  \del_n\phi\vert^+_- = -2\sqrt{\phi_1^2 - E}\sin\frac{\de}{2}.
\ee 
With the choice of $\phi_r = \half$, the boundary sits at $\phi = \inv{2\eps}$, therefore along the record worldline
\be \label{length_equation}
\inv{2\eps} = \phi_1\cosh u_c + \sqrt{\phi_1^2 - E}\sinh u_c \cos \de/2 \approx \half(\phi_1 + \sqrt{\phi_1^2 -E-\De^2/4})e^{u_c}
\ee 
So the renormalized distance to the boundary from the origin of the record line is given by 
\be \label{length_classical}
\ell_r = -\log(\phi_1 + \sqrt{\phi_1^2 -E- \De^2/4}).
\ee 

Now, let's consider the matrix model insertion. The relevant insertion is the following 
\be \label{matrix_expression}
\begin{split}
    \tilde{\mathbf{P}}_{\phi_*}(E) &= \int d\a e^{i\a \phi_1} \int d\ell e^{-\De \ell} \hat{g}(E, 2\pi i+\a, \ell, \ell)\\
    &= \int d\a e^{i\a\phi_1}\int \d\ell e^{-\De \ell} \exp(-2e^{-\ell}\coth(\frac{\a}{2}))2K_{2i\sqrt{E}}(-\frac{2e^{-\ell}}{\sinh\frac{\a}{2}})
\end{split}
\ee 
Before proceeding with the integral, a few points to keep in mind. The $\a$ integral comes from writing the delta function projector of the dilaton in the Fourier basis, and identifying $e^{-i\a\phi}$ as a (Euclidean) conical defect of defect angle $i\a$. So in the saddle point approximation, we expect $i\a$ to be equal to $\de$, which we will show. Also, note that the argument of the Bessel function is on the negative real axis, which is a branch cut of the function, so we should be careful about the choice for the value of the function. But it won't affect our saddle point analysis. 

The saddle point analysis is straightforward. First we write the Bessel function as an integral itself 
\be 
K_\nu(x)= \int_{-\infty}^{\infty}d\t e^{-x\cosh\t + \nu\t}
\ee 
which, strictly speaking, blows up for negative $x$, so we should modify the $\tau $ contour accordingly. This will also not be important for the saddle analysis. Next, we do the saddle point approximation in all three variables $\ell, \a, \t$. The saddle equations are 
\be 
\begin{split}
    \De &= 2e^{-\ell}\Big(\frac{-\cosh\a/2 + \cosh\t}{-\sinh\a/2 }\Big)\\
    \phi_1 &= ie^{-\ell}\Big(\frac{1 - \cosh\t\cosh\a/2}{\sinh^2\a/2}\Big)\\
    2i\sqrt{E}&= -2e^{-\ell}\frac{\sinh\t}{\sinh\a/2}.
\end{split}
\ee 
These can be straightforwardly solved to get the saddle values of $\a$ and $\ell$ (and $\t$ but that's not relevant for the matching)
\be \label{saddle_ans}
\ell_s = -\frac{i\pi}{2}-\log(\phi_1 \pm \sqrt{\phi_1^2 - E - \De^2/4}) \ ; \ -\frac{\De}{2\sqrt{\phi_1^2 -E}} = i\sinh(\frac{\a_s}{2}) = \sin(\frac{i\a_s}{2}).
\ee 
From the second equation of \eqref{saddle_ans}, we see the equality of $i\a_s$ and $\de$ in \eqref{angle_classical}, as expected. But the relation between $\ell_s$ and $\ell_r$(in \eqref{length_classical}) have two peculiar features. First, $\ell_s$ has a $\pm$ sign. This is not a problem, the equation \eqref{length_equation} for $\ell_r$ also has two solutions like this, the physical expectation of the unrenormalized length being large picks out one sign. We should fix the saddle value $\ell_s$ similarly. 

The shift by $i\pi/2$ is more interesting. We remember that the expression \eqref{matrix_expression} and in general the similar expressions in the previous appendix comes from evaluating the on-shell action of a trumpet solution with a geodesic $b$ boundary on one end, and with particle worldline(s) joining the two boundaries, see the following figure 
\be 
\vcenter{\hbox{\includegraphics[scale=0.3]{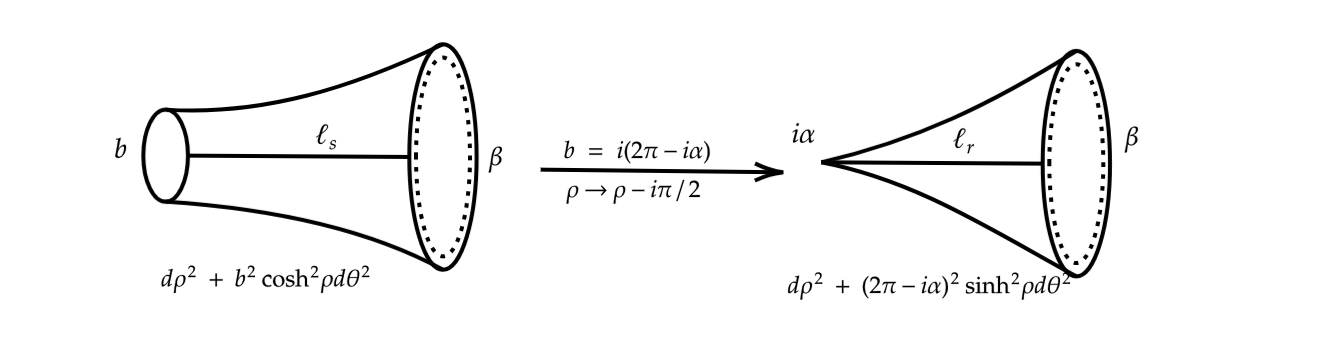}}}
\ee 
and then substituting $\b = i(2\pi - i\a)$ in the expression, for a Euclidean conical angle $i\a$. So in the saddle point analysis of the integral, $\ell_s$ is still measuring the renormalized length from the asymptotic boundary to this geodesic boundary. So we should understand how that distance is related to the distance between the conical angle and the asymptotic boundary. Ignoring the record worldline, the trumpet metric can be written as 
\be 
ds^2 = d\rho^2 + b^2 \cosh^2\rho d\th^2
\ee 
($\th\in[0,1)$) where the geodesic boundary is at $\rho=0$. On the other hand the disc metric with the conical angle can be written as 
\be 
ds^2 = d\rho'^2 + (2\pi-i\a)^2\sinh^2\rho' d\th^2
\ee 
($\th\in[0,1)$) where the conical angle sits at $\rho'=0$. The two metrics are related by 
\be 
b = i(2\pi - i\a) \ \text{and} \ \rho' = \rho - \frac{i\pi}{2},
\ee 
so the conical angle sits at $\rho = i\pi/2$, and hence the two lengths satisfy 
\be 
\ell_s = -i\pi/2 + \ell_r.
\ee 
This example shows that once the subtle definitions are taken into account, the matrix integral insertions agree with the corresponding classical solution.

\subsection{The annulus} \label{appC_annulus}
Another simple example where we can check for the agreement between the classical solution and the corresponding matrix integral saddle, is in the annulus geometry with a record line extending between the two boundaries. This example is also relevant for our closed universe example in section \ref{sec:example}, where we break the matrix model computation into pieces, the following example is essentially one of the pieces. 
\be 
\vcenter{\hbox{\includegraphics[scale=0.4]{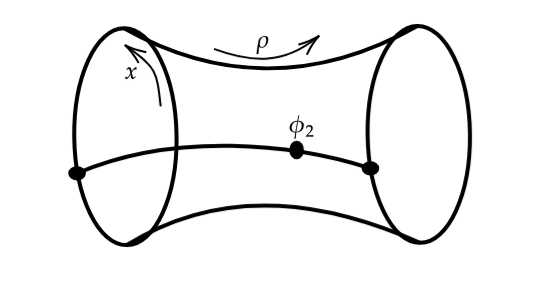}}} 
\ee 
First let's discuss the classical geometry, then we will analyse which question this geometry contributes to. The classical solution of our interest is given by \cite{Usatyuk:2024mzs}
\be 
\begin{split}
    ds^2 &= d\rho^2 + \cosh^2\rho dx^2 \ \ x\in(-\frac{b}{2}, \frac{b}{2})\\
    \phi(\rho, x) &= A \sinh\rho + \underbrace{\frac{\De}{2\sinh(b/2)}}_{B}\cosh\rho\cosh x\ . 
\end{split}
\ee 
We can verify it has the correct jump in the dilaton derivative at $x = \pm b/2$ corresponding to a particle worldline of dimension $\De$. We choose the $\rho \leftrightarrow -\rho$ symmetric solution by setting $A=0$.  Furthermore if we fix the invariant `energy' $E$ of the solution as above, it fixes $b$ via the relation 
\be 
E = \phi^2 - (\nabla\phi)^2 = \frac{\De^2}{4\sinh^2(b/2)} = B^2.
\ee 
We have again set $2\phi_r=1$ similar to the previous section, so the boundary value of the dilaton is $\phi\vert_\del = \inv{2\eps}$, which is obtained in this coordinate system(along the record worldline $x = b/2$) at 
\be 
\rho_b \approx \pm \log(\frac{\sinh(b/2)}{\eps\De\cosh(b/2)}). 
\ee 
Now let's see where along the record worldline the dilaton takes value $\phi_2$. It's given by 
\be 
\rho_2 =  \log( \frac{\phi_2 \pm \sqrt{\phi_2^2 - E}}{\sqrt{E}})
\ee 
So the renormalized distance from the point to the boundary is given by 
\be 
\ell_r = |\rho_b - \rho_2| = \log\Big( \frac{2}{2\phi_2 \pm \sqrt{4\phi_2^2 - \De^2 - 4E}}\Big)
\ee 
By now the reader might guess what questions we are trying to probe. We are trying to look at the ``$n$=2'' question of \eqref{n=2q}, where we want to project on the dilaton having value $\phi_2$ along a record's (with dimension $\De$) worldline in the double trumpet geometry. As mentioned above, this is precisely part of the question discussed in section \ref{sec:example}. The matrix model insertion relevant here is 
\be \label{n=2_example}
\begin{split}
    \scalebox{0.9}{$\displaystyle P_{\phi_2}^{\Omega_1,\Omega_2}(E,E) $} &= \scalebox{0.9}{$\displaystyle \int_{-\infty}^{\infty} d\alpha e^{i\alpha \phi_2} \int d\alpha_1 d\a_2 \de(\a_1 + \a_2-(2\pi - i\a)) \int^{\infty}_{-\infty} dl_1 dl_2 e^{-\Delta(l_1+ l_2)} $} \\
    &\hspace{80pt} \scalebox{0.9}{$\displaystyle \times \exp \left( -(e^{-l_1}+e^{-l_2}) \left(\coth(\frac{i\alpha_1}{2})+\coth(\frac{i\a_2}{2})\right) \right) $} \\
     &\hspace{80pt} \scalebox{0.9}{$\displaystyle \times \, 2 K_{2i\sqrt{E}}\left( 2 \frac{e^{-\frac{l_1}{2}}e^{-\frac{l_2}{2}}}{\sinh(i\alpha_1/2)} \right) 2 K_{2i\sqrt{E}}\left( 2 \frac{e^{-\frac{l_1}{2}}e^{-\frac{l_2}{2}}}{\sinh(i\a_2/2)} \right) $}.
\end{split}
\ee 
We had mentioned earlier that upon measuring the dilaton, the record should be allowed to change mass if we are fixing proper times along its worldline. But in the above computation we are fixing its dimension instead, hence the two lengths $\ell_1$ and $\ell_2$ multiply the same $\De$ above. We would like to see the saddles of this integral for $\a_1, \a_2, \ell_1, \ell_2$ agrees with the relevant quantities discussed in the classical solution\footnote{keeping in mind the caveat about real and imaginary quantities discussed in the previous example.}. 

The saddle point analysis for \eqref{n=2_example} goes similar to the previous section, we will not repeat it here. Rather we write down the relevant saddle expressions we obtain 
\be 
\begin{split}
    &\ell_{1} = \log\Big(\frac{-2}{2i\phi_2 + i\sqrt{4\phi_2^2 - \De^2 - 4E}}\Big) = \log\Big(\frac{2}{2\phi_2 + \sqrt{4\phi_2^2 - \De^2 - 4E}}\Big) + i\pi/2\\
    &\ell_{2} = \log\Big(\frac{-2}{2i\phi_2 - i\sqrt{4\phi_2^2 - \De^2 - 4E}}\Big)  = \log\Big(\frac{2}{2\phi_2 - \sqrt{4\phi_2^2 - \De^2 - 4E}}\Big) + i\pi/2\\
    &\sin(\frac{\a_1}{2}) = \sin(\frac{\a_2}{2}) = 0.
\end{split}
\ee 
Note that the lengths match with the classical renormalized distance to the asymptotic boundary, again up to the $i$ factors, for the same reason explained in the previous section. Furthermore, note that in \eqref{n=2_example}, the angles $\a_1, \a_2$ are real Euclidean, unlike the previous example, and the saddle points being zero or $\pi$ agrees with the classical solution where there is no extra conical angles at the $\phi= \phi_2$ point (hence the record mass is constant throughout). The integral \eqref{n=2_example} has other saddles as well, those correspond to different classical setups, for example where there is an extra conical angle at the desired point, and as a result the record masses on the two sides are different. But those situations are not relevant to our discussion.

\bibliographystyle{JHEP}
\bibliography{library}

\end{document}